\documentclass[10pt]{article}
\usepackage[utf8]{inputenc}
\usepackage{amsmath} 
\usepackage{amsthm} 
\usepackage{mathrsfs}
\usepackage{amssymb}
\usepackage{dsfont}
\usepackage{bbm}
\usepackage{mathtools} 
\usepackage{float}
\usepackage{url}
\usepackage{verbatim}
\usepackage{hyperref}
\usepackage{quiver}
\usepackage{relsize}
\usepackage{verbatim}
\usepackage{xcolor}
\usepackage{enumitem}
\usepackage{braket}
\usepackage[english]{babel}
\usepackage{graphicx, subfigure}
\usepackage{bigints}
\usepackage[absolute]{textpos}	
\usepackage{graphicx}
\usepackage{calc}
\usepackage{tikz}
\usetikzlibrary{calc,decorations.pathmorphing,decorations.markings,shapes,positioning}

\input xy
\xyoption{all}

\usepackage{csquotes}
\usepackage[
backend=biber,
giveninits=true,
style=alphabetic,
sorting = nyt,
isbn = false,
url = false,
maxbibnames = 4,
]{biblatex}
\renewbibmacro{in:}{}
\AtEveryBibitem{%
  \clearfield{number}%
  \clearfield{issue}%
  \clearfield{month}}

\newlength{\depthofsumsign}
\newtheorem{prop}{Proposition}[section]
\newtheorem{lemma}{Lemma}[section]
\newtheorem{cor}{Corollary}[section]
\newtheorem{theorem}{Theorem}[section]
\newtheorem{defi}{Definition}[section]
\theoremstyle{definition}
\newtheorem{rem}{Remark}[section]
\newtheorem{obs}{Observation}[section]
\newtheorem{ass}{Assumption}[section]

\let\oldremark\rem
\renewcommand{\rem}{\oldremark\pushQED{\qed}\renewcommand{\qedsymbol}{$\blacksquare$}}
\let\oldendremark\endrem
\renewcommand{\endrem}{\popQED\oldendremark}

\let\oldobservation\obs
\renewcommand{\obs}{\oldobservation\pushQED{\qed}\renewcommand{\qedsymbol}{$\blacksquare$}}
\let\oldendobservation\endobs
\renewcommand{\endobs}{\popQED\oldendobservation}

\title{Relative Entropy for Quasi-free Bosonic States}
\author{Andrea Pistolesi}

\newcommand{\BC}{\mathbb{C}}

\newcommand{\BM}{\mathbb{M}}
\newcommand{\BN}{\mathbb{N}}

\newcommand{\BR}{\mathbb{R}}
\newcommand{\BS}{\mathbb{S}}

\newcommand{\FA}{\mathsf{A}}
\newcommand{\FB}{\mathsf{B}}

\newcommand{\FG}{\mathsf{G}}
\newcommand{\FH}{\mathsf{H}}
\newcommand{\fh}{\mathsf{h}}

\newcommand{\FK}{\mathsf{K}}

\newcommand{\FQ}{\mathsf{Q}}
\newcommand{\FR}{\mathsf{R}}
\newcommand{\FS}{\mathsf{S}}
\newcommand{\FT}{\mathsf{T}}

\newcommand{\fu}{\mathsf{u}}

\newcommand{\fv}{\mathsf{v}}

\newcommand{\fw}{\mathsf{w}}

\newcommand{\fx}{\mathsf{x}}

\newcommand{\CA}{\mathcal{A}}
\newcommand{\CB}{\mathcal{B}}
\newcommand{\CC}{\mathcal{C}}

\newcommand{\CG}{\mathcal{G}}
\newcommand{\CH}{\mathcal{H}}

\newcommand{\CK}{\mathcal{K}}
\newcommand{\CL}{\mathcal{L}}

\newcommand{\CO}{\mathcal{O}}
\newcommand{\CP}{\mathcal{P}}

\newcommand{\CR}{\mathcal{R}}
\newcommand{\CS}{\mathcal{S}}

\newcommand{\CU}{\mathcal{U}}

\newcommand{\CW}{\mathcal{W}}

\newcommand{\CY}{\mathcal{Y}}
\newcommand{\CZ}{\mathcal{Z}}

\newcommand{\KA}{\mathfrak{A}}

\newcommand{\KH}{\mathfrak{H}}

\newcommand{\kh}{\mathfrak{h}}

\newcommand{\KM}{\mathfrak{M}}

\newcommand{\KS}{\mathfrak{S}}

\newcommand{\SB}{\mathscr{B}}

\newcommand{\SF}{\mathscr{F}}

\newcommand{\SH}{\mathscr{H}}
\newcommand{\SI}{\mathscr{I}}

\newcommand{\SM}{\mathscr{M}}

\newcommand{\SSS}{\mathscr{S}} 

\newcommand{\SW}{\mathscr{W}}

\newcommand{\nn}{\nonumber \\}

\newcommand{\Ran}{\textnormal{Ran}}
\newcommand{\Tr}{\textnormal{Tr}}
\newcommand{\Aut}{\textnormal{Aut}}
\newcommand{\smallnorm}[1]{\lVert#1\rVert}
\newcommand{\norm}[1]{\left\lVert#1\right\rVert}

\newcommand{\abs}[1]{\left\vert#1\right\vert}

\newcommand\restr[2]{{
  \left.\kern-\nulldelimiterspace 
  #1 
  \vphantom{\big|} 
  \right|_{#2} 
  }}
\newcommand{\del}{\partial}

\newcommand{\tc}[2]{\;\left\{ \left.\kern-\nulldelimiterspace #1 \; \right|\; #2\right\} \;}
\newcommand{\aleft}[1]{\left.\kern-\nulldelimiterspace}
\newcommand{\aright}[1]{\right.\kern-\nulldelimiterspace}
\newcommand{\I}{\textnormal{Im}}
\newcommand{\R}{\textnormal{Re}}

\newcommand{\Cinf}[1]{C^\infty(#1)}
\newcommand{\Cinfc}[1]{C_c^\infty(#1)}
\newcommand{\sign}{\textnormal{sign}}
\newcommand{\wpt}{\omega^{(2)}}

\newcommand{\KGAH}{W(S(\SH^-), \sigma_{\SH^-})}

\newcommand{\Sol}{\textnormal{\textbf{Sol}}}
\newcommand{\pg}[1]{\{#1_t\}_{t\in \BR}}

\newcommand{\ww}{\omega_{\SH^-}}

\newcommand{\diag}{\textnormal{diag}}

\newcommand{\Ad}{\textnormal{Ad}}
\newcommand{\KGA}{W(\Sol_c(\BM), \sigma)}
\newcommand{\brakets}[1]{\left\langle #1\right\rangle}

\begin{document}
\par    
\bigskip  
\noindent 
\LARGE{\bf Relative Entropy for Quasi-free Bosonic States}
\par 
\rm 
\normalsize 
 
\large
\noindent 
{\bf Andrea Pistolesi$^{1,2,a}$}\\
\par
\small

\noindent$^1$ Dipartimento di Matematica, Universit\`a di Genova - Via Dodecaneso, 35, I-16146 Genova, Italy.\\
\smallskip
\noindent$^2$ Istituto Nazionale di Fisica Nucleare - Sezione di Genova, Via Dodecaneso, 33 I-16146 Genova, Italy.\smallskip
\smallskip

\noindent E-mail: 
$^a$andrea.pistolesi@edu.unige.it

\normalsize
${}$ \\ \\
 {\bf Abstract} \ \
We study the relative entropy of a perturbed quasi-free bosonic KMS state with respect to a reference quasi-free KMS state, in the von Neumann algebra arising from the GNS representation of the reference state. Our starting point is a perturbation, with quadratic interaction Hamiltonian, of the dynamics with respect to which the reference state satisfies the KMS condition. We construct the corresponding perturbed KMS state and we establish conditions under which the two states are quasi-equivalent, thereby ensuring that the perturbed state extends to the von Neumann algebra generated by the represented Weyl algebra in the GNS representation of the reference state. This allows us to compute their relative entropy within a common operator-algebraic framework.\\
The main result is an exact formula for the relative entropy expressed exclusively in terms of the one-particle structure. The derivation relies on the implementation of the perturbed dynamics in the interaction picture by means of a unitary cocycle and on the analysis of the corresponding Dyson expansion. In particular, we show that, under suitable assumptions on the perturbation, this series can be summed to yield a closed expression. The resulting formula makes the dependence of the relative entropy on the one-particle structure explicit, avoiding the need to work directly with the corresponding states on the full operator algebra.\\
We illustrate the applicability of this framework through two examples. First, we consider perturbations of the Unruh state on Schwarzschild spacetime and compute the associated relative entropy with respect to the reference state. Second, we study a massive Klein–Gordon field on Minkowski spacetime subject to a localized perturbation of its mass. This perturbation is modelled by adding a smooth, compactly supported external potential to the Klein–Gordon operator.
\bigskip
${}$

\tableofcontents
\section{Introduction}\label{s:1}
The mathematical description of any physical system, classical or quantum, relies on the concept of observables and states. Observables represent measurable quantities while states describe the possible configurations in which the system can be found. A well-tested mathematical framework for this is to take the observables to form a $C^*$-algebra $\CA$ and the states to be positive normalised linear maps which assign a complex number to every observable $A \in \CA$.\\
In this picture, different states may lead to non equivalent representations, so it is important to measure when and how much two states are different. The relative entropy provides a mathematical framework for comparing quantum states, for example in quantum mechanics, states are described by density matrices, bounded operators of unit trace acting on some Hilbert space $\CH$. For two density matrices $\rho_1$ and $\rho_2$, relative entropy is defined by
\begin{align}
S(\rho_1 \Vert \rho_2) := \Tr_\CH(\rho_1 \log \rho_1 - \rho_1 \log \rho_2)
\end{align}
and is well defined as long as the argument of the trace is trace class. It can be proven that $S(\rho_1 \Vert \rho_2)$ is positive and that is non-degenerate when well defined \cite{Bratteli_RobinsonII}. The previous formula has been generalized to von Neumann algebras with a faithful normal trace or even a semidefinite trace by Umegaki \cite{Umegaki1962}, while mathematical definition of relative entropy for states on general von Neumann algebras was established by Araki \cite{araki1976, araki1977}, using the theory of modular operators. This is particularly relevant in algebraic quantum field theory (AQFT), where local algebras of observables are typically von Neumann algebras which are factors of Type III \cite{Buchholz1987, Fredenhagen1985, Haag}  and therefore do not admit a trace.\\
In the works of Araki, the relative entropy of a normal (i.e. ultraweak continuous) state $\omega_2$ with respect to the reference normal state $\omega_1$ is defined in terms of the relative modular operator $\Delta_{\omega_1, \omega_2}$, by
\begin{align}
S(\omega_1\Vert \omega_2):= -\brakets{\Omega_1, \log \Delta_{\omega_1, \omega_2} \Omega_1}_{\KH_1}
\end{align}
where $(\KH_1, \pi_1, \Omega_1)$ is the GNS (Gelfand--Neimark--Segal \cite{Moretti2018}) triple of $\omega_1$.

An important feature of normal states is that they admit a natural description as thermal equilibrium states \cite{Bratteli_RobinsonII} with respect to its modular flow. In quantum statistical mechanics, thermal equilibrium at inverse temperature $\beta>0$ is characterized by the Kubo--Martin--Schwinger (KMS) \cite{HWW_KMS} condition with respect to the time evolution of the system (see Definition \ref{21:def1}). For a finite system on a finite-dimensional Hilbert space $\CH$, with Hamiltonian $H$ and finite partition function $Z_\beta=\Tr(e^{-\beta H})$, the Gibbs state 
\begin{align}
\omega_\beta(A)=Z_\beta^{-1}\Tr(e^{-\beta H}A)
\end{align}
is characterized this condition. The KMS formulation, however, extends the notion of thermal equilibrium to general $C^*$-dynamical systems, including infinite systems for which a Gibbs density matrix do not exist. \\
Indeed, every $\beta$-KMS state $\omega$ on a $C^*$-algebra $\CA$, has a unique normal extension $\widetilde{\omega}$ to the von Neumann algebra 
\begin{align}
\KM_\omega := [\pi_\omega(\CA)]''
\end{align}
defined as the double commutant of the image of the algebra under its GNS representation. Moreover, this extension is itself a $\beta$-KMS state with respect to the naturally induced dynamics on $\KM_\omega$. \\
Conversely, a KMS state on $\KM_\omega$ is normal and uniquely determined by its restriction to $\pi_\omega(\CA)$ \cite{Bratteli_RobinsonII}. Thus, KMS states and their normal extensions can be identified once the corresponding GNS representation is fixed.

Although the general definition is well established, explicit evaluation of the relative entropy requires control of the relative modular operator, which is a difficult problem even when the states under consideration have a relatively simple description. From this point of view, if both states are a unitary excitations of a common state, a full solution of this problem has been achieved in \cite{Araki1974,ArakiMasuda1982,Casini2019,Longo2019,CiolliLongoRuzzi2019,Lashkari2019}.\\
Another example of an explicit evaluation of the modular operator is given by the Bisognano--Wichmann theorem \cite{Bisognano_Wichmann1}, which relates the modular dynamics of the vacuum state in wedge regions to Lorentz boosts. Indeed, in many cases the modular operator has a geometrical interpretation. For a massless scalar field in the Minkowski vacuum, the modular Hamiltonian is proportional to the generator of dilations on a future light cone \cite{Buchholz1978} and is given by a linear combination of the dilation and special conformal generators on a double cone \cite{HislopLongo1982,Hislop1988,LongoMorsella2023,LaPianaMorsella2025}. These results extend to thermal states \cite{BorchersYngvason1999} and to conformal fields in conformally flat spacetimes in the conformal vacuum, including de Sitter space \cite{CasiniHuertaMyers2011,Frob2023,DappiaggiMorinelliMorsellaRanallo2025}. Explicit modular Hamiltonians are also known for free scalar fields outside a Schwarzschild black hole in the Hartle--Hawking--Israel state, where it is proportional to the usual Hamiltonian \cite{Sewell1982,Kay1985Purification,Kay1985DoubleWedge,KayWald1991}, and more generally on spacetimes with bifurcate Killing horizons under mild technical assumptions \cite{KayWald1991,SummersVerch1996}, as well as for fields restricted to a null plane in the Minkowski vacuum \cite{CasiniTesteTorroba2017,MorinelliTanimotoWegener2022,SatishchandranSorce2026}.

In general, however, the modular Hamiltonian is neither geometric nor local. An example for massless free fermions in the Minkowski vacuum across several disjoint double cones is analysed in \cite{CasiniHuerta2009Disjoint}, yielding a nonlocal operator coupling different cones via an explicit formula linking the modular Hamiltonian to the restricted two-point function \cite{Araki1970, Peschel2003,casini2009,PeschelEisler2009}. Because a quasi-free state is completely determined by its two-point function, this modular Hamiltonian is a second-quantized Fock-space operator \cite{EckmannOsterwalder1973,Foit1983,FiglioliniGuido1989,FiglioliniGuido1994} uniquely fixed by its action on the one-particle Hilbert space, whereas an analogous formula for interacting theories remains an open problem. This approach has been widely applied, mainly to vacuum fermions in $1+1$ dimensions \cite{KlichVamanWong2017,AriasBlancoCasiniHuerta2017,BlancoPerezNadal2019,Hollands2021,MintchevTonni2021Boundary, MintchevTonni2021Defect,CadamuroFrobPerezNadal2024, CadamuroFrobMinz2025,BostelmannCadamuroMinz2026}, and has a bosonic counterpart used analytically and numerically \cite{AriasCasiniHuertaPontello2018,JaverzatTonni2022, LongoMorsella2023,BostelmannCadamuroMinz2023,MinzTonni2026, PeschelTruong1991,Baranov2024}. Additional results on modular Hamiltonians appear across a broad literature \cite{DAngelo2023,Galanda2023, FinsterJonssonLottnerMurro2025,BorchersBuchholz1999, BuchholzFlorigSummers2000,BuchholzMundSummers2001,BuchholzMundSummers2002, ChandrasekaranLongoPeningtonWitten2023,CasiniHuerta2008,LongoMartinettiRehren2010, RehrenTedesco2013}.

In this work, we aim to take a step forward in the study of relative entropy for quasi-free bosonic states. More precisely we obtain a closed expression for their relative entropy entirely in terms of the corresponding one-particle data. 
Although a quasi-free state is completely determined by its two-point function, its relative entropy depends on the relative modular operator, whose explicit determination requires more than a direct comparison of the two-point functions.
For this reason, we adopt a different approach. Rather than starting from the two-point functions of the states and subsequently computing the associated relative modular operator, we start from two different one-particle dynamics and determine the two-point functions of the corresponding quasi-free KMS states (which, in some cases, need not be unique). A similar strategy has also been adopted in \cite{LashkariLiuRajagopal2021,LashkariLiuRajagopal2023,Pinamonti_Fredenhagen}. More precisely, we first fix the dynamics associated with the reference state and then define the dynamics of the second state as a perturbation of the former. In this framework, the perturbed state is described by a convergent perturbative expansion given in terms of the reference state and the  interaction, and the relative entropy can be expanded in a similar fashion. The resulting Dyson series expresses the contributions at each perturbative order in terms of correlation functions of the reference state. For quasi-free states, these contributions can often be reduced to expressions involving one-particle operators. However, the existence of a formal perturbative expansion, already found in \cite{LashkariLiuRajagopal2021,LashkariLiuRajagopal2023, Galanda_Pinamonti} does not guarantee that it defines a finite relative entropy: suitable operator estimates are needed to establish the convergence of the defining series, result achieved for fermionic quasi-free states in \cite{Pinamonti_Fredenhagen}. This issue is especially relevant in the bosonic setting, where the singular behaviour of the thermal factors can obstruct the Hilbert--Schmidt and trace-class estimates required for the analysis.

In this paper we consider a scalar bosonic quantum field in $d$-dimensional Minkowski spacetime $\BM$. The algebra of  observables is the Weyl algebra $W(\Sol_c(\BM), \sigma)$ constructed over the real symplectic space of smooth spacelike-compact solutions of the Klein--Gordon equation \cite{Haag}. We start from the free time evolution and
the corresponding quasi-free KMS state $\omega_\beta$ at inverse temperature $\beta$. In the $m=0$ case such a state is not unique and we choose the state that arises from the limit of the massive KMS state for  $m\rightarrow 0$. We then introduce a perturbed time evolution $\alpha^\lambda$, generated at the one-particle level by an interaction symplectic Hamiltonian. The second state considered in  the paper is the quasi-free KMS state at the same inverse temperature $\beta$ with respect to the perturbed dynamics.

Thus, the two states are defined on the same Weyl algebra, but correspond to different time evolutions. To calculate the relative entropy one must first place both states in a common von Neumann algebra and ensure that they are normal there. This requires two separate results. The first is the implementation of the perturbed dynamics in the GNS representation of the reference state. The second is the quasi-equivalence of the reference and perturbed states.
Only after establishing these properties can we carry out the relative-entropy calculation on the von Neumann algebra associated with the reference representation.

To address these issues, we shall work within the self-dual algebra framework. This choice is motivated by the fact that several of the results needed in our analysis are formulated in terms of states on self-dual algebras, rather than states on Weyl algebras \cite{ArakiShiraishi1971, Araki2, ArakiYamagami1982}. The two formulations are naturally equivalent, (see Theorem \ref{22:th1}) in the sense that we can associate a self-dual algebra to every Weyl algebra, and that every state defined on the self-dual algebra induces a unique state on the Weyl algebra and vice versa.

For these reasons we model the free bosonic field via the Araki self-dual formalism over spacelike compact solutions of the Klein--Gordon equation. We define the reference KMS state $\omega_\beta$ and the perturbed KMS state $\omega_\lambda$ at inverse temperature $\beta > 0$ associated with a dynamics perturbed by means of a symplectic Hamiltonian $H(\lambda) = \CP + H_I(\lambda)$ on the one particle Hilbert space $\CH_\beta$ associated to $\omega_\beta$. 
 
The  first difficulty arises already at the level of the one-particle dynamics. A symplectic transformation of the classical phase space does not automatically induce a
unitarily implementable dynamics  in the GNS representation of a non-pure quasi-free state. Conditions for the implementation of symplectic transformations are available
in the literature, notably in the work of Shale and its extensions \cite{Shale, HoneggerRieckers, ArakiShiraishi1971}, but usually formulated for pure states. In our setting we establish a sufficient implementability criterion for the non-pure KMS state $\omega_\beta$ where the assumptions (see Assumptions \ref{2A1} and \ref{2A2}) are formulated in terms of the  one-particle interaction $H_I(\lambda)$. These conditions allow the perturbed dynamics to be implemented in the reference GNS representation.  More precisely, let
\begin{align}
\KM_\beta := \big[\pi_\beta(\CW)\big]''
\end{align}
be the von Neumann algebra generated by the Weyl algebra in the GNS representation of $\omega_\beta$. The implementability result allows us to construct the perturbed dynamics on $\KM_\beta$. In the interaction picture, the two dynamics are related by a
strongly continuous unitary cocycle $\CU_t$  generated by an affiliated quadratic interaction Hamiltonian $\hat{H}$. This construction puts the two time evolutions in the same representation, but it does not by itself imply that the perturbed KMS state is normal in that representation.

The second step is to extend, not only the dynamics, but also the states, to $\KM_\beta$, or, equivalently, to prove the quasi-equivalence of $\omega_\beta$ and $\omega_\lambda$ \cite{Bratteli_RobinsonII, Brattelli_Robinson, ArakiYamagami1982}. In the literature there are many equivalent definitions for quasi-equivalence, but, in this setting the most convenient is the criterion of Araki and Yamagami  \cite{ArakiYamagami1982} (see Theorem \ref{23:th1}). Verifying the quasi-equivalence criterion involves the calculation of an Hilbert-Schmidt norm, so we must deal with specific difficulty of bosonic KMS states. Their one-particle two-point functions contain Bose factors which are unbounded at low frequency. Consequently, the perturbation cannot be estimated by treating the thermal factors as bounded operators. In particular, the products entering the perturbative expansions need not be Hilbert-Schmidt term by term without additional information on the interaction.  For this purpose, we impose an additional assumption on the interaction (see Assumption \ref{2A3}) and as we show in the appendix, this condition is satisfied by a broad class of physically relevant interactions.

We can now calculate the relative entropy $S(\omega_\beta\Vert\omega_\lambda)$ on
$\KM_\beta$. Since the two dynamics are related by a unitary cocycle $\CU$, generated by an affiliated Hamiltonian $\hat H$, we use the Araki's formula for the relative entropy \cite{OhyaPetz2004, Araki2, Bratteli_RobinsonII, Drago_Pinamonti_Faldino}
\begin{align}
S(\omega_\beta \Vert \omega_\lambda) = \omega_\beta(\beta\hat{H}) + \log(\omega_\beta(\CU_{i\beta})).
\end{align}
In this formula the relative entropy is expressed in terms of the quadratic, affiliated interaction Hamiltonian $\hat H$ and the imaginary-time continuation of state evaluated on the cocycle \cite{OhyaPetz2004}. Expanding the latter in a Dyson series, and using the fact that the interaction Hamiltonian is quadratic in the fields, we express the contributions to the relative entropy through connected correlation functions (see equation \eqref{31:eq1.4}). At each order, these contributions reduce to traces of products of one-particle interaction operators and thermal propagators (see equation \eqref{31:eq1.5}). 

The main convergence result shows that the resulting operator series is summable in trace norm, yielding a closed formula for the relative entropy expressed entirely in terms of the one-particle data:
\begin{align}\label{I:1}
S(\omega_\beta \Vert \omega_\lambda)= -\beta\, \Tr_{\CH_\beta}\int_0^1 ds\,H_I(\lambda)\hat{T}^{-1}\bigl(B_T(s)-B_T(0)\bigr).
\end{align}
Here, $\CH_\beta$ denotes the one-particle Hilbert space, while $\hat T$  encodes the symplectic structure (see equation \eqref{21:eq1}) and $B_T(s)$ and $B_T(0)$ are the two-point operators of the perturbed and reference states, respectively.
To gain some intuition, these operators can be regarded as generalizations of the usual Bose factors.
\begin{align}
B_T(0) := \hat T \frac{1}{1-e^{-\beta \CP}} && B_T(s) \sim \hat T\frac{1}{1-e^{-\beta(\CP+sH_I(\lambda))}}.
\end{align}
However, the second expression should be understood only formally, since the perturbed one-particle Hamiltonian need not be self-adjoint, and the usual functional calculus for self-adjoint operators is therefore not directly applicable. The actual definition of $B_T(x)$ is instead given in terms of the corresponding perturbed two-point function (see Proposition \eqref{22:prop2} and equation \eqref{22:eq11}).

We apply this general framework to two physical settings
\begin{enumerate}
\item \emph{Perturbations of the Unruh state in Schwarzschild spacetime.}
We consider the Unruh state in the Schwarzschild wedge, using its construction in terms of data on the past event horizon and past null infinity \cite{Unruh}. In this representation, the state is thermal on the past horizon and coincides with the vacuum on past null infinity. We perturb the dynamics on the horizon by an invertible reparametrization of its null coordinate, while leaving the state on past null infinity unchanged. The resulting one-particle perturbation satisfies the assumptions of the general results. We can therefore conclude that the relative entropy of the perturbed state with respect to the Unruh state is finite and is given by the trace formula obtained in Section~\ref{s:5}. The preservation of the vacuum component on past null infinity is also the relevant condition in the criterion of Fredenhagen and Haag for the late-time Hawking radiation phenomenon   \cite{Fredenhagen_Haag}.

\item \emph{Localized perturbation of the mass.} We consider a massive scalar field in four-dimensional Minkowski spacetime with a smooth, spatially localized and time-independent perturbation of its mass. The corresponding one-particle dynamics is generated by a perturbed self-adjoint Hamiltonian . For sufficiently small coupling, we use a resolvent representation of the square root to obtain an integral-kernel estimate for the associated one-particle perturbation. Since the Fourier transform of the spatial perturbation is rapidly decreasing, these estimates imply that the assumptions required by the general theorems are satisfied. This gives a second concrete class of perturbations for which the relative entropy can be calculated by the one-particle formula.
\end{enumerate}

The structure of the paper is the following: in Section \ref{s:2} we model the free bosonic field via the Araki self-dual formalism \cite{ArakiShiraishi1971, Araki2, ArakiYamagami1982} over spacelike compact solutions of the Klein--Gordon equation, we define the reference KMS state $\omega_\beta$ and the perturbed KMS state $\omega_\lambda$ in terms of the dynamics generated by a symplectic Hamiltonian $H(\lambda) = \CP + H_I(\lambda)$ on the one-particle Hilbert space. \\
Under analyticity and boundedness/Hilbert--Schmidt assumptions  (see Assumptions \ref{2A1} and \ref{2A2}) on $H_I$, we show that the perturbed dynamics is unitarily implementable on the von Neumann algebra $\KM_\beta$ and represented in the interaction picture by a unitary cocycle generated by an affiliated quadratic interaction Hamiltonian $\hat{H}$. In Section \ref{s:3}, we want to extend both states to the von Neumann algebra $\KM_\beta$ or, equivalently, prove that the two states are quasi-equivalent \cite{Bratteli_RobinsonII, ArakiYamagami1982}. By exploiting the Araki--Yamagami criterion \cite{ArakiYamagami1982} we prove that, under some other regularity conditions on the interaction (see Assumptions \ref{2A2} and \ref{2A3}), the two states can be extended to $\KM_\beta$. In Section \ref{s:4}, using Araki's formula for relative entropy \cite{OhyaPetz2004} and  using its perturbative expansion \cite{Pinamonti_Fredenhagen}, we manage to prove that the relative entropy of the states we defined is finite and can be written in closed form as in \eqref{I:1}.
In Section \ref{s:5} we prove that in the physical settings stated above, the perturbations satisfy all the hypotheses we posed.

\section{Perturbed KMS state for bosons in Minkowski spacetime}\label{s:2}
This section reviews the construction of the $C^*$-algebra of observables for free bosonic fields in Minkowski spacetime. We recall the framework of thermal equilibrium (KMS) states and establish the foundational properties governing their perturbations.

\subsection{Weyl algebras and quasi-free states}
The kinematic framework of the theory is encoded in the Weyl algebra, characterized by the following universal property \cite{Bratteli_RobinsonII}
\begin{defi}
A symplectic vector space is a couple $(\FS,\sigma)$, where $\FS$ is a vector space and $\sigma: \FS \times \FS \rightarrow \BR$ is a bilinear antisymmetric non-degenerate form.
\end{defi}
\begin{prop}
Let $(\FS,\sigma)$ be a symplectic vector space. There exist pair $(W(\FS,\sigma), \CW)$ such that $W(\FS,\sigma)$ is a $C^*$-algebra and $\CW:\FS\rightarrow W(\FS,\sigma)$ such that
\begin{align}\label{s20:eq0}
\CW(0) = 1 && \CW(f)^\dagger = \CW(-f) && \CW(f)\CW(f') = e^{\frac{i}{2}\sigma(f,f')}\CW(f+f') && \forall f, f' \in \FS
\end{align}
with the following universal property: for any other pair $(\CA, \CW')$, where $\CA$ is a $C^*$-algebra and $\CW': S\rightarrow \CA$ satisfying
\begin{align}
\CW'(0) = 1 && \CW'(f)^\dagger = \CW'(-f) && \CW'(f)\CW'(f') = e^{\frac{i}{2}\sigma(f,f')}\CW'(f+f') && \forall f, f' \in \FS
\end{align}
 there exists a morphism of $C^*$-algebras $\varphi: W(\FS,\sigma) \rightarrow \CA$ such that $\CW' = \phi \circ \CW$.
\end{prop}
To model non-interacting physical systems, we focus on a specific class of algebraic states, called quasi-free, whose correlation functions are entirely determined by their quadratic expectations.
\begin{defi}
Let $(\FS,\sigma)$ be a symplectic vector space and $(W(\FS,\sigma), \CW)$ the associated Weyl structure. A state $\omega: W(\FS,\sigma) \rightarrow \BC$ is quasi-free if and only if there exists a real scalar product $\mu$ on $\FS$ such that
\begin{align}
\omega(\CW(f)) = e^{-\frac{\mu(f,f)}{2}} && \frac{1}{4}|\sigma(f,g)|^2 \leq \mu(f,f)\mu(g,g) \qquad \forall f,g \in \FS
\end{align}
\end{defi}
The Gelfand-Naimark-Segal (GNS) \cite{GNS1,GNS2} construction of a quasi-free state \cite{Kay1978} yields to a Fock space representation, completely specified by the underlying one-particle geometry:
\begin{prop}
Let $\omega$ be a quasi-free state on the Weyl algebra $(W(\FS,\sigma), \CW)$ defined in terms of a scalar product $\mu$, and let $(\mathfrak{H}_\omega, \pi_\omega, \Omega_\omega)$ denote its associated GNS triple. Then, there exists a complex Hilbert space $\mathcal{H}$ and a real, injective linear embedding $\FK : \FS \to \mathcal{H}$ such that:
\begin{enumerate}[label=(\alph*)]
\item The GNS Hilbert space is given by the symmetric Fock space over $\mathcal{H}$, (i.e. $\mathfrak{H}_\omega = \Gamma_s(\mathcal{H}) := \bigoplus_{n=0}^\infty \mathcal{H}^{\odot n}$, where $\odot$ denotes the symmetrized tensor product).
\item The complex linear span of the image of $\FS$ is dense in $\mathcal{H}$, meaning $\overline{\FK (\FS) + i\FK (\FS)} = \mathcal{H}$.
\item The complex inner product on $\mathcal{H}$ defines the two-point distribution $\wpt$ via:
\begin{equation}\label{21:eq000}
\langle \FK f, \FK g \rangle_{\mathcal{H}} = \wpt(f,g) := \mu(f,g) - \frac{i}{2}\sigma(f,g) \qquad \forall f,g \in \FS
\end{equation}
\item A pair $(\FK ',\CH')$ satisfies $(b)$ and $(c)$ iff there exists a Hilbert space isomorphism $\FR: \CH \rightarrow \CH'$ such that $\FR\circ \FK  = \FK '$
\end{enumerate}
The pair $(\mathcal{H}, \FK )$ is called one-particle structure of the state, and $\mathcal{H}$ is the one-particle Hilbert space.
\end{prop}
\begin{rem}
Since the symplectic form is fixed, a positive two-point distribution $\omega^{(2)}$ whose real part is symmetric defines a quasi-free state with associated scalar product $\mu(\cdot, \cdot) := \R(\omega^{(2)}(\cdot, \cdot))$.
\end{rem}
Now let us consider a scalar QFT in d-dimensional Minkowski spacetime $\BM_d$, with coordinates $(t, \bold x)$ and metric $\eta = \diag(-1,1...1)$. The observable algebra we are considering is the Weyl algebra $W(\Sol_c(\BM), \sigma)$ constructed over the symplectic space $(\Sol_c(\BM), \sigma)$, where $\Sol_c(\BM)$ are real valued smooth spatially compact solutions of the Klein-Gordon equation, while $\sigma$ is the non degenerate symplectic form defined by
\begin{align}
\sigma(f,g) = \int_{\Sigma} \left(f(\hat{\bold{n}}\cdot \nabla) g - g(\hat{\bold{n}}\cdot \nabla) f \right)d\Sigma \qquad \forall f,g \in \Sol_c(\BM)
\end{align}
where $\Sigma$ is a Cauchy surface and $\hat{\bold{n}}$ is its orthogonal, normalized, future directed vector. The symplectic form does not depend on the Cauchy surface \cite{Wald}; therefore, for simplicity we shall consider the Cauchy surface defined by the equation $t=0$.\\
The time evolution is described by the one parameter group of symplectomorphisms $L$, defined by
\begin{align}\label{21:eq00}
L: \; &\BR\times\Sol_c(\BM) \longrightarrow \Sol_c(\BM)  
&(t,f) \longmapsto L_t(f):= f\circ \FT_\tau 
\end{align} 
Where $\FT_\tau$ is the translation by $(-\tau, \bold{0})$ (i.e. $\FT_\tau f(t,\bold{x}) = f(t-\tau,\bold{x})$).\\

\subsection{KMS states on d-dimensional Minkowski spacetime}
We are interested in specific states on the observable algebra: KMS states. From the physical point of view, they are generalizations of equilibrium states in the canonical ensemble (Gibbs states) \cite{HWW_KMS}. 
Mathematically they are defined by the following property.
\begin{defi}
A $C^*$-dynamical system is a pair $(\mathcal{A}, \alpha)$ consisting of a $C^*$-algebra $\mathcal{A}$ and a strongly continuous one-parameter group of automorphisms $\alpha: \mathbb{R} \to \textnormal{Aut}(\mathcal{A})$.
\end{defi}
\begin{defi}\label{21:def1}
A state $\omega:\CA \rightarrow \BC$ is a \emph{KMS state} at inverse temperature $\beta > 0$ with respect to $\alpha$ if and only if the following conditions are satisfied for every $A, B \in \CA$:
\begin{itemize}
    \item The function $F^\omega_{A,B}: \BR \ni t \mapsto \omega(A \, \alpha_t(B)) \in \BC,$
    has an analytic continuation to the complex strip $D_\beta = \{ z \in \BC \;|\; 0 <\I(z) < \beta \}$.
    \item The analytic continuation of $F^\omega_{A,B}$ is continuous on the boundary of $D_\beta$.
    \item On the boundary, the following relation holds:
    \begin{align}
    F^\omega_{A,B}(t + i \beta) = \omega(\alpha_t(B) A),
    \end{align}
    which is referred to as the \emph{KMS condition}.
\end{itemize}
\end{defi}
For the $C^*$-dynamical system $(W(\Sol_c, \sigma), \alpha)$, with $\alpha$ given by 
\begin{align}
\alpha_t(\CW(f)) := \CW(L_t f) \qquad t \in \BR,\, f \in \Sol_c(\BM),
\end{align}
the $\alpha$-KMS state of inverse temperature $\beta>0$ is the quasi-free state defined by the two-point function 
\begin{align}\label{21:eq0}
\omega^{(2)}_{\beta}(f,g) = \int_{\BR^d}\frac{d^dp}{(2\pi)^d}\delta(p^2 + m^2)\frac{\sign(p_0)}{1-e^{-\beta p_0}}\overline{\hat{f}(p)}\hat{g}(p) \qquad \forall f,g \in \Sol_c(\BM) && p^2 := - p_0^2 + \sum_{n=1}^{d-1}p_n^2,
\end{align}
where $\delta$ is the delta function and the hat denotes the Fourier transform on $\BM$
\begin{align}
\hat{f}(p) = \SF\{f\}(p) = \int_{\BM}d^dx e^{-i(\bold{p}\cdot\bold{x} - p_0t)}f(t,\bold{x}) \qquad \forall p \in \BM.
\end{align}
The one-particle structure $(\CH_\beta, \FK_\beta)$ relative to this state is the following \cite{Araki_Woods}
\begin{align}
\CH_\beta := \kh_\beta \oplus \overline{\kh_\beta} && \kh_\beta := L^2\left(\BR^{d-1}, \frac{d^{d-1}p}{(2\pi)^{d-1}}\frac{ \coth\left(\frac{\beta  w_p}{2}\right)}{2 w_p}\right)
\end{align}
\begin{align}
\FK_\beta f := \left(\sqrt{\frac{1 + T}{2}}\hat{f}_+, \sqrt{\frac{1-T}{2}}\overline{\hat{f}_+}\right) && T := \tanh\left(\frac{\beta \hat w_p}{2}\right) && \hat{f}_+ := \restr{\hat{f}}{p_0  =  w_p}
\end{align}
with $ w_p:= \sqrt{\bold{p}^2 + m^2}$, $\hat w_p$ denotes the multiplicative operator and $\overline{\kh}_\beta$ denotes the complex conjugate Hilbert space.\\
The two components of $\CH_\beta$ arise from the decomposition of solutions of the Klein-Gordon equation into positive and negative frequencies. Defining $\CP := \diag(\hat w_p, -\hat w_p)$, in the following discussion we shall often write the one particle structure $(\CH_\beta, \FK_\beta)$ as 
\begin{align}\label{21:eq1}
\CH_\beta = L^2\left(\BR^{d},\coth\left(\frac{\beta \abs {\CP }}{2}\right) \delta(p^2+m^2)\frac{d^dp}{(2\pi)^{d-1}}\right)  && \FK_\beta = \sqrt{1+\hat T} \circ \SF && \hat T := \tanh\left(\frac{\beta \CP }{2}\right),
\end{align}
which is convenient formal notation to write the elements of $\CH_\beta$ and the operators on $\CH_\beta$ in a more compact way. Denoting with $P$ the projector into the positive spectrum of $\CP $, elements of $\kh_\beta\oplus 0$ (resp. $0\oplus \overline{\kh_\beta}$) correspond to elements of $\Ran(P)$ (resp. $\Ran(1-P)$).\\
On the one particle Hilbert space, the symplectic form is implemented as follows
\begin{align}
\sigma(f,g) = \mu(\FK_\beta f, J_\beta \FK_\beta g) = -2\I\braket{\FK_\beta f, \FK_\beta g} \qquad \forall f,g \in \Sol_c(\BM) && J_\beta = i\,\sign(\CP ).
\end{align}
The dynamics \eqref{21:eq00} is implemented in the one-particle Hilbert space by the one parameter group of unitaries
$U_t :\; \BR \ni t\mapsto e^{it\CP } \in B(\CH_\beta)$, where $\CP $ is the multiplicative operator.\\ 
This work is devoted to establishing a closed and convergent perturbative formula for the relative entropy (in the sense of Araki) between bosonic quasi-free states. Because the definition of relative entropy depends heavily on the underlying operator algebraic structure, a precise characterization of our working von Neumann algebra is required. We began with the abstract Weyl $C^*$-algebra $W(\Sol_c(\BM), \sigma)$ over the symplectic phase space $(\Sol_c(\BM), \sigma)$. By fixing a reference quasi-free state $\omega_\beta$, we obtain the corresponding GNS representation on the symmetric Fock space $\Gamma_s(\mathcal{H}_\beta)$. The analysis in this paper is conducted within the resulting von Neumann algebra 
\begin{align}
\KM_\beta := \pi_{\beta}(W(\Sol_c(\BM), \sigma))'' =  \overline{\pi_{\beta}(W(\Sol_c(\BM), \sigma))}
\end{align}
where the closure is taken in the strong operator topology. 
The next proposition is necessary to clarify the mathematical and physical setting.
\begin{prop}\label{21:prop1}
Let $\Gamma_s(\CH_\beta)$ be the symmetric Fock space constructed over $\CH_\beta$. The following statements hold
\begin{enumerate}[label=(\alph*)]
\item 
$\overline{\pi_\beta(W(\Sol_c(\BM), \sigma))} = \overline {\mathrm{span}_\BC\left\{e^{i\phi(I_\beta f)}\in  B(\Gamma_s(\CH_\beta))\; |\; f \in \kh_\beta \right\}}$, where both closures are taken in the strong operator topology of $B(\Gamma_s(\CH_\beta))$, where 
\begin{align}
\phi(f_1,\overline{f_2}) := \frac{1}{\sqrt{2}} \left(a^\dagger(f_1\oplus 0) + a^\dagger (\overline{f_2}\oplus 0)  + h.c.\right) \qquad \forall (f_1, \overline{f_2}) \in \CH_\beta
\end{align}
is the self-adjoint field operator, $a$ and $a^\dagger$ are the standard creation and annihilation operators on $\Gamma_s(\CH_\beta)$ and
\begin{align}\label{22:eq00}
I_\beta f := \left(\sqrt{1+T}f, \sqrt{1-T}\overline{f}\right) && \forall f \in \kh_\beta
\end{align}
\item The cyclic vector associated to the GNS representation of $\omega_\beta$ is also separating. Furthermore, defining $\pi':W(\Sol_c(\BM),-\sigma) \rightarrow B(\Gamma_s(\CH_\beta))$ by its action on the generators,
\begin{align}
\pi'(\CW(f)) := e^{i\phi(I'_\beta f)} && I'_\beta f:= \left(\sqrt{1-T}\hat f_+,\sqrt{1+T}\overline{\hat f_+}\right) \qquad \forall f \in \Sol_c(\BM), \; \forall p \in \BR
\end{align}
then $\overline{\pi_\beta(W(\Sol_c(\BM), -\sigma))}' = \overline{\pi'(W(\Sol_c(\BM), \sigma))}$.
\end{enumerate}
\end{prop}
\begin{proof}
$(a)$ For every $f \in \kh_\beta$, there exists a sequence $\{f_n\}_{n \in \mathbb{N}}$ in $\Sol_c(\BM)$ such that $\FK_\beta f_n \xrightarrow{n \to \infty} I_\beta f$ in the norm topology on $\CH_\beta$.\\
Since $\pi_\beta \circ \CW : \Sol_c(\BM) \longrightarrow \pi_\beta(W(\Sol_c(\BM),\sigma))$ is continuous with respect to the strong operator topology of $B(\Gamma_s(\CH_\beta))$ and the topology induced by $\braket{\FK_\beta\cdot, \FK_\beta\cdot}_{\CH_\beta}$, we get $e^{i\phi(I_\beta f)} \in \overline{\pi_\beta(W(\Sol_c(\BM), \sigma))} = \pi_\beta(W(\Sol_c(\BM), \sigma))''$. The first statement immediately follows.\\
$(b)$ The separability of the cyclic vector associated with the GNS representation of $\omega_\beta$ follows from the fact that the state $\omega_\beta$ is not pure ($|T| \neq 1 $). The last part of the statement follows from the fact that $I_\beta\kh_\beta^{\perp\sigma_\beta}:=\{f \in \CH_\beta \;|\; \mu_\beta(f,J_\beta g)=0 \;\forall g \in I_\beta\kh_\beta\} = I'_\beta\kh_\beta$.

\end{proof}

\subsection{Definition of the perturbed state}

We define the perturbed state within the self-dual algebra formalism introduced by Araki \cite{ArakiYamagami1982,Araki2}, which is equivalent to the formalism of Weyl algebras (see Theorem \ref{22:th1}). We first describe the perturbed time evolution as a one-parameter group of symplectomorphisms acting on the space of configurations. This group induces a corresponding dynamics $\alpha_\lambda$ on the Weyl algebra $W(\Sol_c(\BM), \sigma)$. We then construct the two-point function of the $\alpha_\lambda$-KMS state as a self-adjoint bounded operator on $\CH_\beta$.

Following the construction developed in \cite{ArakiYamagami1982,Araki2}, we begin by introducing the complex vector space $\Sol_c(\BM) \cong \Cinfc{\BR^{d-1},\BC} \oplus \Cinfc{\BR^{d-1},\BC}$, which is the complexification of the space of spacelike compact solutions.
Throughout the following discussion, it will be more convenient to work in the Fourier representation rather than in position space. Accordingly, we denote by $K \subset \SSS(\BR^{d-1},\BC) \oplus \SSS(\BR^{d-1},\BC)$ the image\footnote{Here $K$ is serving as the direct sum of test function spaces for creation and annihilation operators} of the above space into the doubled space of Schwartz functions under the Fourier transform and regard it as a complex vector space equipped with the scalar product defined below.
\begin{align}\label{22:eq0}
\braket{(f_+, f_-), (g_+, g_-)} := \int_{\BR^{d-1}}\frac{d^{d-1}p}{(2\pi)^{d-1}}\frac{1}{2 w_p}\left(\overline{f_+}(p)g_+(p) + \overline{f_-}(p)g_-(p)\right)  \qquad \forall;(f_+, f_-) ,(g_+, g_-) \in K
\end{align}

The space $K$ is equipped with the complex conjugation $\CC: K \ni (f_+,f_-) \mapsto (\overline{f_-}, \overline{f_+}) \in K$ and with the hermitian indefinite inner product $\gamma$ defined by
\begin{align}\label{22:eq01}
\gamma((f_+, f_-), (g_+,g_-)) = \int_{\BR^{d-1}}\frac{d^{d-1}p}{(2\pi)^{d-1}}\frac{1}{2 w_p}\left(\overline{f_+}(p)g_+(p) - \overline{f_-}(p)g_-(p)\right)
\end{align}
When restricted to the real subspace, $\gamma$ is purely imaginary valued, indeed, consistently with \eqref{22:eq1.5}, the symplectic form differs from $\gamma|_{\R(K)}$ by a factor $i$.\\
The self-dual algebra $\KA(K, \CC, \gamma)$ is the unital $*$-algebra generated by $\FB(f)$, $f \in K$ quotient the ideals generated by $\FB(f)^*\FB(g) - \FB(g)\FB(f)^* - \gamma(f,g)1$ and $\FB(\CC f) - \FB(f)^*$, $f,g \in K$.\\
The two point function of the KMS state is defined on $K$ by
\begin{align}
\omega^{(2)}_{\beta}((f_+, f_-), (g_+, g_-)) := \int_{\BR^{d-1}}\frac{d^{d-1}p}{(2\pi)^{d-1}}\frac{1}{2 w_p}\left(\overline{f_+}(p)\frac{1}{1-e^{-\beta w_p}}g_+(p) + \overline{f_-}(p)\frac{1}{e^{\beta w_p}-1}g_-(p)\right)
\end{align}
for every $f_+, f_- ,g_+, g_- \in \FS(\BR^{d-1},\BC)$,
while the scalar product $(\cdot, \cdot)_\beta$ associated with the KMS state $\omega_\beta$ is defined by
\begin{align}\label{22:eq1.25}
(f,g)_\beta = \int_{\BR^{d-1}}\frac{d^{d-1}p}{(2\pi)^{d-1}}\frac{\coth\left(\frac{\beta  w_p}{2}\right)}{2 w_p}\left(\overline{f_+}(p)g_+(p) + \overline{f_-}(p)g_-(p)\right)
\end{align}
for every $f = (f_+, f_-) , g = (g_+, g_-) \in K$.\\
The doubled space of test functions, completed with respect to the norm induced by the scalar product $(\cdot, \cdot)_\beta$, is $\CH_\beta$. Both $\CC$ and $\gamma$ extend uniquely by continuity to $\CH_\beta$, and we use the same notation for these extensions.\\
The next proposition, stated in \cite{ArakiShiraishi1971} for pure states, serves as a connection between the approach based on Weyl algebras and the one based on the self dual algebra.
\begin{theorem} \label{22:th1}\textnormal{\textbf{\cite{ArakiShiraishi1971}}}
Let $\KA(K, \CC, \gamma)$ be a self-dual algebra and let $\hat \omega$ be a non pure quasi-free state on it, with two-point function $\wpt$ and associated scalar product $\mu$. The GNS representation of $\KA(K, \CC, \gamma)$ is a quadruple $(\KH_\omega, D_\omega, \hat \pi_\omega, \Omega_\omega)$. For every $f \in \R (K)$, the sum
\begin{align}
\sum_{n=0}^{\infty}\frac{i^n \hat \pi_\omega (B(f))^n}{n!}
\end{align}
strongly converges in $D_\omega$. Its closure, denoted by $\CW_\omega(f)$, is unitary and satisfies
\begin{align}\label{22:eq1.5}
\CW_\omega(f_1)\CW_\omega(f_2) &= e^{-\frac{1}{2}\gamma(f_1,f_2)}\CW_\omega(f_1+f_2) \qquad \forall f_1,f_2 \in K \nn
\brakets{\Omega_\omega, \CW_\omega(f)\Omega_\omega} &= e^{-\frac{1}{2}\wpt(f,f)} \qquad \forall f \in K
\end{align}
and $f \rightarrow \CW_\omega(f)$ is continuous with respect to the strong operator topology on $B(\KH_\omega)$ and the topology induced by $\mu$ on $K$.\\
The two-point function $\wpt|_{\R(K)}$ defines a quasi-free state $\omega$ on $ W(\R(K), i\gamma|_{\R(K)})$. The GNS triple associated to $\omega$ is $(\KH_\omega, \pi_\omega, \Omega_\omega)$, where
\begin{align}
\pi_\omega: W(\R(K), i\gamma|_{\R(K)}) \rightarrow B(\KH_\omega)
\end{align}
is the $C^*$-algebra homomorphism defined by $\pi_\omega(\CW(f)) = \CW_\omega(f)$, $\forall f \in \R(K)$.
\end{theorem}

The aim of this work is to derive a closed formula for the relative entropy in terms of the one-particle data of the two states. We therefore restrict to the case in which the perturbed dynamics defining the interacting KMS state \cite{Drago_Pinamonti_Faldino} is implementable in the GNS representation of the reference KMS state. We first recall the basic notions concerning Bogoliubov automorphisms \cite{Araki1971,Araki2,ArakiYamagami1982, Shale}.

Let $L$ be a bounded operator on $K$. We say that $L$ is real if it commutes with the complex conjugation $\CC$, and symplectic if
it satisfies $\gamma(L\cdot,L\cdot) = \gamma(\cdot,\cdot)$. The set of invertible bounded real symplectic operators forms a group that we denote with $Sp(K)$.

To define the perturbed dynamics rigorously on the Weyl algebra $\KGA$ and, consequently, on the von Neumann algebra $\KM_\beta$, we first define the dynamics on the real subspace of $K$. Indeed, by Theorem 5.2.8 of \cite{Bratteli_RobinsonII} and Chapter 5 of \cite{Araki1971}, every operator $L\in Sp(K)$ induces a unique $C^*$-automorphism $\alpha_L$ on $W(\R(K), i\gamma|_{\R(K)})$. This automorphism is characterized by its action on the Weyl generators:
\begin{equation}
\alpha_L(\CW(f)) = \CW(Lf), \quad \forall f \in \R(K)
\end{equation}

To define the interacting time evolution, we consider a strongly continuous one-parameter group of real symplectic operators $L: \BR \rightarrow Sp(K)$, with the interaction parameter $\lambda$ entering through the generator. The corresponding one-parameter group of $*$-automorphisms $\alpha^\lambda:\BR \rightarrow \Aut(W(\R(K), i\gamma|_{\R(K)}))$ is uniquely determined by
\begin{equation}
\alpha^\lambda_t(\CW(f)) = \CW(L_t f), \quad \forall t \in \mathbb{R}, \forall f \in \R(K)
\end{equation}
In quantum field theory, the evolution operator $L_t$ is typically generated by a real, time-independent symplectic Hamiltonian $H$ (i.e. $\gamma(H\cdot, \cdot) = \gamma(\cdot, H\cdot)$) acting on $K$. We therefore consider the evolution
\begin{align}\label{22:eq2}
L_t := e^{itH(\lambda)} \quad \forall t \in \BR && H(\lambda) := H_{free} + H_I(\lambda) \quad \forall \lambda \in D
\end{align}
where $\lambda$ is the perturbation parameter, $D$ is an open neighborhood of $0$, $\hat w_p = \sqrt{\bold{\hat{p}}^2 + m^2}$, $H_{free} := \CP $ and $H_I(\lambda)$ is an imaginary\footnote{If $\CC L_t \CC = L_t$, then must be $\CC H_I\CC= -H_I$} linear operator valued function such that $\gamma(H\cdot, \cdot) = \gamma(\cdot, H\cdot)$. The Hamiltonian is therefore of the form
\begin{align}\label{22:eq2.15}
H(\lambda) = H_{free} + H_I(\lambda) = \CP  + \begin{pmatrix} h(\lambda) & -\overline{v(\lambda)} \\
 v(\lambda) & -\overline{h(\lambda)} \end{pmatrix} \qquad \forall \lambda \in D
\end{align}
with $h(\lambda)^\dagger = h(\lambda)$ and $v(\lambda)^\dagger = \overline{v(\lambda)}$.
To extend this dynamics to the von Neumann algebra $\KM_\beta$, we require its implementability in the GNS representation associated to $\omega_\beta$. In the literature there are many conditions for the implementability of symplectomorphisms on GNS representations \cite{Shale, HoneggerRieckers, ArakiShiraishi1971}, but usually formulated for pure states, in the following we formulate a proposition which is valid also for non-pure states.

\begin{ass}\label{2A1}
The operator-valued functions $h(\lambda), v(\lambda)$ are real-analytic in an open neighborhood $D$ of $\lambda=0$ and satisfy $h(0) = 0,\, v(0) = 0$. Defining 
\begin{align}
G_\beta:=\frac{\sign(\CP )}{1-e^{-\beta \CP }}
\end{align}
the operator valued function $H_I$ is such that:
\begin{align}\label{22:eq2.5}
\CK(\lambda):=H_I(\lambda)\CP^{-1}  &&  \sqrt{G_\beta} H_I(\lambda)\sqrt{\CC G_\beta \CC} 
\end{align}
where $\CP^{-1}$ is defined trough the spectral calculus, extend to $\CH_\beta$ respectively to a bounded operator and to a bounded Hilbert-Schmidt operator, for every $\lambda \in D$.
\end{ass}
The first condition in equation \eqref{22:eq2.5} ensures that the operator $\CK(\lambda)$ is bounded on $\CH_\beta$. In the massive case, this is weaker than requiring the perturbation $H_I$ itself to be bounded ($\CP ^{-1} \in B(\CH_\beta)$). We formulate the condition in this form because, in the physical applications of interest, the perturbation is typically represented by a bounded operator multiplied by $\CP$.

The second condition in \eqref{22:eq2.5} provides the Hilbert-Schmidt property required by the implementability criterion. The next two propositions make this statement precise.

\begin{lemma}\label{2L0}
Let $(K, \braket{\cdot, \cdot})$ be a pre-Hilbert space, $\CC$ an anti-unitary involution and $\gamma$ a hermitian form such that $\gamma(\CC f, \CC g) = -\gamma(g, f)$, $\forall f, g \in K$. Let $\omega^{(2)}_G(\cdot, \cdot) := \braket{\cdot, G \cdot}$ be the two-point function of a non-pure state on $K$ with trivial kernel defined in terms of an hermitian operator $G$ on $K$ and define $(\cdot, \cdot)_G := \braket{\cdot, (G + \CC G\CC)\cdot}$. \\
Let $L: \BR \rightarrow Sp(K)$ be a one parameter group of real symplectic operators on $(K, \CC, \gamma)$ generated by a symplectic Hamiltonian $H = \CP + H_I$ (i.e. $L_t = e^{it(\CP+H_I)}$) with $[\CP,G]=0$.\\
Denote with $K'$ the completion of $K$ with respect to $\braket{\cdot, \cdot}$ and with $K_G$ the completion of $K$ with respect to $(\cdot, \cdot)_G$.\\
The one parameter group $L$ is implementable as a strongly continuous one parameter group of unitaries in the GNS representation of the quasi-free state $\omega_G$ if $L_t$ extends to a continuous linear operator on $K_G$ and $\sqrt{G}\,H_I\,\sqrt{\CC G\CC}$ has a continuous Hilbert-Schmidt extension to $K'$.
\end{lemma}
\begin{proof}
We first recall the construction of the GNS representation associated with $\omega_G$. Let $K_G$ be the completion of $K$ with respect to the inner product $(\cdot,\cdot)_G$. The corresponding hermitian form is given by $\braket{\cdot, (G - \CC G\CC)\cdot}$. Since
\begin{align}
|\gamma(f,g)|^2 \leq (f,f)_G(g,g)_G
\end{align}
the Riesz representation theorem yields an operator $T_G$ implementing the hermitian form, namely $\gamma(\cdot,\cdot) = (\cdot, T_G\cdot)_G$. Let $T_G=J |T_G|$ be its polar decomposition. The subspaces $\CZ := \ker(1- J)$ and $\overline{\CZ}:=\ker(1 + J)$, referred to in \cite{DG} as the holomorphic and anti-holomorphic subspaces, are orthogonal and give the decomposition $K \cong \CZ \oplus \overline{\CZ}$. With respect to this decomposition, the real subspace is
\begin{align}
\R(K) \cong \{(f,\bar{f})\in \CZ \oplus \overline{\CZ}\;|\; f \in \CZ\}.
\end{align}
The GNS Hilbert space is therefore $\Gamma_s(K_G)\cong\Gamma_s(\CZ \oplus \overline{\CZ})$, and the GNS representation $\pi_G$ acts on the Weyl generators according to
\begin{align}
\pi_G(\CW(f)) =  e^{i\hat \pi_G(L(f))}  \qquad \forall f\in \R(K)
\end{align}
Where $\hat \pi_G$ is GNS representation of the self-dual algebra $\KA(K, \CC,\gamma)$ associated to $\omega_G$ i.e.
\begin{align}
\hat\pi_G(\FB(f)) = \phi\left(\sqrt{\frac{1+T_G}{2}}f\right)  && \phi(f):=\frac{1}{\sqrt{2}}(a(\bar{f}) + a^\dagger(f) )
\end{align}

In the pure-state case, the operator $\Pi:=\sqrt{\frac{1+T_G}{2}}$ is a projection. For such states, a sufficient implementability condition for a symplectomorphism $L$ is that $\Pi L(1-\Pi)$ is Hilbert-Schmidt (Corollary 5.6 of \cite{Araki1971}).

For the non-pure state considered here, we therefore pass to a purification \cite{ArakiShiraishi1971,Kay1985Purification}. Following \cite{ArakiShiraishi1971, Araki1971}, we introduce an auxiliary quasi-free state $\omega_{\hat{G}}$ on the enlarged self-dual algebra $\KA(\hat K_G, \CC \oplus \CC, \gamma \oplus -\gamma)$, where $\hat K_G := K_G \oplus K_G$, equipped with the scalar product
\begin{align}
(f_1\oplus f_2, g_1 \oplus g_2)_{\hat{G}} := &(f_1, g_1)_G  + (f_1, (1+T_G)^{1/2}(1-T_G)^{1/2}g_2)_G + \qquad \forall f_1, f_2, g_1, g_2 \in K_G 
\nn + & (f_2, (1+T_G)^{1/2}(1-T_G)^{1/2}g_1)_G + (f_2, g_2)_G  
\end{align}
Relatively to this scalar product, there exist a self-adjoint operator $\hat T_G$ implementing hermitian form $\gamma\oplus-\gamma$. We then define the purified quasi-free state $\omega_{\hat{G}}$ through the corresponding projection $\Pi_G:=\frac{1}{2}(1_{K_G}+\hat T_G)$, as in Lemma 6.1 of \cite{Araki1971}.

By construction, the GNS representation of $\omega_{\hat{G}}$ coincides with the original representation $\hat \pi_G$ upon restriction to the first summand. More precisely, the GNS Hilbert space associated to $\omega_{\hat{G}}$ is $\Gamma_s(K_G)$, the restriction of $\wpt_{\hat{G}}$ to $K_G\oplus0$ is $\omega^{(2)}_G$, and the restriction of $\hat \pi_{\hat{G}}$ to the subalgebra $\KA(K_G\oplus 0, \CC \oplus \CC, \gamma \oplus -\gamma)$ is $\hat \pi_G$. These are precisely the properties of the doubled realization described in \cite{ArakiShiraishi1971, Araki1971}.

Consequently, every symplectic operator $R$ acting on $K_G$ is implementable on $\Gamma_s(K_G)$ if and only if the corresponding symplectic operator
\[
\hat{R}=\begin{pmatrix}
R & 0 \\
0 & R
\end{pmatrix}
\]
on $\hat K_G$ is implementable in the purified representation.

The one parameter group $L$ has image on the space bounded operators of $K$, however, to use the Hilbert-Schmidt implementability criterion cited above, we should extend $L$ to a one parameter group of bounded symplectic operators on $K_G$. 
We shall denote with $L'$, the extension of $L$ to a one parameter group of bounded operators on $K_G$ and with $H'$ the extension of $H$ to $K_G$.

We may therefore apply the Hilbert-Schmidt implementability criterion to $\Pi_G$ and $\hat{L'}_t$. Thus it is enough to analyze $\Pi_G \hat{L'}_t (1-\Pi_G)$. Let
\begin{align}
\FQ:=G^{1/2} && \FR := (\CC G\CC)^{1/2}
\end{align}
and introduce the unitary
\begin{align}
U: &\;\hat K_G \longrightarrow K' \oplus K' &
U:\begin{pmatrix}
f\\
g
\end{pmatrix} \longmapsto \begin{pmatrix}
\FQ & \FR \\
-\FR & -\FQ
\end{pmatrix} \begin{pmatrix}
f\\
g
\end{pmatrix}  
\end{align}
satisfying
\begin{align}
U \Pi_G U^\dagger = \begin{pmatrix}
1 & 0 \\
0 & 0
\end{pmatrix} && 
U (1_{K_G}-\Pi_G) U^\dagger = \begin{pmatrix}
0 & 0 \\
0 & 1
\end{pmatrix}
\end{align}
It follows that
\begin{align}
\norm{\Pi_G \hat H_I' (1_{K_G}-\Pi_G)}_{2,\hat K_G} = \norm{\begin{pmatrix} 
1 & 0 \\
0 & 0
\end{pmatrix}U \hat{H}_I' U^\dagger \begin{pmatrix}
0 & 0 \\
0 & 1
\end{pmatrix}}_{2, K' \oplus K'}  = \nn = 
\frac 12\norm{\sqrt{G}H_I\sqrt{\CC G\CC}-\sqrt{\CC G\CC}H_I\sqrt{G}}_{2,K'} \leq 
\norm{\sqrt{G}H_I\sqrt{\CC G\CC}}_{2,K'} 
\end{align}
where $\hat{H}_I'=\begin{pmatrix}
H_I' & 0 \\
0 & H_I'
\end{pmatrix}$.
Since
\begin{align}
[\Pi_G,\hat H_I'] = \Pi_G \hat H_I'(1-\Pi_G)-(1-\Pi_G)\hat H_I'\Pi_G,
\end{align}
and the second term is the conjugate of the first, denoting with $\KS_2$ the Hilbert-Schmidt class, we obtain $[\Pi_G,\hat H_I']\in \KS_2(\hat K_G)$. The one-parameter group generated by $\hat{H'}$ then satisfies the Duhamel identity
\begin{align}
[\hat L'_t, \Pi_G]=\hat L'_t\Pi_G-\Pi_G \hat L'_t = i\int_0^t \hat L'_s[\hat H_I,\Pi_G]\hat L'_{t-s}\,ds \; \in \;\KS_2(\hat K_G)
\end{align}
Finally, from 
\begin{align}
[\Pi_G, L'_t](1-\Pi_G) = \Pi_G L'_t (1-\Pi_G)
\end{align}
follows $\Pi_G L'_t (1-\Pi_G) \in \KS_2(\hat K_G)$, which gives the desired implementability. The strong continuity immediately follows from
\begin{align}
\lim_{t\rightarrow 0}\norm{[\Pi_G, L'_t]}_{2,K'}=0
\end{align}
completing the proof.
\end{proof}
\begin{cor}\label{2C2}
Let $\CK$ an operator valued function satisfying Assumptions \ref{2A1}, $P$ the projector on the positive part of the spectrum of $\CP $ and $Q:= 1-P$, then 

\begin{enumerate}[label=(\alph*)]
\item $P\CK Q $ and $Q\CK P$ extend to Hilbert-Schmidt valued functions on $\CH_\beta$.
\item $P\CK \hat T^{-1}\CP Q $ and $Q\CK \hat T^{-1}\CP P$ extend to Hilbert-Schmidt valued functions on $\CH_\beta$.
\end{enumerate}
\end{cor}
\begin{proof}
$(a)$ Define $d\mu := \delta(p^2 + m^2)\frac{d^{d}p}{(2\pi)^d}$, fix $\lambda \in D$ and from now on, drop the dependence on $\lambda$ of $\CK$. Assumption \ref{2A1} implies that $\sqrt{G_\beta}\CK\CP \sqrt{\CC G_\beta \CC}$ is Hilbert-Schmidt on $L^2\left(\BR^d, d\mu\right)$. Then the operator $\sqrt{G_\beta}\CK\CP \sqrt{\CC G_\beta \CC}$ must have an $ L^2\left(\BR^d\times\BR^d, d\mu\times d\mu\right)$ kernel. As a consequence $\CK$ has a kernel $\hat{\CK}$ lying in $L^2\left(\BR^d \times \BR^d, \frac{\sign(q_0)}{1-e^{-\beta q_0}}d\mu_q \times \frac{p_0}{e^{\beta p_0}-1}d\mu_p\right)$.\\
The kernel of the closure $\tilde\CK$ of $\CK$ in $\CH_\beta$ is $(q,p)\rightarrow \hat\CK(q,p)\tanh\left(\frac{\beta w_p}{2}\right)$. Hence, we can bound the Hilbert-Schmidt norm of $P \tilde\CK Q$ as
\begin{align}
\norm{P \tilde{\CK}Q}_{2, \CH_\beta} = &
\int_{\BR^{d-1}\times\BR^{d-1}}\frac{d^{d-1}pd^{d-1}q}{4 w_pw_q(2\pi)^{2d-2}}\coth\left(\frac{\beta w_q}{2}\right)\tanh\left(\frac{\beta  w_p}{2}\right)\abs{\hat\CK(q,p)}^2 \leq \nn \leq &
\int_{\BR^{d-1}\times\BR^{d-1}}\frac{d^{d-1}pd^{d-1}q}{4 w_pw_q(2\pi)^{2d-2}}	\frac{1}{1-e^{-\beta w_q}}	\frac{ w_p^2}{1-e^{-\beta  w_p}}\abs{\hat\CK(q,p)}^2  \cdot \nn & \qquad\qquad\qquad \cdot 
\coth\left(\frac{\beta w_q}{2}\right)(1-e^{-\beta w_q})\frac{\tanh\left(\frac{\beta  w_p}{2}\right)(1-e^{-\beta  w_p})}{ w_p^2} \leq
C \norm{\sqrt{G_\beta}\CK\sqrt{\CC G_\beta\CC}}_{2,K}
\end{align}
where 
\begin{align}
C := \sup\left\{\coth\left(\frac{\beta w_q}{2}\right)(1-e^{-\beta w_q})\frac{\tanh\left(\frac{\beta  w_p}{2}\right)(1-e^{-\beta  w_p})}{ w_p^2} \quad\Bigg |\quad  w_p>m, \; w_q>m\right\}
\end{align}
is finite also when $m=0$. Observing that $\CC$ extends to an anti-unitary on $\CH_\beta$, we have
\begin{align}
\norm{Q \tilde \CK P}_{2,\CH\beta} = \norm{\CC P \tilde \CK Q \CC}_{2,\CH\beta} = \norm{P \tilde \CK Q }_{2,\CH\beta}
\end{align}
completing the first part of the proof.\\
$(b)$ Using the same argument we get,
\begin{align}
\norm{P \tilde{\CK}\hat T^{-1}\CP Q}_{2, \CH_\beta} = &
\int_{\BR^{d-1}\times\BR^{d-1}}\frac{d^{d-1}pd^{d-1}q}{(4 w_pw_q2\pi)^{2d-2}}\coth\left(\frac{\beta w_q}{2}\right)\coth\left(\frac{\beta  w_p}{2}\right) w_p^2\abs{\hat\CK(q,p)}^2 \leq \nn \leq &
\int_{\BR^{d-1}\times\BR^{d-1}}\frac{d^{d-1}pd^{d-1}q}{4 w_pw_q(2\pi)^{2d-2}}	\frac{1}{1-e^{-\beta w_q}}	\frac{ w_p^2}{1-e^{-\beta  w_p}}\abs{\hat\CK(q,p)}^2  \cdot \nn & \qquad\qquad \cdot 
\coth\left(\frac{\beta w_q}{2}\right)(1-e^{-\beta w_q})\coth\left(\frac{\beta  w_p}{2}\right)(1-e^{-\beta  w_p}) \leq
C' \norm{\sqrt{G_\beta}\CK\sqrt{\CC G_\beta\CC}}_{2,K}
\end{align}
where 
\begin{align}
C' := \sup\left\{\coth\left(\frac{\beta w_q}{2}\right)(1-e^{-\beta w_q})\coth\left(\frac{\beta  w_p}{2}\right)(1-e^{-\beta  w_p}) \quad\Bigg |\quad  w_p>m, \; w_q>m\right\}
\end{align}
is finite also when $m=0$. A similar argument can be use to get the same estimate also for $Q\CK \hat T^{-1}\CP P$, thus completing the proof.\\
\end{proof}

Every perturbation satisfying Assumption \ref{2A1} also satisfies the hypothesis of Lemma \ref{2L0} and the corresponding dynamics is unitarily implementable on $\Gamma_s(\CH_\beta)$ by a strongly continuous one-parameter group of unitary operators.

The perturbed state of interest is the KMS state associated with the dynamics generated by $H(\lambda)$. Having established the dynamics, we now characterize the GNS representation of this perturbed KMS state.

We first determine the corresponding one-particle structure. The construction that follows, however, is not available for every operator satisfying\footnote{A more general construction applies to every perturbation, here we present the simplest scenario.} Assumption \ref{2A1}. We therefore restrict in this section to the subclass
\begin{align}\label{22:eq2.75}
\CL_D(K) := \left\{ H \in \CL(K)\;\bigg| \;\norm{ \left(\hat w_p + h\right)^{-\frac{1}{2}}v\left(\hat w_p + \overline{h}\right)^{-\frac{1}{2}}} < 1 \right\}
\end{align}
where $v$ and $h$ are defined as in \eqref{22:eq2.15}. This condition is used to obtain an explicit characterization of the one-particle structure of the perturbed state. The relative entropy, however, can also be computed for perturbations outside this class, as will become clear below.

A symplectic Hamiltonian satisfying \eqref{22:eq2.75} can be diagonalized \cite{Derezinski, Nam, DG} by a bounded invertible operator $R_\lambda \in B(K)$ such that
\begin{align}\label{22:eq3}
R_\lambda H(\lambda) R^{-1}_\lambda = \begin{pmatrix} \fh_\lambda& 0 \\ 0 & -\overline{\fh_\lambda} \end{pmatrix} \qquad \forall \lambda \in D. && R_\lambda^\dagger i_0 R_\lambda =  iJ_0\qquad \forall \lambda \in D && J_0 = \begin{pmatrix} 1 & 0 \\ 0 & -1 \end{pmatrix}
\end{align}
where $\fh_\lambda$ is a positive self-adjoint operator on $\kh_\beta$.

We define the operator $\tilde{\fh}_\lambda := \fh_\lambda \oplus -\overline{\fh_\lambda}$  so that we can rewrite \eqref{22:eq3} as $R_\lambda H(\lambda) R_\lambda^{-1}= \tilde{\fh}_\lambda$. The following proposition identifies the one-particle structure of the $\alpha^\lambda$-KMS state at inverse temperature $\beta$ on $W(\Sol_c(\BM),\sigma)$.

\begin{prop}\label{22:prop2}
The $\alpha^\lambda$-KMS state at inverse temperature $\beta$ on the self-dual algebra $\KA(K, \CC, \gamma)$ is defined by
\begin{enumerate}[label=(\alph*)]
\item  The following two-point function acting on $K$ \nolinebreak
\begin{align}\label{22:eq5}
\wpt_\lambda(f,g) = \left(f,\hat T R_\lambda^{-1}\frac{1}{1-e^{-\beta \tilde \fh_\lambda}}R_\lambda g\right)_{\beta}\qquad \forall f=(f_1,f_2),g=(g_1,g_2) \in K.
\end{align}
with $\hat T = \tanh\left(\frac{\beta\CP }{2}\right)$.
\item The one-particle structure of the perturbed KMS state is  $\left(\CH_\beta, \FK_\lambda\right)$, with  $\FK_\lambda := \sqrt{\hat{T}\frac{1}{1-e^{-\beta \tilde \fh_\lambda}}}R_\lambda\circ \SF$
\end{enumerate}
\end{prop}

\begin{proof}
For any $t \in \BR$ and $f \in K$, we obtain
\begin{align}
R_\lambda B_t f = R_\lambda e^{tH(\lambda)} f = e^{it\tilde{\fh}_\lambda}R_\lambda f
\end{align}
where the last equality follows from \eqref{22:eq3} and the continuity of $R_\lambda$. Thus $e^{it\tilde{\fh}_\lambda}$ implements the perturbed time evolution on $K$ and on $\CH_\beta$.

Let $G_\lambda$ be the self-adjoint operator on $K$ implementing the two point function (i.e. $\wpt_\lambda( f,  f') = \braket{f, G_\lambda f'}$, $\forall f, f' \in K$). For every $f,f' \in K$, the operator $G_\lambda$ must satisfy
\begin{align}
\braket{f, G_\lambda f'} - \braket{f, J_0 f'} = \braket{f, G_\lambda e^{-\beta H(\lambda)}  f'}  = \braket{f, G_\lambda R_\lambda^{-1}e^{-\beta \tilde{\fh}_\lambda} R_\lambda  f'}
\end{align}
It follows that
\begin{align}
\braket{f, G_\lambda R_\lambda^{-1}(1-e^{-\beta \tilde{\fh}_\lambda})R_\lambda  f'} =  \braket{f, J_0  f'}
\end{align}
and hence
\begin{align}
G_\lambda = J_0 R_\lambda^{-1}\frac{1}{1-e^{-\beta\tilde \fh_\lambda}}R_\lambda.
\end{align}

From \eqref{22:eq3} it follows that $\sign(\tilde \fh_\lambda) = \sign(\CP )$ and that $J_0 R^{-1}_\lambda = R^\dagger_\lambda J_0$, hence $G_\lambda = R_\lambda^\dagger J_0\frac{1}{1-e^{-\beta \tilde{\fh}_\lambda}}R_\lambda$ is a positive hermitian operator.

The Hilbert space $\CH_\beta$ is the completion of $K$ with respect to $(\cdot, \cdot)_\beta$. With respect to this scalar product, the operator $\tilde{S}_\lambda$ implementing the two-point function, (i.e. $\wpt_\lambda( f,  f') = (f, \tilde G_\lambda f')_\beta$, $\forall f, f' \in K \subset \CH_\beta$), is given by
\begin{align}
\tilde{G}_\lambda = \hat T R_\lambda^{-1}\frac{1}{1-e^{-\beta \tilde \fh_\lambda}} R_\lambda  =|\hat T |R_\lambda^{\dagger} \frac{\sign(\tilde \fh_\lambda)}{1-e^{-\beta \tilde \fh_\lambda}} R_\lambda
\end{align}
where we stress that $|\hat T|R_\lambda^{\dagger}\frac{\sign(\tilde \fh_\lambda)}{1-e^{-\beta \tilde \fh_\lambda}}$ is hermitian with respect to $(\cdot, \cdot)_\beta$.\\
For point $(b)$, the claimed one-particle structure follows directly from point $(a)$ and 
\begin{align}
(\FK_\lambda f, \FK_\lambda g)_\beta=& 
\left(\sqrt{\hat{T}\frac{1}{1-e^{-\beta \tilde \fh_\lambda}}}R_\lambda \hat f, \sqrt{\hat{T}\frac{1}{1-e^{-\beta \tilde \fh_\lambda}}}R_\lambda \hat g\right)_\beta =
 \left(R_\lambda\hat f, \hat{T}\frac{1}{1-e^{-\beta \tilde \fh_\lambda}}R_\lambda\hat g\right)_\beta = \nn & = 
 \brakets{R_\lambda \hat f, \frac{\sign(\tilde \fh_\lambda)}{1-e^{-\beta \tilde \fh_\lambda}}R_\lambda\hat  g}=
\brakets{\hat f, R_\lambda^\dagger \frac{\sign(\tilde \fh_\lambda)}{1-e^{-\beta \tilde \fh_\lambda}}R_\lambda \hat g} = 
\left(\hat f, |\hat T|R_\lambda^\dagger \frac{\sign(\tilde \fh_\lambda)}{1-e^{-\beta \tilde \fh_\lambda}}R_\lambda \hat g\right)_\beta
\end{align}
valid or every $f,g \in K$, where the adjoint is taken with respect to $\braket{\cdot, \cdot}$.
\end{proof}

Proposition \ref{22:prop2} has two purposes. First, it identifies the KMS state associated with the interacting dynamics. Second, it expresses its two-point function as an operator on $\mathcal{H}_\beta$. We will use this representation to derive a perturbative expansion of the interacting KMS state in terms of operators acting on $\mathcal{H}_\beta$.

The next results establish the existence of a unique continuous extension of the operator $\hat T R_\lambda^{-1}\frac{1}{1-e^{-\beta\tilde \fh_\lambda}} R_\lambda$ and provide the perturbative expansion of this extension.

\begin{prop}\label{22:prop3}
Let
\begin{align}
&B_T(v, \lambda) := \hat TR_\lambda^{-1}\frac{e^{-v\tilde{\fh}_\lambda}}{1 - e^{-\beta\tilde{\fh}_\lambda}}R_\lambda \in \CL(\CH_\beta) \qquad \forall v \in [0,\beta],\;\forall \lambda \in D \nn
&B(v, \lambda) := \CP R_\lambda^{-1}\frac{e^{-v\tilde{\fh}_\lambda}}{1 - e^{-\beta\tilde{\fh}_\lambda}}R_\lambda \in \CL(\CH_\beta) \qquad \forall v \in (0,\beta), \;\forall \lambda \in D
\end{align}
extended by periodicity to all $v \in \BR$ (i.e. $B(v,\lambda) := B(v - k \beta, \lambda)$ with $k:=\lfloor v/\beta \rfloor$). For every $n \in \BN$, it holds
\begin{align}\label{22:eq6}
\frac{d^n}{d\lambda^n} B_T(0, \lambda) = \sum_{k+l_1 +...l_k=n}(-1)^k n!\int_{(0,\beta)^k} d^ku\; B_T\left(\beta -\sum_{j=1}^k u_j, \lambda\right) \prod_{i=1}^k\CK^{(l_i)}(\lambda)B(u_i, \lambda).
\end{align}
with $\CK(\lambda) := H_I(\lambda)\CP ^{-1}$ and $\CK^{(l)}(\lambda) :=\frac{1}{(l+1)!}\frac{d^{l+1}}{d\lambda^{l+1}}\CK(\lambda)$.
\end{prop}

\begin{proof}
We proceed by induction. For $n=1$, we derive \eqref{22:eq6} from the KMS condition. For every $f, f' \in K \subset \CH_\beta$, this condition reads
\begin{align}
(f, B_T(0, \lambda)f')_\beta - (f, \hat T f')_\beta = (f, B_T(0, \lambda)e^{-\beta H(\lambda)} f')_\beta = (f, B_T(0, \lambda)R_\lambda^{-1}e^{-\beta \tilde{\fh}_\lambda} R_\lambda f')_\beta
\end{align}
where we have used the fact that the imaginary part of $\wpt_\lambda$ is the symplectic form. Differentiating with respect to $\lambda$ and exploiting the density of $K$ in $\CH_\beta$ we get
\begin{align}
\left(\frac{d}{d\lambda}B_T(0, \lambda)\right)&R_\lambda^{-1}(1-e^{-\beta \tilde{\fh}_\lambda})R_\lambda = \nn &= B_T(0, \lambda)\left[\left(\frac{d}{d\lambda}R_\lambda^{-1}\right)e^{-\beta \tilde{\fh}_\lambda}R_\lambda + R_\lambda^{-1}e^{-\beta \tilde{\fh}_\lambda}\left(\frac{d}{d\lambda}R_\lambda\right) - R_\lambda^{-1} \frac{de^{-\beta \tilde{\fh}_\lambda}}{d\lambda}R_\lambda\right]
\end{align}
which implies
\begin{align}\label{22:eq7}
\left(\frac{d}{d\lambda}B_T(0, \lambda)\right) &= B_T(0, \lambda)R^{-1}_\lambda\left[\left(R_\lambda \frac{d}{d\lambda}R_\lambda ^{-1}\right)e^{-\beta \tilde{\fh}_\lambda} - e^{-\beta \tilde{\fh}_\lambda}\left(R_\lambda \frac{d}{d\lambda}R_\lambda ^{-1}\right) - \frac{de^{-\beta \tilde{\fh}_\lambda}}{d\lambda}\right]\frac{1}{1-e^{-\beta \tilde{\fh}_\lambda}}R_\lambda = \nn = & -B_T(0, \lambda)R_\lambda^{-1}\int_{(0,\beta)}du\; e^{-u\tilde{\fh}_\lambda}\left(\left[R_\lambda \frac{d}{d\lambda}R_\lambda ^{-1}, \tilde{\fh}_\lambda \right] + \frac{d\tilde{\fh}_\lambda}{d\lambda}\right) e^{-(\beta - u)\tilde{\fh}_\lambda}\frac{1}{1-e^{-\beta \tilde{\fh}_\lambda}}R_\lambda
\end{align}
where we have used the formula $\frac{d}{d\lambda}R_\lambda = - R_\lambda \left(\frac{d}{d\lambda} R_\lambda ^{-1}\right)R_\lambda$ and the Duhamel identity.
To identify the operator $R_\lambda \frac{d}{d\lambda}R_\lambda^{-1}$, we differentiate
\begin{align}
\tilde{\fh}_\lambda = R_\lambda H(\lambda) R_\lambda ^{-1}
\end{align}
with respect to $\lambda$. We obtain
\begin{align}
\frac{d\tilde{\fh}_\lambda}{d\lambda} = &- R_\lambda \left(\frac{d}{d\lambda} R_\lambda ^{-1}\right) R_\lambda H(\lambda) R_\lambda ^{-1} + R_\lambda \frac{dH(\lambda)}{d\lambda} R_\lambda ^{-1} + R_\lambda H(\lambda) R_\lambda ^{-1} R_\lambda \left(\frac{d}{d\lambda} R_\lambda ^{-1}\right) = \nn = & -\left[ R_\lambda \frac{d}{d\lambda} R_\lambda ^{-1}, \tilde{\fh}_\lambda\right] + R_\lambda \frac{dH(\lambda)}{d\lambda} R_\lambda ^{-1}
\end{align}
or equivalently,
\begin{align}
\left[ R_\lambda \frac{d}{d\lambda} R_\lambda ^{-1}, \tilde{\fh}_\lambda\right] + \frac{d\tilde{\fh}_\lambda}{d\lambda} = R_\lambda \frac{dH(\lambda)}{d\lambda} R_\lambda ^{-1} =R_\lambda \frac{dH_I(\lambda)}{d\lambda} R_\lambda ^{-1}
\end{align}

We can therefore express \eqref{22:eq7} in terms of $\CK(\lambda) := H_I(\lambda)\frac{1}{\CP }$:
\begin{align}
\left(\frac{d}{d\lambda}B_T(0, \lambda)\right) = &- \hat TR^{-1}_\lambda \frac{1}{1-e^{-\beta\tilde{\fh}_\lambda}}\int_{(0,\beta)}du\; e^{-u\tilde{\fh}_\lambda} R_\lambda \frac{dH_I(\lambda)}{d\lambda} R_\lambda^{-1}\frac{e^{-(\beta - u)\tilde \fh_\lambda}}{1-e^{-\beta \tilde{\fh}_\lambda}} R_\lambda = \nn = & 
-\int_{(0,\beta)}du\; \hat TR^{-1}_\lambda \frac{e^{-u\tilde{\fh}_\lambda}}{1-e^{-\beta\tilde{\fh}_\lambda}} R_\lambda \frac{dH_I(\lambda)}{d\lambda}\frac{1}{\CP }\CP R_\lambda^{-1} \frac{e^{-(\beta - u)\tilde \fh_\lambda}}{1-e^{-\beta \tilde{\fh}_\lambda}} R_\lambda = \nn = & -\int_{(0,\beta)}du\; B_T(u,\lambda)\frac{d\CK(\lambda)}{d\lambda}B(\beta-u,\lambda) = - \int_{(0,\beta)}du\; B_T(\beta- u,\lambda)\CK^{(0)}(\lambda)B(u,\lambda)
\end{align}

Applying the same argument to $B(0,\lambda)$, $B_T(v, \lambda)$ and $B(v,\lambda)$ gives
\begin{align}
\left(\frac{d}{d\lambda}B(0, \lambda)\right) = -\int_{(0,\beta)}du\; B(\beta- u,\lambda)\CK^{(0)}(\lambda)B(u,\lambda)
\end{align}
and
\begin{align}
\left(\frac{d}{d\lambda}B_T(v, \lambda)\right) = -\int_{(0,\beta)}du\; B_T(v - u,\lambda)\CK^{(0)}(\lambda)B(u,\lambda) \nn
\left(\frac{d}{d\lambda}B(v, \lambda)\right) = -\int_{(0,\beta)}du\; B(v - u,\lambda)\CK^{(0)}(\lambda)B(u,\lambda)
\end{align}
We now assume that \eqref{22:eq6} holds for some $n>1$. For simplicity, we suppress the dependence of $B_T(v,\lambda)$ on $\lambda$. We then have
\begin{align}
\frac{d^{n+1}}{d\lambda^{n+1}}& B_T(0) = \frac{d}{d\lambda}\frac{d^n}{d\lambda^n} B_T(0) = \nn
=& \frac{d}{d\lambda} \sum_{k+l_1 +...l_k=n}(-1)^k n!\int_{(0,\beta)^k} d^ku B_T\left(\beta -\sum_{j=1}^k u_j, \lambda\right) \prod_{i=1}^k\CK^{(l_i)}(\lambda)B(u_i, \lambda) = \nn
=& \sum_{k+l_1 +...l_k=n} (-1)^{(k+1)} n! \int_0^\beta du\int_{(0,\beta)^k}d^ku B_T\left(\beta - u - \sum_{i=1}^k u_i\right)\CK^{(0)}(\lambda)B\left(u\right) \prod_{i=1}^k\CK^{(l_i)}(\lambda)B(u_i) + \nn
+& \sum_{k+l_1 +...l_k=n} (-1)^{(k+1)} n! \sum_{j=1}^k\int_0^\beta du\int_{(0,\beta)^k}d^ku B_T\left(\beta - \sum_{i=1}^{k} u_i\right)\cdot \nn
& \qquad\qquad\qquad\qquad \cdot \left[\prod_{i=1}^{j-1}\CK^{(l_i)}(\lambda)B(u_i)\right]\CK^{(l_j)}(\lambda)B(u-u_j)\CK^{(0)} (\lambda)B(u)\left[\prod_{i=j+1}^k\CK^{(l_i)}(\lambda)B(u_i)\right] + \nn
& \sum_{k+l_1 +...l_k=n} (-1)^k n!(l_j+2) \sum_{j=1}^kdu\int_{(0,\beta)^k}d^ku B_T\left( \beta - \sum_{i=1}^k u_i\right)\cdot \nn
& \qquad\qquad\qquad\qquad \cdot \left[\prod_{i=1}^{j-1}\CK^{(l_i)}(\lambda)B(u_i)\right]\CK^{(l_j+1)}(\lambda)B(u_j)\left[\prod_{i=j+1}^k\CK^{(l_i)}(\lambda)B(u_i)\right] = \nn
& = \sum_{k+l_1 +...l_k=n+1}(-1)^k (n+1)!\int_{(0,\beta)^k} d^ku\; B_T\left(\beta -\sum_{j=1}^k u_j, \lambda\right) \prod_{i=1}^k\CK^{(l_i)}(\lambda)B(u_i, \lambda)
\end{align}
where in each term we perform the change of variables $v_j \rightarrow v - v_j$, identify $v$ with $v_{j+1}$, and then suitably permute the dummy variables $x_i$ so that the factors appear in the required order. The $v_j$-integration is over $(-v,\beta-v)$, but exploiting the periodicity property of the Bose factors, we can replace $v_j$ with $v_j + \beta$ for $v_j<0$.

The differentiation of a term indexed by fixed values of $k,l_1,\ldots,l_k$ with $k+l_1+\cdots+l_k=n$ produces two types of contributions. Either one of the indices $l_i$ is increased by one, or $k$ is increased by one and a new index with value $0$ is inserted at a definite position. Conversely, every contribution appearing in the expression with total degree $n+1$ is obtained in one of these ways from the terms of total degree $n$. Collecting the resulting multiplicities yields the coefficient $(n+1)!$ and the induction step follows.\\
\end{proof}
Performing the change of variables
\begin{align}
u'_i = \beta - \sum_{j=i}^n u_j \qquad \forall i \in {1...n}
\end{align}
in \eqref{22:eq6} and exploiting the periodicity properties of the Bose factors, we obtain the following expression for the $n$-th derivative of $B_T(0, 0)$:
\begin{align}\label{22:eq8}
B_T^{(n)}(0,0) = \sum_{k+l_1 +...l_k=n}(-1)^k n!\int_{(0,\beta)^k} d^ku\; B_T(u_1)\left( \prod_{i=1}^{k-1}\CK_{l_i}(\lambda)B(u_{i+1}-u_i)\right)\CK_{k}(\lambda)B(\beta -u_k)
\end{align}
This expression yields the perturbative expansion
\begin{align}
&B_T(0, \lambda) = B_T(0,0) + \sum_{n > 0} \frac{\lambda^n}{n!} B_T^{(n)}(0,0) = B_T(0,0) + \nn
& + \sum_{n > 0} \sum_{k+l_1 +...l_k=n}(-1)^k \lambda^n\int_{(0,\beta)^k} d^ku B_T(u_1)\left( \prod_{i=1}^{n-1}\CK_{l_i}(0)B(u_{i+1}-u_i)\right)\CK_{l_k}(0)B(\beta -u_n) =
\end{align}

Rearranging the sums and using the fact that $\sum_k \lambda^k\CK_k(0)$ is the expansion around zero of the analytic function $\CK(\lambda)$, we obtain
\begin{align}\label{22:eq11}
\widetilde{B_T(0, \lambda)}:= B_T(0,0) + \sum_{n > 0} (-1)^n\int_{(0,\beta)^n} d^nu\; B_T(u_1)\left( \prod_{i=1}^{n-1}\CK(\lambda)B(u_{i+1}-u_i)\right)\CK(\lambda)B(\beta - u_n)
\end{align}
At this stage, the operator defined by the series need not coincide with $B_T(0,\lambda)$, since convergence of the two series has not yet been established.

The next propositions establish the convergence of the infinite series defining $B_T(0,\lambda)$ and $\widetilde{B_T(0,\lambda)}$ under suitable assumptions on the norm of the perturbation operator.\\
Denote with $\tilde \CK$ the extension of $\CK$ to $\CH_\beta$. For every $n \in \BN$ we define the operators\footnote{The extensions to $\CH_\beta$ of operators different from $\CK$ will be denoted with the same symbol.} on $\CH_\beta$
\begin{align}\label{22:eq11.25}
&\hat B_T^{(n)}(u_1,...u_{n+1}):= B_T(u_1)\left[\prod_{i=1}^{n-1}\tilde\CK(\lambda) B(u_{i+1}-u_i)\right]\tilde \CK(\lambda) B(u_{n+1}-u_n)  && 
(u_1,...u_{n+1}) \in (0,\beta)^{n+1}\nn
&B^{(n)}_T(U) := \int_{(0,\beta)^n}d^nu \hat B_T^{(n)}(u_1,...u_n, U)  &&
U \in (0,\beta)
\end{align}
in such a way that the extension of $\widetilde{B_T(0, \lambda)}$ to $\CH_\beta$ satisfies 
\begin{align}  
\widetilde{B_T(0, \lambda)} = B_T0,0) + \sum_{n=1}^\infty (-1)^nB^{(n)}_T(\beta)
\end{align}

\begin{ass}\label{2A2}
For every $\lambda \in D$, let $\hat \CK(\lambda)$ be the kernel of $\CK(\lambda)$. The operators $\CK(\lambda)$ and the operator with kernel $|\hat \CK(\lambda)|$ extend to bounded operators $\tilde \CK(\lambda)$ and $\CK_a(\lambda)$ on $\CH_\beta$.\\
The operator $\CK_a(\lambda)$ is bounded with norm satisfying
\begin{align}
\norm{\CK_a(\lambda)}_{\CH_\beta} < \frac{1}{3}-\epsilon \qquad \forall \lambda \in D
\end{align}
for some $\epsilon > 0$.
\end{ass}

\begin{lemma}\label{2L1}
For every $v \in (0,\beta)$, the following holds
\begin{align}\label{22:eq9}
\int_0^\beta du\;B(u-v) = \int_0^\beta du\;B(v-u) = 1
\end{align}

\end{lemma}
\begin{proof}
We will prove the equality for $\int_0^\beta du\;B(v-u)$, the other one can be recovered easily applying the same procedure.\\
We know that $B$ is piecewise defined, in particular, for $u \in (-\beta, \beta)$ it has the following form
\begin{align}
B(u) = \begin{cases}
-\frac{e^{-u\CP }\CP }{1 - e^{\beta \CP }} & u \in (-\beta,0) \\
\\
\frac{e^{-u\CP }\CP }{1 - e^{-\beta \CP }} & u\in [0,\beta)
\end{cases}
\end{align}
Splitting the integral in \eqref{22:eq9} in two terms we get
\begin{align}
\int_0^\beta du\;B(v-u) =  \int_0^vdu \frac{e^{-(v-u)\CP }\CP }{1- e^{-\beta \CP }} + \int_v^\beta du \frac{e^{(u-v)\CP }\CP }{1- e^{\beta \CP }} = \frac{1- e^{-v \CP }}{1- e^{-\beta \CP }}+\frac{1-e^{(\beta-v)\CP }}{ e^{\beta \CP }-1} = 1
\end{align}
completing the proof.\\
\end{proof}

\begin{lemma}\label{2L1.5}
Let $X$ be a Hilbert--Schmidt operator and let $\CK$ satisfy Assumption \ref{2A2}. For $U \in (0,\beta)$ and $I \subset (0,\beta)^{n+1}$, define
\begin{align}
B_{T,X}^{(n)}(U,I) &:= \int_{I} d^{n}u\, \hat B_T^{(n)}(u_1,\dots,u_n,U)\,X, \\
B_X^{(n-1)}(I) &:= \int_{I} d^{n}u\, \CP  \hat T^{-1}\hat B_T^{(n-1)}(u_1,\dots,u_n)\,X,
\end{align}
where $B_T^{(n)}$ is given in \eqref{22:eq11.25}. Then $B_{T,X}^{(n)}(U,I)$ and $B_X^{(n-1)}(I)$ belong to $\KS_2(\CH_\beta)$, and
\begin{align}
\norm{B_{T,X}^{(n)}(U,I)}_2 \leq \smallnorm{\CK_a}^{n}\norm{X}_2, &&
\norm{B_{X}^{(n-1)}(I)}_2 \leq \smallnorm{\CK_a}^{n-1}\norm{X}_2 .
\end{align}
If moreover $X$ is trace class, then both operators belong to $\KS_1(\CH_\beta)$, and
\begin{align}
\norm{B_{T,X}^{(n)}(U,I)}_1 \leq \smallnorm{\CK_a}^{n}\norm{X}_1, &&
\norm{B_{X}^{(n-1)}(I)}_1 \leq \smallnorm{\CK_a}^{n-1}\norm{X}_1 .
\end{align}
\end{lemma}

\begin{proof}
Fix $I \subset (0,\beta)^{n+1}$. The Hilbert--Schmidt norm of an operator equals the $L^2$ norm of its kernel, so it suffices to bound the kernel.

Let $X_a$ be the operator with kernel $|\hat X|$, and let $\CB^{(n)}_{T,X}(I)$ be obtained from $B^{(n)}_{T,X}(I)$ by replacing $X$ and $\tilde\CK$ with $X_a$ and $\CK_a$. Define $\hat\CB^{(n)}_{T,X}(I)$ analogously from $\hat B^{(n)}_{T,X}(I)$. The integrand of $\CB^{(n)}_{T,X}(I)$ has a positive kernel, and the multiplicative kernel of $B_T(u_1)$ is bounded by $1$. Enlarging the domain of integration therefore gives
\begin{align}
\norm{B^{(n)}_{T,X}(I)}_2 &\leq
\norm{\CB^{(n)}_{T,X}(I)}_2 \leq
\norm{\CB^{(n)}_{T,X}\big((0,\beta)^{n+1}\big)}_2 \leq \nn \leq &
\norm{\int_{(0,\beta)^n} d^nu \left[\prod_{i=1}^{n-1}\CK_a B(u_{i+1}-u_i)\right]\CK_a B(u_{n+1}-u_n)\,X_a}_2 
\end{align}
By Lemma \ref{2L1}, 
\begin{align}
\int_{(0,\beta)^n}d^nu\left[\prod_{i=1}^{n-1}\CK_a B(u_{i+1}-u_i)\right]\CK_a B(u_{n+1}-u_n) = \CK_a^{n}
\end{align}
so,
\begin{align}
\norm{B^{(n)}_{T,X}(I)}_2 \leq \norm{\CK_a^{n}X_a}_2 \leq \smallnorm{\CK_a}^{n}\norm{X}_2 .
\end{align}
The same argument applied to $B^{(n-1)}_X$ yields
\begin{align}
\norm{B^{(n-1)}_{X}(I)}_2 \leq \norm{\CK_a^{n-1}X_a}_2 \leq \smallnorm{\CK_a}^{n-1}\norm{X}_2 .
\end{align}

Now let $X$ be trace class and write $X = V|X|^{1/2}|X|^{1/2}$ with $V$ a partial isometry. Then $|X|^{1/2}\in\KS_2(\CH_\beta)$ and $\norm{|X|^{1/2}}_2^2 = \norm{X}_1$. Applying the Hilbert--Schmidt bound to $V|X|^{1/2}$ and then H\"older's inequality,
\begin{align}
\norm{B^{(n)}_{T,X}(U,I)}_1
\leq \norm{B^{(n)}_{T,V|X|^{1/2}}(U,I)}_2\,\norm{|X|^{1/2}}_2
\leq \smallnorm{\CK_a}^{n}\norm{X}_1 ,
\end{align}
and likewise $\norm{B^{(n-1)}_{X}(I)}_1 \leq \smallnorm{\CK_a}^{n-1}\norm{X}_1$.
\end{proof}

\begin{theorem}\label{2th1}
If $\tilde\CK$ is a bounded operator valued function such that $\smallnorm{\CK_a}_{\CH_\beta}< 1$ uniformly in $D$, 
the infinite series \eqref{22:eq11} is absolutely convergent on $\CH_\beta$ and $B_T(0,\lambda) = \widetilde{B_T(0,\lambda)}$ for every $\lambda \in D$.
\end{theorem}
\begin{proof}
The second statement follows from the first one and the first one follows from the previous Lemma. Indeed, by Lemma \ref{2L1.5} it follows that $\smallnorm{B_T^{(n)}(\beta)}\leq \smallnorm{\CK_a}^n$ and then
\begin{align}
\norm{B_T(0,\lambda)} \leq \sum_{n=1}^\infty \norm{B_T^{(n)}(\beta)} \leq \frac{1}{1-\smallnorm{\CK_a}}
\end{align}\\
\end{proof}

\section{Quasi-equivalence between the perturbed and the reference  states}\label{s:3}
A necessary condition for the existence and finiteness of the relative entropy $S(\omega_\beta\Vert\omega_\lambda)$ is the quasi-equivalence \cite{ArakiHuzihiro1976,ArakiHuzihiro1977} between the two states. There are many equivalent definitions of quasi-equivalence of states  \cite{ArakiYamagami1982,Araki1971,Brattelli_Robinson}, in this case we are using the one of \cite{Araki1971}, which is stated for quasi-free states on Weyl algebras or, equivalently, for self-dual algebras.
\begin{defi}
Let $(W(\FS,\sigma), \CW)$ be the Weyl couple associated with a symplectic vector space $(\FS,\sigma)$ and let $\omega_1, \omega_2$ be two quasi-free states on $W(\FS,\sigma)$. Denote with $(\KH_1, \pi_1, \Omega_1)$ and $(\KH_2, \pi_2, \Omega_2)$ the GNS triples associated respectively with $\omega_1$ and $\omega_2$.\\
We say that $\omega_1$ is quasi-equivalent to $\omega_2$ ($\omega_1 \sim \omega_2$) if and only if there exists an isomorphism of von Neumann algebras $\rho: [\pi_1(W(\FS,\sigma))]'' \rightarrow [\pi_2(W(\FS,\sigma))]''$ such that $\rho\pi_1(\CW(f)) = \pi_2(\CW(f))$ for every $f \in S$.
\end{defi}
Quasi-equivalence is a necessary condition for the finiteness of relative entropy because, among all, implies that the state $\omega_\lambda$ can be extended to the von Neumann algebra $\KM_\beta = [\pi_\beta\CW(\Sol_c(\BM), \sigma)]''$.\\
Among the many necessary and sufficient conditions for quasi equivalence of two states \cite{ArakiYamagami1982,VanDaele,Brattelli_Robinson} the most convenient in our setting is the following \cite{ArakiYamagami1982}
\begin{theorem}[\textbf{\cite{ArakiYamagami1982}}]\label{23:th1}
Let $\KA(K,\CC,\gamma)$ be a self-dual algebra. Let $(\FS,\sigma)$ be the real symplectic vector space defined by $S = \R(K)$, $\sigma := i\gamma|_{\R(K)}$.\\
Let $\wpt_1,\omega_2^{(2)}$ be the two-point functions of quasi-free states $\omega_1, \omega_2$ on $W(S, \sigma)$. Then $\omega_1 \sim \omega_2$ if and only if
\begin{enumerate}[label=(\alph*)]
\item The scalar products (see \eqref{22:eq1.25}) $(\cdot, \cdot)_1$ and $(\cdot, \cdot)_2$ induce equivalent topologies on $K$.
\item If $\CH$ is the Hilbert space given by the completion of $K$ with respect to $(\cdot, \cdot)_1$ and $S_1, S_2$ are the positive operators implementing $\wpt_1, \omega_2^{(2)}$ on $\CH$, then $S_1^{1/2} - S_2^{1/2} \in \KS_2(\CH)$
\end{enumerate}
\end{theorem}
We start by verifying the first of the two conditions for $\omega_\beta$ and $\omega_\lambda$.
\begin{prop}\label{23:prop1}
Fix $\lambda \in D$. The scalar products $(\cdot, \cdot)_\beta$ and $(\cdot, \cdot)_\lambda$ associated with $\omega_\beta$ and $\omega_\lambda$ induce the same topology on $K$.
\end{prop}
\begin{proof}
The theorem holds if and only if there exists a bounded, strongly positive operator \(\tilde{B}_T(0,\lambda)\) (i.e. (i.e. $ \tilde{B}_T(0,\lambda)> \xi 1$ for some $\xi >0$) ) on \(\mathcal{H}_\beta\) such that
\begin{align}
(g ,\tilde B_T(0,\lambda)f)_\beta = (\cdot, \cdot)_{\lambda} \qquad \forall f, g \in K \subset \CH_\beta
\end{align}
Remembering that the hermitian form  $\gamma$ on $\CH_\beta$ is implemented by $\hat{T}/2$,
\begin{align}
\tilde B_T(0,\lambda) = B_T(0, \lambda) - \frac{\hat{T}}{2} = \frac 1 2 + \sum_{n > 0}(-1)^n \int_{(0,\beta)^n} d^nu\; B_T(u_1)\left( \prod_{i=1}^{n-1}\tilde\CK(\lambda)B(u_{i+1}-u_i)\right)\tilde\CK(\lambda)B(\beta - u_n)
\end{align}
from Theorem \ref{2th1} and Assumption \ref{2A2} we get
\begin{align}
\norm{\tilde B_T(0,\lambda) -  \frac{1}{2}} \leq  \frac{\smallnorm{\CK_a}}{1-\smallnorm{\CK_a}} = -1 + \frac{1}{1-\norm{\CK_a}} < -1 +\frac{3}{2 + \epsilon} = \frac{1}{2}- \frac{3\epsilon}{4-2\epsilon}
\end{align}
Then $\tilde{B}_T(0,\lambda)> \frac{3\epsilon}{4-2\epsilon}1$.\\
\end{proof}
The operators implementing the two-point functions $\wpt_\beta, \wpt_\lambda$ on $\CH_\beta$ are respectively $B_T(0,0)$ and $B_T(0,\lambda)$. Condition $(b)$ of Theorem \ref{23:th1} follows from the following proposition

\begin{ass}\label{2A3}
The operator valued functions $\tilde\CK P \hat T^{-1}\CP B\left(u\right)$, $\hat T^{-1}\CP \tilde \CK PB(u)$ and $\tilde \CK PB(u)$ have image into the trace class ideal on $\CH_\beta$ for every $u \in (0,\beta)$, and the functions
\begin{align}
n \longmapsto  \norm{B\left(\frac \beta n\right)P\tilde\CK(\lambda)}_{1, \CH_\beta}  &&
n \longmapsto  \norm{\hat T^{-1}\CP \tilde \CK(\lambda)P B\left(\frac \beta n\right)}_{1, \CH_\beta} &&
n \longmapsto  \norm{\tilde\CK(\lambda)P \hat T^{-1}\CP B\left(w\right)}_{1, \CH_\beta} &&
\end{align}
grow at most as a polynomials for $n\gg 1$, for every $\lambda \in D$. 
\end{ass}

\begin{theorem}\label{23:th2}
If $\tilde\CK$ satisfies Assumptions \ref{2A1}, \ref{2A2}, \ref{2A3}, Then, for every $\lambda \in D$,
\begin{align}
X_\lambda:=B_T(0,\lambda)^{1/2}-B_T(0,0)^{1/2} \in \KS_2(\CH_\beta)
\end{align}
\end{theorem}
\begin{proof}
Fix \(\lambda\in D\). Applying the Powers--Størmer inequality \cite{PowersStormer},
\begin{align}
\norm{A_1^{1/2} - A_2^{1/2}}^2_2 \leq \norm{A_1-A_2}_1 && \forall A_1,A_2 \in B(\CH_\beta), \quad A,B\geq 0
\end{align}
we obtain
\begin{align}
\norm{X_\lambda}^2_2 \leq \norm{B_T(0,\lambda)-B_T(0,0)}_1.
\end{align}
So we need to provide an estimate for the trace norm of the operator $B_\lambda$, 
\begin{align}
B_\lambda = \sum_{n=1}^\infty B_T^{(n)}(\beta) 
\end{align}
with
\begin{align}
B_T^{(n)}(U) :=(-1)^n \int_{(0,\beta)^n} d^nu\; B_T(u_1)\left( \prod_{i=1}^{n-1}\tilde\CK B(u_{i+1}-u_i)\right)\tilde\CK B(U - u_n) && U \in [0,\beta]
\end{align}
where for simplicity we have omitted the dependence on $\lambda$ of $\tilde\CK$.\\ 
The following proof follows the idea of the proof of Lemma 9 of \cite{Pinamonti_Fredenhagen}. We multiply each Bose factor $B$ in the expansion for the sum of the projectors $P$ and $Q:=1-P$, respectively on the positive and negative part of the spectrum of $\CP $. Then we have a decomposition of $B_\lambda^{(n)}$ into $2^{n+1}$ contributions each determined by a sequence of $n+1$ elements of the set $C_p=\left\{P\tilde\CK   Q, Q\tilde\CK   P, Q\tilde\CK   Q, P\tilde\CK   P\right\}$.
\begin{align}
B_T^{(n)}(U) = \sum_{i=1}^{2^{n+1}}B^{(n)}_{T,i}(U) && U \in [0,\beta]
\end{align}
We want to show that every contribution is a trace class operator.\\
A consequence of Assumption \ref{2A1} (see Corollary \ref{2C2}) is that $P\tilde\CK  Q$, $Q\tilde\CK P$, $Q\tilde\CK \hat T^{-1}\CP  P$ and $P\tilde\CK \hat T^{-1}\CP  Q$ are Hilbert-Schmidt on $\CH_\beta$.
Hence, the trace norm $\norm{\cdot}_1$ of the contributions containing at least two between $P\tilde\CK Q$ and $P\tilde\CK Q$ can be bounded in the following way. We define $B^{(n)}_{\lambda,i,j}$ as the sum of all the contributions having one $Q\tilde\CK P$ or $P\tilde\CK Q$ term in the $i$-th and $j$-th position with $i<j$ (i.e. $B^{(n)}_{\lambda,i,j}$ is the sum of all the contributions with such terms in the same position). Without loss of generality assume that the $j$-th term is $P\tilde\CK Q$.\\
For every $n \in \BN$ we define
\begin{align}\label{23eq:5}
\hat B_{T,i,j}^{(n)}(u_1,...u_{n+1})&:= B_T(u_1)\left[\prod_{i=1}^n\tilde\CK_{i,j,1} B(u_{i+1}-u_i)\right]\tilde\CK_{i,j,n} B(u_{n+1}-u_n),  &&
 \hat B^{(0)}_{T}(u_1): = B_T(u_1) \nn 
B^{(n)}_{T,i_1}(U) &:= \int_{(0,\beta)^n}d^nu \hat B_{T,i_1}^{(n)}(u_1,...u_n, U)
\end{align}
for every $u_1,...u_{n+1},U \in (0,\beta)$ and $\tilde\CK_{i,j,1} ... \tilde\CK_{i,j,n}$ are the elements of $ C_p \cup \{\tilde \CK\}$ appearing in $\hat B^{(n)}_{T,i,j}$.\\
For $0<i<j\leq n$, we get
\begin{align}
\norm{B_{T,i,j}^{(n+1)}(\beta)}_1 = &
\norm{ \int_0^\beta du_{j+1}B_{T,i}^{(j)}(u_{j+1})P\tilde \CK \hat T^{-1}\CP  Q \int_{(0,\beta)^{n-j}}d^{n-j}u\;\hat  B_{T}^{(n-j)}(u_{j+2}-u_{j+1},...\beta-u_{j+1}) }_1 \leq  \nn \leq &
\int_0^\beta du_{j+1} \norm{ B_{T,i}^{(j)}(u_{j+1})}_2\norm{P\tilde \CK \hat T^{-1}\CP  Q}_2 \cdot \nn  &
\qquad \qquad \cdot\norm{\int_{(0,\beta)^{n-j}}d^{n-j}u\;\hat  B_{T}^{(n-j)}(u_{j+2}-u_{j+1},...\beta-u_{j+1})} 
\end{align}
where, if the $j$-th term is $P\tilde\CK Q$, $B_{T,i}^{(n)}$ denotes the contributions where there is only one term $Q\tilde \CK P$ in position $i$.\\
For every $0<j \leq n$ and $0< i<j$ we also have
\begin{align}
\norm{B_{T,i}^{(j)}(\beta)}_2 = &
\norm{ \int_0^\beta du_{i+1}B_{T}^{(i)}(u_{i+1})P\tilde \CK \hat T^{-1}\CP  Q \int_{(0,\beta)^{j-i-1}}d^{j-i-1}u\;\hat  B_{T}^{(j-i-1)}(u_{i+2}-u_{i+1},...\beta-u_{i+1}) }_2 \leq  \nn \leq &
\int_0^\beta du_{i+1} \norm{ B_{T}^{(i)}(u_{i+1})}\norm{P\tilde \CK \hat T^{-1}\CP  Q}_2 \cdot \nn  &
\qquad \qquad \cdot\norm{\int_{(0,\beta)^{j-i-1}}d^{j-i-1}u\;\hat  B_{T}^{(j-i-1)}(u_{i+2}-u_{i+1},...\beta-u_{i+1})} \leq \nn \leq & 
\beta \norm{\CK_a}^{j-1}\norm{P\tilde \CK \hat T^{-1}\CP  Q}_2
\end{align}
Where the last inequality follows from a direct application of Lemma \ref{2L1.5} and Theorem \ref{2th1}.
Hence, for every $i<j\leq n$, 
\begin{align}\label{23:eq0}
\norm{B^{(n+1)}_{T,i,j}}_1 \leq \beta^2 \norm{\CK_a}^{n-1}\norm{P\tilde \CK \hat T^{-1}\CP  Q}_2^2
\end{align}
Now we have to analyse the contributions where there is only one $P\tilde\CK Q$ or $Q\tilde \CK P$ terms, without loss of generality assume that such a term is $P\tilde\CK Q$. Let $i_2 \in \{1,...n\}$ be the index running over these configurations ordered according to the position of $P\tilde \CK Q$ in the expansion. \\
We observe that the sum of the elements of the set $\{u_1, u_2-u_1, u_{i_2}- u_{i_2-1}\}$ (the arguments in the Bose factors before the $P\tilde \CK Q$ term) is $u_{i_2}$ and the sum of the elements of $\{u_{i_2+1}-u_{i_2},...,\beta-u_n\}$ is $\beta-u_{i_2}$ .\\
When $u_{i_2}>\beta/2$, for every value of $u_1,...u_n$, there will be always an index in  $\{1,...i_2\}$ such that $u_{r_p} - u_{r_p-1} \in \left(\frac{\beta}{2n},\beta\right)$ (with $u_0=0$). Let $r_p:= r_p(u_1,...u_{i_2-1}) \in \{1,...i_2\}$ be the function returning such an index. For $u_{i_2}<\beta/2$ there will be an index in $\{i_2+1,...n+1\}$ such that $u_{r_m} - u_{r_m-1} \in \left(-\beta, -\frac{\beta}{2n}\right]\cup \left(0, \frac{(2n-1)\beta}{2n}\right]$ (with $u_{n+1} = \beta$). We define the function $r_m :=r_m(u_{i_2+1},...u_n) \in \{i_2+1,...n+1\}$ returning such an index. \\
Assuming, without loss of generality, that the term appearing is $P\tilde \CK Q$, we get the following estimate
\begin{align}\label{23:eq01}
\norm{B^{(n)}_{\lambda,i_2}(\beta)}_1 \leq  &
\sum_{k=1}^{i_2} \norm{\int_{\beta/2}^\beta du_{i_2}\int_{r_p^{-1}(k)\times (0,\beta)^{n-i_2}} d^{n-1}u\; \hat B^{(n)}_{T,i_2}(u_1,...,u_n,\beta)}_1 +   \nn + &
\sum_{k=i_2+1}^{n+1} \norm{\int_0^{\beta/2} du_{i_2}\int_{(0,\beta)^{i_2-1}\times r_m^{-1}(k)} d^{n-1}u\; \hat B^{(n)}_{T,i_2}(u_1,...u_n,\beta)}_1 \leq\nn \leq &
\int_{\beta/2}^\beta du_{i_2} \sum_{k=1}^{i_2} \norm{ \int_{r_p^{-1}(k)}d^{i_2-1}u\hat B_{T,P}^{(i_2-1)}(u_1,...u_{i_2})P\tilde \CK \hat T^{-1}\CP  Q}_1 \cdot \nn  &
\qquad \qquad \cdot\norm{\int_{(0,\beta)^{n-i_2}}d^{n-i_2}u\;\hat  B_{T,Q}^{(n-i_{2})}(u_{i_2+1}-u_{i_2},...\beta-u_{i_2})}  + \nn +& 
\int_0^{\beta/2} du_{i_2} \sum_{k=i_2+1}^{n+1} \norm{ \int_{(0,\beta)^{i_2-1}}d^{i_2-1}u\hat B_{T,P}^{(i_2-1)}(u_1,...u_{i_2})} \cdot \nn  &
\qquad \qquad \cdot\norm{\int_{r^{-1}_m(k)}d^{n-i_2}u\;P\tilde \CK \hat T^{-1}\CP Q \hat  B_{T,Q}^{(n-i_{2})}(u_{i_2+1}-u_{i_2},...\beta-u_{i_2})}_1 
\end{align}
Where $\hat B_{T,P}^{(n)}$ (resp. $\hat B_{T,Q}^{(n)}$) denotes the contribution with only $P\tilde \CK P$ (resp. $Q\tilde \CK Q$) terms.\\
We now analyse the trace norm of such contributions, let $i_2>2$ and $k \in \{2,...i_2-1\}$,
\begin{align}\label{23:eq02}
&\norm{\int_{r^{-1}_p(k)}d^{i_2-1}u\hat B^{(i_2-1)}_{T,P}(u_1,...u_{i_2})P\tilde \CK \hat T^{-1}\CP  Q}_1  \leq \nn & \leq  
\int_0^{\frac{(2n-1)}{2n}\beta} du_{k-1}\int_{u_{k-1} + \beta/2n}^\beta du_{k} \norm{\int_{I_p(k)}d^{k-2}u\hat B^{(k-2)}_{T,P}(u_1,...u_{k-1})\tilde \CK} \norm{B(u_{k}-u_{k-1})P\tilde\CK \hat T^{-1}\CP }_1  \cdot \nn &\qquad \qquad \cdot 
\norm{\int_{(0,\beta)^{i_2-k-1}}d^{i_2-k-1}u\hat B^{(i_2-k-1)}_{T,P}(u_{k+1}- u_{k},...,u_{i_2}-u_k)P\tilde\CK \hat T^{-1}\CP Q}  \leq \nn &  \leq  
\frac{1}{2}\beta^2\norm{\CK_a}^{i_2-2}\norm{B\left(\frac{\beta}{2n}\right)P\tilde\CK \hat T^{-1}\CP  }_1\norm{P\tilde\CK \hat T^{-1}\CP Q} = \nn & = 
\frac{1}{2}\beta^2\norm{\CK_a}^{i_2-2}\norm{\tilde\CK P\hat T^{-1}\CP  B\left(\frac{\beta}{2n}\right)}_1\norm{P\tilde\CK \hat T^{-1}\CP Q}
\end{align}
where $I_p(k)$ is the section of $r^{-1}_p(k)$ with fixed $u_k,u_{k-1}$ and in the last equality we used the defining property of a symplectic Hamiltonian (i.e. $\left(\hat T \tilde\CK \CP \right)^\dagger = \hat T \tilde\CK \CP $) and the results of Lemma \ref{2L1.5} and Theorem \ref{2th1}. When $k = 1$ (including the cases $i_2=2$ and $i_2=1$) there are not the $u_{k-1}$ integral  and the integration over $(0,\beta)^{i_2-k-1}$. We obtain the estimate
\begin{align}\label{23:eq03}
&\norm{\int_{r^{-1}_p(1)}d^{i_2-1}u\hat B^{(i_2-1)}_{T,P}(u_1,...u_{i_2})P\tilde \CK \hat T^{-1}\CP  Q} \leq \nn &\qquad \leq
\int_{\beta/2n}^\beta du_1 \norm{\tilde \CK B(u_1)P\tilde\CK \hat T^{-1}\CP  }_1\norm{\int_{I_p(1)}d^{i_2-2}u\abs{\hat B^{(i_2-2)}_{T,P}(u_{2}-u_1,...,u_{i_2}-u_1)}} \norm{P\tilde\CK \hat T^{-1}\CP Q}  \leq \nn & \qquad \leq   \beta \norm{\CK_a}^{i_2-2}\norm{\tilde\CK P\hat T^{-1}\CP  B\left(\frac{\beta}{2n}\right)}_1\norm{P\tilde\CK \hat T^{-1}\CP Q}
\end{align}
While when $k = i_2$ there are not the $u_{k}$ integral and the integration over $(0,\beta)^{i_2- k-1}$. We obtain the estimate
\begin{align}\label{23:eq04}
&\norm{\int_{r^{-1}_p(i_2)}d^{i_2-1}u\hat B^{(i_2-1)}_{T,P}(u_1,...u_{i_2})P\tilde \CK \hat T^{-1}\CP  Q} \leq \norm{\int_{r^{-1}_p(i_2)}d^{i_2-1}u\hat B^{(i_2-1)}_{T,P}(u_1,...u_{i_2})P\tilde \CK \hat T^{-1}\CP  } \leq \nn &\qquad \leq
\int_0^{\frac{2n-1}{2n}u_{i_2}} du_{i_2-1} \norm{\int_{I_p(i_2)}d^{i_2-2}u\hat B^{(i_2-2)}_{T,P}(u_{1},...u_{i_2-1})}\norm{\tilde \CK B(u_{i_2}-u_{i_2-1})P\tilde\CK \hat T^{-1}\CP  }_1  \leq \nn & \qquad \leq   \frac{\beta}{2} \norm{\CK_a}^{i_2-1}\norm{\tilde\CK P\hat T^{-1}\CP  B\left(\frac{\beta}{2n}\right)}_1
\end{align}
Using the same argument also for the term involving the integrations over $r_m^{-1}(k)$ , for $k = n+1$, we get
\begin{align}\label{23:eq05}
&\norm{\int_{r^{-1}_m(n+1)}d^{n-i_2}u\;P\tilde \CK \hat T^{-1}\CP  Q \hat  B_{T,Q}^{(n-i_{2})}(u_{i_2+1}-u_{i_2},...\beta-u_{i_2})}_1 \leq \nn &\qquad \qquad\leq 
C\norm{\CK_a}^{n-i_{2}-1}\norm{\tilde \CK Q B\left(-\frac\beta {2n}\right)}_1 = C\norm{\CK_a}^{n-i_{2}-1}\norm{\tilde \CK P B\left(\frac\beta {2n}\right)}_1 
\end{align}
while for $k\neq n+1$ we get
\begin{align}
&\norm{\int_{r^{-1}_m(k)}d^{n-i_2}u\;P\tilde \CK \hat T^{-1}\CP  Q \hat  B_{T,Q}^{(n-i_{2})}(u_{i_2+1}-u_{i_2},...\beta-u_{i_2})}_1 \leq \nn &\qquad \qquad\leq 
C\norm{\CK_a}^{n-i_{2}-1}\norm{\tilde \CK Q\hat T^{-1}\CP   B\left(-\frac\beta {2n}\right)}_1 = C\norm{\CK_a}^{n-i_{2}-1}\norm{\tilde \CK P \hat T^{-1}\CP  B\left(\frac\beta {2n}\right)}_1 
\end{align}
hence,
\begin{align}
\norm{B^{(n)}_{\lambda,i_2}(\beta)}_1 \leq C C_n\beta(n-1)\smallnorm{\CK_a}^{n-2}
\end{align}
with 
\begin{align}
&C= \max\left\{\frac{\beta^2}{2}\norm{P\tilde\CK \hat T^{-1}\CP Q}, \beta\norm{P\tilde\CK \hat T^{-1}\CP Q}, \beta \norm{\CK_a}\right\} \nn 
&C_n= \max\left\{\norm{\tilde \CK P \hat T^{-1}\CP  B\left(\frac{\beta}{2n}\right)}_1 ,\norm{\tilde \CK P B\left(\frac{\beta}{2n}\right)}_1 \right\}
\end{align}
The other contributions to analyze are the ones where there are no terms of the form $P\tilde\CK Q$ and $Q \tilde\CK P$. Let $i_3$ run over these contributions, using the estimates \eqref{23:eq02}, \eqref{23:eq03}, \eqref{23:eq04}, \eqref{23:eq05}, we can conclude that
\begin{align}
\norm{B^{(n)}_{T,i_3}(\beta)}_1 &\leq CC_n  \norm{\CK_a}^{n-1}
\end{align}
To recover the norm of $B_T^{(n)}(\beta)$ we must put together all the contributions with the corresponding multiplicity. The index $i_1$ runs over $\frac{n(n+1)}{2}$ contributions, $i_2$ runs over $2n$ configurations, while the index $i_3$ over two configurations. Hence,
\begin{align}
\norm{B_T^{(n)}(\beta)}_1 \leq \left[\frac{n(n+1)}{2}\beta^2\norm{\tilde\CK P\hat T^{-1}\CP Q}_2^2 + CC_n(\beta n(n-1) + 2\norm{\CK_a}) \right]\norm{\CK_a}^{n-2}
\end{align}
Since $C_n$ grows at least as a polynomial for $n\gg 1$,
\begin{align}
\norm{B_\lambda}_1 \leq \sum_{n=1^\infty} \norm{B_T^{(n)}(\beta)}_1 < \infty
\end{align} 
completing the proof.
\end{proof}

Having established that the perturbed state satisfies the hypotheses of Theorem \ref{23:th1}, we can now state the following corollary.
\begin{cor}\label{2C3}
If $\CK$ satisfies the Assumptions \ref{2A1}, \ref{2A2}, \ref{2A3}, the states $\omega_\beta$, $\omega_\lambda$ both extend to normal states on the von Neumann algebra $\KM_\beta$.
\end{cor}
At this point is important to stress that the family of operators $\CK$ satisfying all the Assumptions (\ref{2A1}, \ref{2A2}, \ref{2A3}) is not empty. Indeed a large class of perturbations lie in this class. More precisely, all tho operators the kernel bounded by the kernel fo a Schwartz convolution operator satisfy all the assumptions (see Proposition \ref{a:prop1}).

\section{Explicit formula for relative entropy}\label{s:4}
In this section, we derive a perturbative expansion for the relative entropy $S(\omega_\beta\Vert\omega_\lambda)$ of the perturbed state $\omega_\lambda$ with respect to the reference state $\omega_\beta$. Our treatment adapts and extends the approaches developed in previous works \cite{Pinamonti_Fredenhagen, Fredenhagen_2014, Hochstenbach}.

Before proceeding, we analyze how the perturbed dynamics is implemented on the von Neumann $\KM_\beta$ algebra acting on the GNS Hilbert space $\Gamma_s(\CH_\beta)$.

\subsection{Implementation of the perturbed dynamics}
The dynamics \eqref{21:eq00} is implemented on the symmetric Fock space $\Gamma_s(\CH_\beta)$ by
\begin{align}
\alpha_t(\pi_\beta(A)) = \Ad_{V_t}(\pi_\beta(A)) \qquad \forall A \in \KM_\beta\;, \forall t \in \BR
\end{align}
where $V_t$ implements $e^{it\CP }$ on the Fock space.\\
Assuming that all the observables at early time coincide with the free observables 
(i.e. $\lim_{t\rightarrow -\infty} A^\lambda_t - A_t = 0$), the one parameter group of automorphism $\pg{\alpha^\lambda}$ can be implemented on the Fock space $\Gamma_s(\CH_\beta)$, in the interaction picture, in terms of unitary operators $\CU_t$
\begin{align}
A^\lambda_t:=\alpha^\lambda_t(\pi_\beta(A)) = \CU_t \alpha_t(\pi_\beta(A))\CU^\dagger_t \qquad \forall A \in \KM_\beta\;, \forall t \in \BR
\end{align}
that satisfy the cocycle relation with respect to the unperturbed dynamics
\begin{align}
\CU_{t+s} = \CU_t\alpha_t(\CU_s) \qquad \forall s,t \in \BR
\end{align}
The operator $\CU_t$ is the unitary that implements $e^{itH(\lambda)}e^{-it\CP }$ on the Fock space.
We can express $\CU_t$ in terms of a time-ordered exponential
\begin{align}\label{31:eq1}
\CU_t = 1 + \sum_{n=1}^{\infty}i^n\int_{0<s_1...<s_n<t}d^ns \prod_{i=1}^n\alpha_{s_i}(\hat{H}) \qquad \forall t \in \BR
\end{align}
Where $\hat{H}  := \frac{1}{i}\restr{\frac{d}{dt}}{t=0}\CU_t$ is the difference between the generators of the Fock space implementers of $e^{itH(\lambda)}$ and $e^{i\CP  t}$, which can be a function of $\lambda$, also if we will omit the dependence. \\
Following \cite{Derezinski, Derezinski2, DG}, the interaction Hamiltonian reads
\begin{align}
\hat{H} = \frac 1 2\sum_{i \in \BN}\phi_\beta(f_i)\phi_\beta(\tilde H_I\hat{T}^{-1} f_i) + c && \phi_\beta(f) := \phi\left(\sqrt{1+\hat{T}}f\right) \quad \forall f \in \CH_\beta
\end{align}
Where $\{f_i\}_{i \in \BN}$ is a real basis of $\CH_\beta$, $\tilde{H}_I$ is the closure of $H_I$ in $\CH_\beta$ and $c$ is a (possibly infinite) constant.\\
We first observe that $\hat H$ is affiliated with $\KM_\beta$. Indeed (see Proposition \ref{21:prop1}), every Weyl operator in the commutant $\KM_\beta'$ can be expressed as
\begin{align}
\pi'(\CW((f,\bar f)))=e^{i\phi(I'_\beta f)}
\end{align}
for some $f\in\kh_\beta$. Moreover, since $\tilde H_I\hat T^{-1}$ is a real operator, we have
\begin{align}
\tilde H_I\hat T^{-1}f_i\in\CY_\beta
\end{align}
for every $i\in\BN$. It follows that $\phi_\beta(\tilde H_I\hat T^{-1}f_i)$ and $\phi_\beta(f_i)$ commutes with $\pi'(\CW(f))$ for every $i\in\mathbb N$ and every $f\in\kh_\beta$. Notice that since $\hat H$ is in the image of the GNS representation $\hat \pi_\beta$ of the self-dual algebra we can define the cocycle $\CU$ also as the image of a formal abstract element of the self-dual algebra. We shall denote such an element with $\tilde \CU$

\subsection{Araki state and perturbative definition of relative entropy}
The perturbed dynamics and the unperturbed one differ by a unitary cocycle, then we can define the $\alpha^\lambda$-KMS  state (see \cite{Araki2,Bratteli_RobinsonII,Fredenhagen_Lindner}) as 
\begin{align}\label{31:eq1.25}
\hat \omega^{\lambda}_\beta(A) := \frac{ \hat\omega_\beta(A \tilde \CU_{i\beta})}{\hat\omega_\beta(\tilde \CU_{i\beta})} \qquad \forall A \in \KA(K,\gamma, \CC)\;, \forall t \in \BR
\end{align}
where $\hat\omega_\beta$ is the $\alpha$-KMS state of temperature $\beta$ defined on the self-dual algebra\footnote{With a slight abuse of notation we shall denote with the same symbol the state on the self-dual/Weyl algebra and the states on the represented algebras.}\footnote{ The operator $\CU_{i\beta}$ appearing in \eqref{31:eq1.25} does not always exist. Indeed the one parameter group $\CU:\BR \rightarrow B(\Gamma_s(\CH_\beta))$ usually cannot be analytically continued to the imaginary axis. When we write $\hat \omega_\beta(A\tilde\CU_{i\beta})$ we intend the analytical continuation of the function $\BR \ni t \mapsto \hat \omega_\beta(A\tilde\CU_t) \in \BC$ to the imaginary axis. Such an analytical continuation always exists due to the defining properties of the KMS state $\omega_\beta$.}.\\
Following \cite{BratteliKishimotoRobinson1978, Fredenhagen_Lindner}, for every $A \in \KA(K,\gamma, \CC)$, holds
\begin{align}
\hat \omega^{\lambda}_\beta(A)  =  \sum_{n=1}^\infty (-1)^n\int_{0<u_1<...<u_n<\beta}\hat \omega_{\beta,c}^{(n)}(A, \alpha_{iu_1}(\hat H), ... \alpha_{iu_n}(\hat H))
\end{align}
where $\hat \omega^{(n)}_{\beta,c}$ is the $n$-point connected correlation function. Choosing the observable $A = \FB(f)^*\FB(g)$, $f, g \in K$, a particularly simple representation for $\hat\omega^\lambda_\beta(A)$ can be obtained,
\begin{align}
\hat \omega^{\lambda}_\beta(\FB(f)^*\FB(g)) = \left(f,B_T(0,\lambda)g\right)_\beta
\end{align}
As a consequence, also if the exact formula \eqref{22:eq5} is not available for $H_I \notin \CL_D(K)$, the perturbative formula \eqref{22:eq11} for the two point function of $\hat\omega^{\lambda}_\beta$ holds for all the interaction Hamiltonians satisfying Assumptions \ref{2A1} and \ref{2A2}.\\
Following \cite{OhyaPetz2004,Bratteli_RobinsonII}, when the perturbed and unperturbed dynamics differ by a unitary cocycle $\CU_t$ in the von Neumann algebra generated by an affiliated interaction Hamiltonian, the relative entropy satisfies
\begin{align}\label{31:eq1.3}
S(\omega_\beta \Vert \omega_\lambda) = \hat\omega_\beta(\beta\hat{H}) + \log(\hat\omega_\beta(\CU_{i\beta}))
\end{align}
where, expressing $\CU_t$ in terms of the Dyson series \eqref{31:eq1}, since $\hat H$ is a quadratic Hamiltonian we can write the logarithm as a series over the connected $n$-point functions \cite{Pinamonti_Fredenhagen}
\begin{align}\label{31:eq1.4}
\log(\hat\omega_\beta(\CU_{i\beta})) = \sum_{n=1}^\infty (-1)^n\int_{C^{(n)}_\beta}d^ns\;\omega_{\beta,c}^{(n)}\left(\alpha_{s_1}(\hat{H}), ..., \alpha_{s_n}(\hat{H}  )\right)
\end{align}
where $C^{(n)}_\beta = \tc{(s_1...s_n) \in \BC^n}{0<\Im(s_1)...<\Im(s_n)<\beta ,\R(s_i) = 0 \; \forall i \in \{0,...n\}}$.\\
Exploiting the KMS property of $\omega_\beta$ the $n=1$ term of the series can be written as
\begin{align}
-\int_{C^{(1)}_\beta} ds\;\hat\omega_\beta(\alpha_s (\hat{H})) = -\beta\hat\omega_\beta(\hat{H})
\end{align}
Which implies that
\begin{align}
S(\omega_\beta \Vert \omega_\lambda) = \sum_{n=2}^\infty(-1)^n S_{0,\lambda}^{(n)} && 
S_{0,\lambda}^{(n)} := \int_{C_\beta^{(n)}}d^ns\;\omega_c^{(n)}\left(\alpha_{s_1}(\hat{H}), ..., \alpha_{s_n}(\hat{H} )\right)
\end{align}
For each fixed order $n$, since $\hat{H}$ is a quadratic Hamiltonian, the only connected correlation function is the one corresponding to the bubble diagram, up to permutation of the vertices, but keeping fixed the last one. The contribution is equal to the trace of the product of the operators corresponding to each vertex and edge. Each edge is associated to the multiplication for a thermal propagator $B_T(0,0)$ or $B_T(1,0)$, while every vertex correspond to the multiplication for the self-adjoint operator $\tilde H_I\hat{T}^{-1}$ translated into the imaginary time. Hence, at fixed order $n \neq 1$ we get 
\begin{align}\label{31:eq1.5}
S^{(n)}_{0,\lambda}  = \Tr_{\CH_\beta} \Bigg[\sum_{\pi \in S_{n-1}}\int_{0<u_1...<u_n<\beta}d^n u\;\tilde\CK B(u_{\pi(1)} - u_{n})\Bigg(\prod_{i=1}^{n-2}\tilde\CK & B(u_{\pi(i+1)} - u_{\pi(i)})\Bigg) \tilde\CK B(u_{n}- u_{\pi(n-1)})\Bigg]
\end{align}
Summing over the permutations and exploiting the periodicity property of $B$ we get
\begin{align}\label{31:eq1.75}
S^{(n)}_{0,\lambda} = \Tr_{\CH_\beta}(\CS^{(n)})
\end{align}
where, for every $n >1$, 
\begin{align}\label{31:eq2}
\CS^{(n)} := \int_0^\beta du_n\CS^{(n)}(u_n) 
\end{align}
\vspace{-3mm}
\begin{align}
\CS^{(n)}(u_n) := \int_{(0, u_n)^{n-1}}d^{n-1} u\;\tilde \CK B(\beta - u_1)\left(\prod_{i=1}^{n-2}\tilde\CK   B(u_i - u_{i+1})\right)\tilde\CK B(u_{n-1})
\end{align}
Analysing the properties of each $\CS^{(n)}$, the following theorem give us sufficient conditions on $\CK $ that assure the finiteness of $S_{0,\lambda}$. 

\begin{theorem}\label{31:prop1}
If $\CK$ satisfies Assumptions \ref{2A1}, \ref{2A2} and \ref{2A3}, then 
\begin{align}
\CS := \sum_{n=2}^{\infty}\CS^{(n)}
\end{align}
is trace class on $\CH_\beta$ for every $\lambda \in D$.
\end{theorem}
\begin{proof}
This proof follows the same idea of the proof of Theorem \ref{23:th2}, so we will use the same notation of that proof.\\
Fix $U \in (0,\beta]$. We decompose the operator $\CS^{(n)}(U)$ as in \eqref{23eq:5}, multiplying each Bose factor by $P + Q = 1$. Each contribution will be of the form
\begin{align}
\CS^{(n)}_{i,j}(U,u_{n}) &:= \int_{(0,U)^{n-1}}d^{n-1}u\; \hat \CS_{i,j}^{(n)}(u_1,...u_{n})  && u_{n} \in (0,\beta) \nn
\hat \CS_{i,j}^{(n)}(u_1,...u_n)&:=\left[\prod_{\ell=1}^n\tilde\CK_{i,j,\ell} B(u_{\ell-1}-u_{\ell})\right] && (u_1,...u_{n}) \in (0,\beta)^{n}, \; u_0 := \beta
\end{align}
and we first analyse the contributions containing exactly two factors $P \tilde \CK Q$, $Q\tilde \CK P$,  assume, without loss of generality, that the $j$-th term is $P \tilde \CK Q$. \\
Before proceeding, for each $u\in(0,\beta)$, we define $\CS_a^{(n)}(U,u)$ as the operator obtained from $\CS^{(n)}(U,u)$ by replacing every occurrence of $\tilde\CK$ with $\CK_a$. We also recall from Lemmata \ref{2L1} and \ref{2L1.5} that
\begin{align}\label{31:eq3}
\norm{\int_0^\beta du\; \CS_a^{(n)}(\beta,u)} \leq \norm{\CK_a}^{n}
\end{align}
For fixed $0 < i<j\leq n$ we get the following estimate
\begin{align}
\norm{\CS_{i,j}^{(n)}(U,0)}_1 = &
\int_0^U du_{j-1}\norm{ \CS_{i}^{(j-1)}(U,u_{j-1})P\tilde \CK \hat T^{-1}\CP  Q}_1\cdot \nn  &
\qquad \qquad \cdot \norm{\int_{(0,U)^{n-j}}d^{n-j}u\; \hat T \CP ^{-1} \left[\prod_{\ell=j}^{n-1} B(u_{\ell-1}-u_{\ell})\tilde\CK\right]B(u_{n-1})}\leq  \nn \leq &
\int_0^U du_{j-1} \norm{ \CS_{i}^{(j-1)}(U,u_{j-1})}_2\norm{P\tilde \CK \hat T^{-1}\CP Q}_2\norm{\CK_a}^{n-j}
\end{align}
Where $\CS_{i}^{(j)}$ denotes the contribution with all $\tilde\CK$ but $Q\tilde\CK P$ in the $i$-th position and we used the results of Lemma \ref{2L1.5}.\\
Using the notation of Lemma \ref{2L1.5}, for every $0< i < j \leq n$ and $u_{j+1} \in (0,\beta)$ we also have
\begin{align}
&\norm{\CS_{i}^{(j)}(U,u_{j})}_2  = \nn = &
\norm{ \int_0^U du_{i-1}\CS^{(i-1)}(U,u_{i-1})P\tilde \CK \hat T^{-1}\CP  Q \int_{(0,U)^{j-i}}d^{j-i}u\; \hat T \CP ^{-1} \left[\prod_{\ell=i}^{j-1} B(u_{\ell-1}-u_{\ell})\tilde\CK\right]B(u_{j-1}-u_{j})}_2 \leq  \nn \leq &
\norm{ \int_0^\beta du_{i-1}\CS_a^{(i-1)}(U,u_{i-1})P \CK_a \hat T^{-1}\CP  Q \int_{(0,\beta)^{j-i}}d^{j-i}u\; \hat T \CP ^{-1} \left[\prod_{\ell=i}^{j-1} B(u_{\ell-1}-u_{\ell})\CK_a\right]B(u_{j-1}-u_{j})}_2 \leq  \nn \leq &
\norm{ \int_0^\beta du_{i-1}\CS_a^{(i-1)}(\beta, u_{i-1})P\CK_a \hat T^{-1}\CP Q \int_{(0,\beta)^{j-i}}d^{j-i}u\; \left[\prod_{\ell=i+1}^{j} \CK_a B(u_{\ell-1}-u_{\ell})\right]}_2 \leq  \nn \leq &
\norm{\CK_a}^{j-1}\norm{P\CK_a \hat T^{-1} \CP Q}_2=
\norm{\CK_a}^{j-1}\norm{P\tilde \CK \hat T^{-1} \CP Q}_2
\end{align}
Where the last inequality follows from \eqref{31:eq3} and a direct application of Lemma \ref{2L1.5}.\\
Hence, for every $0<i<j\leq n$, 
\begin{align}\label{31:eq4}
\norm{\CS^{(n)}_{i,j}}_1 \leq \beta \smallnorm{\CK_a}^{n-2}\norm{P\tilde \CK \hat T^{-1}\CP Q}_2^2
\end{align}
Now we have to analyse the contributions where there is only one $P\tilde\CK Q$ or $Q\tilde \CK P$ terms, without loss of generality assume that such a term is $P\tilde\CK Q$. Let $i_2 \in \{1,...n\}$ be the index running over these configurations ordered according to the position of $P\tilde \CK Q$ in the expansion. We start by dealing with the case $i_2 \geq 2$.\\
We observe that the sum of the elements of the set $\{\beta -u_1, u_1-u_2,..., u_{i_2-2}- u_{i_2-1}\}$ (the arguments in the Bose factors before the $P\tilde \CK Q$ term) is $\beta - u_{i_2-1}$ and the sum of the elements of $\{u_{i_2-1}-u_{i_2},...,u_n\}$ is $u_{i_2-1}$.\\
When $u_{i_2-1}<\beta/2$, for every value of $u_1,...u_n$, there will be always an index   $r \in \{1,...i_2-1\}$ such that $u_{r-1} - u_{r} \in \left(\frac{\beta}{2n},\beta\right)$. For every fixed value of $u_{i_2-1}$, let $r_{u_{i_2-1}}:= r_{u_{i_2-1}}(u_1,...u_{i_2-2}) \in \{1,...i_2-1\}$ be the function returning such an index (with $u_0 = \beta$). 
We can always define the function $r_{u_{i_2-1}}$ in such a way that, for every $k \in \{2,...,i_2-1\}$, $r_{u_{i_2-1}}^{-1}(k) = (0,U)^{k-2}\times I_k$, with $I_k \subset (0,U)^{i_2-k}$ and $r_{u_{i_2-1}}^{-1}(1) = I_1 \subset(0,U)^{i_2-2}$.\\
For $u_{i_2}<\beta/2$ there will be an index $l \in \{i_2,...n\}$ such that $u_{l-1} - u_{l} \in \left(-\beta, -\frac{\beta}{2n}\right]\cup \left(0, \frac{(2n-1)\beta}{2n}\right]$, (with $u_{n+1}=0$). For every fixed value of $u_{i_2-1}$, we define the function $l_{u_{i_2-1}}$ analogously to $r_{u_{i_2-1}}$.\\
 Assuming, without loss of generality, that the $i_2$-th term is $P\tilde \CK Q$, we get the following estimate
\begin{align}\label{31:eq5}
\norm{\CS^{(n)}_{i_2}(U,0)}_1 \leq  &
\sum_{k=1}^{i_2-1} \norm{\int_{M}^{U} du_{i_2-1}\int_{r_{u_{i_2-1}}^{-1}(k)\times (0,\beta)^{n-i_2}} d^{n-1}u\; \hat \CS^{(n)}_{i_2}(u_1,...,u_{n-1},0)}_1 +   \nn + &
\sum_{k=i_2}^{n} \norm{\int_0^{M} du_{i_2-1}\int_{(0,\beta)^{i_2-2}\times l_{u_{i_2-1}}^{-1}(k)} d^{n-1}u\; \hat \CS^{(n)}_{i_2}(u_1,...u_{n-1},0)}_1 
\end{align}
where $M = \min\{U, \beta/2\}$. We now analyse the trace norm of a summand, assume that $M = \beta/2$ and fix $k \in \{1,...i_2-2\}$,
\begin{align}\label{31:eq6}
&\norm{\int_{M}^{U} du_{i_2-1}\int_{r_{u_{i_2}}^{-1}(k)\times (0,U)^{n-i_2}} d^{n-1}u\; \hat \CS^{(n)}_{i_2}(u_1,...,u_{n-1},0)}_1  \leq \nn & \leq  
\int_0^{U-\beta/2n} du_{k}\norm{\int_{(0,U)^{k-2}\times(u_k+\beta/2n,U)}d^{k-1}u\;\CS^{(k-1)}_{P}(u_1,...u_{k-1})\tilde \CK P e^{(\beta/2n - (u_{k-1}-u_{k}))\CP }}  \cdot \nn &  \cdot 
\norm{ B\left(\frac \beta {2n}\right)P\tilde\CK \hat T^{-1}\CP}_1  \norm{\int_{J_k(u_k)\times(M,U)\times (0,U)^{n-i_2}}d^{n-k-1}u\, B_T(u_{k}-u_{k+1})\left[\prod_{\ell=k+2}^{n}\tilde\CK_{i_2,\ell} B(u_{\ell-1}-u_{\ell})\right]}    
\leq \nn &  \leq  
\beta\norm{B\left(\frac{\beta}{2n}\right)P\tilde\CK \hat T^{-1}\CP  }_1\norm{\CK_a}^{n-k-1}\cdot \nn &\qquad  \cdot 
\int_0^{U-\beta/2n} du_{k}\norm{\int_{(0,U)^{k-2}\times(u_k+\beta/2n,U)}d^{k-1}u\;\CS^{(k-1)}_{P}(u_1,...u_{k-1})\tilde \CK P e^{(\beta/2n - (u_{k-1}-u_{k}))\CP }} \leq \nn & \leq
\beta\norm{B\left(\frac{\beta}{2n}\right)P\tilde\CK \hat T^{-1}\CP  }_1\norm{\CK_a}^{n-k-1}\int_0^{U-\beta/2n} du_{k}\norm{\int_{(0,\beta)^{k-1}}d^{k-1}u\;\CS^{(k-1)}_a(u_1,...u_{k-1})\tilde \CK_a} \leq \nn & \leq
\beta^2\norm{\tilde\CK \hat T^{-1}\CP  PB\left(\frac{\beta}{2n}\right)}_1\norm{\CK_a}^{n-1}
\end{align}
where $J_k(u_k)$ is the section of $I_k$ with fixed $u_k$ and $u_{k-1}$ while $\hat \CS^{(k)}_P$  denotes the contributions with only $P \tilde \CK P$ occurrences. The case $k=i_2-1$ can be treated similarly and leads to the same estimate.\\
When $i_2 \leq k < n$ the same procedure can be obtained to recover the estimate \eqref{31:eq6}. The case $k=n$ must be treated separately. In this case $U>\beta/2n$ and we rely on the following estimate
\begin{align}\label{31:eq7}
&\norm{\int_{0}^{M} du_{i_2-1}\int_{(0,U)^{n-2}\times (\beta/2n, \beta)} d^{n-1}u\; \hat \CS^{(n)}_{i_2}(u_1,...,u_{n-1},0)}_1  \leq \nn & \leq  
\int_0^M du_{i_2-1}\int_0^{U-\beta/2n} du_{n-1}\norm{\int_{(0,U)^{n-2}}d^{n-2}u\; \left[\prod_{\ell=1}^{n-2}\tilde\CK_{i_2,\ell} \tilde \CK B(u_{\ell-1}-u_{\ell})\right] B_T(u_{n-1})}
\norm{ \hat T^{-1}\CP  \tilde\CK P B\left(\frac \beta {2n}\right) }_1 \leq \nn & \leq
\beta\norm{\CK_a}^{n-1}\norm{\hat T^{-1}\CP  \tilde \CK P B\left(\frac\beta {2n}\right)}_1 \leq \nn  & \leq
C_n\beta^2\norm{\CK_a}^{n-1}
\end{align}
Where $C_n = \max\left\{\norm{\hat T^{-1}\CP  \tilde \CK P B\left(\beta/2n\right)}_1,\norm{\tilde\CK \hat T^{-1}\CP  PB\left(\beta/2n\right)}_1  \right\}$.\\
The case $i_2 = 1$ is now immediate, the only difference with the estimates \eqref{31:eq5} and \eqref{31:eq6} is that we do not have anymore the integration over $u_{i_2-1}$, leading to
\begin{align}
\norm{\CS^{(n)}_{1}(U,0)}_1 \leq  & \sum_{k=1}^n\norm{\int_{l_{\beta}^{-1}(k)} d^{n-1}u\; \hat \CS^{(n)}_{i_2}(u_1,...u_{n-1},\beta)}_1  \leq n C_n\beta^2\norm{\CK_a}^{n-1}
\end{align}
and
\begin{align}
\norm{\CS^{(n)}_{i_2}(U,0)}_1 \leq n C_n\beta^2 \norm{\CK_a}^{n-1}
\end{align}
The other contributions to analyse are the ones where there are no terms of the form $P\tilde\CK Q$ and $Q \tilde\CK P$. Let $i_3$ run over these contributions, using the estimates \eqref{31:eq7} and \eqref{31:eq6}, we can conclude that
\begin{align}
\norm{\CS^{(n)}_{i_3}(0)}_1 &\leq nC_n\beta^2 \norm{\CK_a}^{n-1}
\end{align}
To recover the norm of $\CS^{(n)}(U,\beta)$ we must put together all the contributions with the corresponding multiplicity. The index $i_1$ runs over $\frac{n(n+1)}{2}$ contributions, $i_2$ runs over $2n$ configurations, while the index $i_3$ over two configurations. Hence,
\begin{align}
\norm{\CS^{(n)}(U,0)}_1 \leq \left[\frac{n(n+1)}{2}\beta^2\norm{\tilde\CK P\hat T^{-1}\CP Q}_2^2 + 2(n+1)C_n \right]\norm{\CK_a}^{n-1}
\end{align}
Since $C_n$ grows at least as a polynomial for $n\gg 1$,
\begin{align}
\norm{\CS}_1 \leq \sum_{n=1}^\infty \int_0^\beta dU \norm{\CS^{(n)}(U)}_1 < \infty
\end{align} 
completing the proof.
\end{proof}

By looking closer to the formula \eqref{22:eq11} for the two point function of the perturbed state and \eqref{31:eq1.5} for the relative entropy we can find many analogies. Indeed we ask if we can find a closed formula for relative entropy in terms of the two point functions of the two states.
Exploiting the last Theorem and Propositions \ref{22:prop2}, \ref{22:prop3} about the perturbative expansion for the two point function of the perturbed state we state the following theorem.
\begin{theorem}
Let $\CK$ be an operator valued function satisfying Assumptions \ref{2A1}, \ref{2A2}, \ref{2A3} and fix $\lambda \in D$. Then, the relative entropy of $\omega_\lambda$ with respect to $\omega_\beta$ satisfies
\begin{align}\label{31:eq8}
S(\omega_\beta \Vert \omega_\lambda) = -\beta\; \Tr_{\CH_\beta}\int_0^1ds\;H_I(\lambda)\hat T^{-1}(B_T(s)- B_T(0))
\end{align}
where The operators $B(0)$ and $B(x)$ are, respectively, the two-point operators associated with the free state and the perturbed state corresponding to the one-particle interaction Hamiltonian $s\mapsto sH_I(\lambda)$.
\end{theorem}

\begin{proof}
Fix $\lambda\in D$. For each $s\in[0,1]$, let $t\mapsto \CU_t(s)$ denote the cocycle generated by the interaction Hamiltonian $s\hat H:=s\hat H(\lambda)$. We express the relative entropy \eqref{31:eq2} as
\begin{align}
S(\omega_\beta\Vert\omega_\lambda)
&=\hat \omega_\beta(\beta\hat H)+\log(\hat \omega_\beta(\CU_{i\beta}))\nn
&=\hat \omega_\beta(\beta\hat H)+\int_0^1ds\,\frac{d}{ds}\log(\hat \omega_\beta(\CU_{i\beta}(s))).
\end{align}

To compute the derivative of the Dyson cocycle, we differentiate its defining equation with respect to $s$. This yields
\begin{align}\label{31:eq9}
\frac{d}{dt}\frac{\partial}{\partial s}\CU_t(s)
&=i\CU_t(\lambda)\alpha_t(\hat H)
+is\frac{\partial}{\partial s}\CU_t(s)\alpha_t(\hat H).
\end{align}
The unique solution to \eqref{31:eq9} is given by
\begin{align}
\frac{\del}{\del s}\CU_t(s)
&=i\int_0^t d\tau\,\CU_\tau(s)\alpha_\tau(\hat H)\CU_\tau^*(s)\CU_t(s),
&& t\in\mathbb R.
\end{align}

Hence, letting $\{f_j\}_{j\in\mathbb N}$ be a basis of $\CH_\beta$, we obtain
\begin{align}\label{31.eq10}
\frac{d}{d\tau}\log(\hat \omega_\beta(\CU_{i\beta}(s)))
&=-\int_0^\beta d\tau\,\frac{\hat \omega_\beta(\CU_{i\tau}(s)\alpha_{i\tau}(\hat H)\CU_{i\tau}^*(s)\CU_{i\beta}(s))}{\hat \omega_\beta(\CU_{i\beta}(s))}\nn
&=-\int_0^\beta d\tau\,\frac{\hat \omega_\beta(\hat H \CU_{i\beta}(s))}{\hat \omega_\beta(\CU_{i\beta}(s))}\nn
&=-\beta\frac{\hat \omega_\beta(\hat H \CU_{i\beta}(s))}{\hat \omega_\beta(\CU_{i\beta}(s))}\nn
&=-\beta\sum_{j\in\mathbb N}\brakets{f_j,H_I\hat T^{-1}B_T(s)f_j}.
\end{align}

Where we used the invariance of a KMS state under the imaginary time evolution. From \eqref{31.eq10} follows that
\begin{align}
S(\omega_\beta\Vert\omega_\lambda)
&=\hat \omega_\beta(\beta\hat H)+\int_0^1ds\,\frac{d}{ds}\log(\hat \omega_\beta(\CU_{i\beta}(s)))\nn
&=-\beta\int_0^1ds\,\sum_{j\in\mathbb N}\brakets{f_j,H_I(\lambda)\hat T^{-1}(B_T(s)-B_T(0))f_j}\nn
&=-\beta\,\Tr_{\CH_\beta}\int_0^1ds\,H_I(\lambda)\hat T^{-1}(B_T(s)-B_T(0)).
\end{align}
When the Assumptions \ref{2A1}, \ref{2A2}, \ref{2A3} are satisfied, the operator inside the trace is trace class, so the trace is well defined and the relative entropy is finite.\\
\end{proof}

\section{Physical applications}\label{s:5}

In this section we apply the results of the preceding sections (in particular Theorem~\ref{2th1} and Theorem~\ref{31:prop1}) two some physical settings.

\subsection{Perturbations of the Unruh state in Schwarzschild spacetime}\label{ssec:41}

\subsubsection{Schwarzschild spacetime}\label{sssec:411}

The Schwarzschild spacetime $\SM$ is a static, spherically symmetric vacuum solution of Einstein's field equations outside a mass $M > 0$ and parametrized by the coordinates  $(t, r, \theta, \phi) \in \BR \times (0,\infty) \times \BS^2$ with metric
\begin{align}\label{s31:eq1}
ds^2 = -\left(1-\frac{2M}{r}\right)dt^2 + \left(1 - \frac{2M}{r}\right)^{-1}dr^2 + r^2d\Omega^2_{\BS^2} && r_S = 2M.
\end{align}
The Schwarzschild spacetime can be decomposed into the open Schwarzschild wedge $\SW$ ($r>r_S$), the black hole interior $\SB$ ($r<r_S$), and the event horizon $\SH_{ev}$ ($r=r_s$). Setting $r^* = r + r_S\log\abs{\frac{r}{r_S}-1}$, Eddington--Finkelstein coordinates $(\fu,\fv,\theta,\phi)$ are defined by
\begin{align}
&\fu := t- r^* \text{ in } \SW, \qquad \fu := -t-r^* \text{ in } \SB, \nn
&\fv := t + r^* \text{ in } \SW, \qquad \fv := t - r^* \text{ in } \SB,
\end{align}
The complete past event horizon $\SH^-$ (formally $\fv = -\infty$) and the past null infinity $\SI^-$ (formally $\fu = +\infty$) forms part of the boundary of $\SM$. The Killing vector $Y = \del_t$ (timelike in $\SW$) satisfies $Y =  \del_\fu \text{ on } \SH^{-}$ (for more details, see \cite{Unruh}).

\subsubsection{Construction of states in Schwarzschild spacetime}\label{sssec:412}
For a Ricci-flat massless scalar field, the Klein--Gordon operator is $\square_\SM$ (for further details see \cite{Moretti}). Following \cite{Dapp_Pina}, solutions on $\SW$ are encoded via boundary data on $\SH^-$ and $\mathscr{I}^-$:

\begin{theorem}[\cite{Dapp_Pina}]\label{412:th1}
Let $\Sol_\SW$ be the space of smooth solutions of $\square_\SW \phi = 0$ with  compactly supported restriction con every Cauchy surface, and define
\begin{align}
\FS(\SH^-) &= \bigg\{ \phi \in \Cinf{\BR\times\BS^2}\; \bigg|\; \phi(u,\theta,\phi) = 0 \textnormal{ near } \CB, \nn
&\qquad \exists C_\phi, C'_\phi \geq 0:\; \abs{\phi(u,\theta,\phi)} < \frac{C_\phi}{1+\abs{u}},\; \abs{\del_u\phi(u,\theta,\phi)} < \frac{C'_\phi}{1+\abs{u}} \bigg\}, \nn
\FS(\mathscr{I}^-) &= \bigg\{ \phi \in \Cinf{\BR\times\BS^2}\; \bigg|\; \phi(v,\theta,\phi) = 0 \textnormal{ near } i^0, \nn
&\qquad \exists C_\phi, C'_\phi \geq 0:\; \abs{\phi(v,\theta,\phi)} < \frac{C_\phi}{\sqrt{1+\abs{v}}},\; \abs{\del_v\phi(v,\theta,\phi)} < \frac{C'_\phi}{1+\abs{v}} \bigg\}.
\end{align}
There is an injective isometric $C^*$-homomorphism
\begin{align}\label{411:eq4}
\iota:\; W(\Sol_{\SW}, &\sigma_{\SW}) \longrightarrow W(\FS({\SH^-}), \sigma_{\SH^-}) \otimes W(\FS(\mathscr{I}^-), \sigma_{\mathscr{I}^-}) \nn
&\CW(\phi) \longmapsto \CW_{\SH^-}(\phi_{\SH^-}) \otimes \CW_{\mathscr{I}^-}(\phi_{\mathscr{I}^-}).
\end{align}
where for the precise definition of $\sigma_{\SH^-}$ and $\sigma_{\SI^-}$ see \cite{Unruh}.
\end{theorem}

Any boundary state $\omega$ pulls back to a bulk state $\omega_\SW = \iota^*\omega$. The Unruh state \cite{Unruh, Kay_Dimock, Unruh_eff, Schroer} arises globally on $\SM$ and restricts on $\SW$ to a KMS state on $\SH^-$ at inverse temperature $\beta = 4\pi r_S$ and the vacuum on $\mathscr{I}^-$:

\begin{prop}[\cite{Unruh, Kay_Dimock}]\label{412:prop1}
Let $\beta = 4\pi r_S$, the unique quasi-free state $\ww: W(S(\SH^-),\sigma_{\SH^-}) \to \BC$ with one-particle structure
\begin{align}
\CH_{\SH^-} = L^2(\BR\times\BS^2, d\mu(p)\wedge d\BS^2), \qquad \FK_{\SH^-} = \restr{\SF_\fu}{\SH^-}, \qquad d\mu(p) = \frac{2r_S^2p\,dp}{1-e^{-\beta p}},
\end{align}
is a $\beta$-KMS state with respect to the automorphism group generated by $\restr{Y}{\SH^-} = \del_u$, where 
\begin{align}
\SF_\fu\{f\}(p,\theta) := \int_{\BR}d\fu f(\fu,\theta)e^{-ip\fu} && \forall p \in \BR, \,\theta \in \BS^2, \quad f \in \FS(\SH^-)
\end{align}
is the $L^2$ $u$-Fourier transform
\end{prop}

\begin{defi}
The vacuum quasi-free state $\omega_{\mathscr{I}^-}$ on $W(S(\mathscr{I}^-),\sigma_{\mathscr{I}^-})$ has one-particle structure $\CH_{\mathscr{I}^-} = L^2(\BR_+\times\BS^2, 2p\,dp\wedge d\BS^2)$ and $\FK_{\mathscr{I}^-} = \restr{\SF}{\mathscr{I}^-}$, where $\SF$ is the $\fv$-Fourier transform. 
\end{defi}

\begin{prop}[\cite{Dapp_Pina}]
The Unruh state on $W(\Sol_\SW,\sigma_\SW)$ is $\omega_U := \iota^*(\ww \otimes \omega_{\mathscr{I}^-})$.
\end{prop}

\begin{rem}
Because $\omega_U$ originates as the restriction to $\SW$ of a globally defined state on $\SM$ it enjoys horizon regularity rather than being merely ad hoc on $\SW$.
\end{rem}

\subsubsection{Perturbations of KMS states in the Schwarzschild wedge}

We now begin to apply the concepts introduced so far. The first step is to construct a perturbation of the Unruh state that preserves its physically relevant properties. In particular, we require the perturbed state to retain the Hawking radiation phenomenon. A precise formulation of this requirement is provided by Fredenhagen and Haag \cite{Fredenhagen_Haag}: if a state is quasi-free, Hadamard, and coincides with the vacuum state on $\mathscr{I}^-$, then the response of a detector at asymptotically late times is thermal and is governed by a Bose--Einstein distribution at the Hawking temperature. We shall therefore perturb only the $\SH^-$ component while preserving the vacuum on $\mathscr{I}^-$.

Up to a constant factor, $(\CH_{\SH^-},\FK_{\SH^-})$ matches a one-particle structure of a KMS state on Minkowski spacetime for $m=0$, $d=4$. To introduce a suitable angular dependence, let $\{Y_{\ell m}\}$ be a real orthonormal basis of spherical harmonics and consider the operator $\FA$ on $L^2(\BS^2, d\BS^2)$ defined by
\begin{align}
\FA Y_{\ell m}=a_\ell Y_{\ell m},
\qquad
a_\ell:=e^{-\ell(\ell+1)} && \ell \in \BN, -\ell \leq m \leq \ell.
\end{align}
We introduce the function the family of invertible reparametrizations
\begin{align}\label{413:eq3}
\fw_\ell^{-1}(\fu)=\fu+\lambda a_\ell\chi(\fu) && \chi \in \Cinfc{\BR} && \chi'(\fu) > -1 \quad \forall u \in \BR
\end{align}
which are well defined for every $0<\lambda <1$. For each value of  $\ell, m$, we consider the dynamics generated by translations in the $\fw_\ell$ variable. Such a dynamics, for a fixed value of $\ell$, is generated by
\begin{align}
\del_{\fw_\ell} =\del_{\fu} + \lambda a_\ell \chi'(\fu)\del_{\fu}.
\end{align}
We now show that such a dynamics satisfies all the Assumptions we posed before.
\begin{prop}
The maps $\alpha^\fw_t:\KGAH\to\KGAH$, defined on generators by
\begin{align}\label{413:eq5}
\alpha^\fw_t(\CW(f))=\CW(f^\fw_t),
\qquad
f^\fw_t(\fu,\theta):=
\sum_{\ell,m}
f_{\ell m}\bigl(\fw_\ell^{-1}(\fw_\ell(\fu)-t)\bigr)
Y_{\ell m}(\theta),
\end{align}
form a one-parameter group of $*$-automorphisms of $\KGAH$.
\end{prop}

\begin{proof}
Group composition holds since
$(f^\fw_t)^\fw_s=f^\fw_{t+s}$ and $f^\fw_0=f$.
For $f,g\in S(\SH^-)$, using the orthogonality of the spherical harmonics, we obtain
\begin{align}
\sigma(f^\fw_t,g^\fw_t) &=
\sum_{\ell,m}\int_{\BR}d\fu\, \bigg[ f_{\ell m}\big(\fw_\ell^{-1}(\fw_\ell(\fu)-t)\big)
\partial_\fu g_{\ell m}\big(\fw_\ell^{-1}(\fw_\ell(\fu)-t)\big) + \nn  
& \hspace{50mm}- g_{\ell m}\big(\fw_\ell^{-1}(\fw_\ell(\fu)-t)\big)
\partial_\fu f_{\ell m}\big(\fw_\ell^{-1}(\fw_\ell(\fu)-t)\big)
\bigg]= \nn &= 
\sum_{\ell,m}\int_{\BR}d\fx\, f_{\ell m}(\fw_\ell^{-1}(\fx-t)) \partial_\fx g_{\ell m}(\fw_\ell^{-1}(\fx-t)) - g_{\ell m}(\fw_\ell^{-1}(\fx-t)) \partial_\fx f_{\ell m} \fw_\ell^{-1}(\fx-t)) = \nn &=
\sum_{\ell,m}\int_{\BR}d\fx'\, f_{\ell m}(\fw_\ell^{-1}(\fx'))\partial_{\fx'}g_{\ell m}(\fw_\ell^{-1}(\fx')) - g_{\ell m}(\fw_\ell^{-1}(\fx')) \partial_{\fx'} f_{\ell m}(\fw_\ell^{-1}(\fx'))  = \nn &=
\sum_{\ell,m}\int_{\BR}d\fu\, \left[ f_{\ell m}(\fu)\partial_\fu g_{\ell m}(\fu) - g_{\ell m}(\fu)\partial_\fu f_{\ell m}(\fu) \right] =\sigma(f,g).
\end{align}
Here we used successively $\fx=\fw_\ell(\fu)$, $\fx'=\fx-t$, and $\fu=\fw_\ell^{-1}(x')$.  Therefore, $\alpha^\fw_t$ preserves the symplectic form and extends to a $*$-automorphism of $\KGAH$.
\end{proof}

We now pass to the self-dual algebra $\KA(K,\CC,\gamma)$, where $K$ is the space of $\fu$-Fourier transforms of elements of $\FS(\SH^-)$ and $\CC$, $\gamma$ are the extensions of those defined in \eqref{22:eq0} and \eqref{22:eq01}. The one-parameter group $t \mapsto \alpha^\fw_t$ is the lift of a one parameter group of symplectic operators on $K$.

\begin{prop}
The one-parameter group
\begin{align}
L_t:K\ni\psi\longmapsto
\SF_\fu\bigl((\SF_\fu^{-1}\psi)^\fw_t\bigr)\in K
\end{align}
is strongly continuous and symplectic, with generator $\hat p+\CK(\lambda)\hat p$, where $\CK(\lambda)$ acts diagonally on the angular momentum sectors:
\begin{align}
\bigl(\CK(\lambda)\psi\bigr)_{\ell m} = \SF_\fu\left\{\lambda a_\ell\chi'(\fu) \right\}*\psi_{\ell m}.
\end{align}
Here the convolution is taken only in the radial variable. Moreover, for sufficiently small $\lambda$, $\CK$ satisfies Assumptions~\ref{2A1}, \ref{2A2} and \ref{2A3}.
\end{prop}

\begin{proof}
Symplecticity follows from the previous proposition, while strong continuity follows from the continuity of $\SF_\fu$ and the strong continuity of the radial evolutions.

Differentiating at $t=0$ gives, in each angular momentum sector,
\begin{align}
\left(\restr{\frac{1}{i}\frac{d}{dt}}{t=0}L_t\psi\right)_{\ell m}(p) &= 
\frac{1}{i}\restr{\frac{d}{dt}}{t=0} \int_{\BR^2}d\fu\,dp\, e^{-ip\fu} e^{ip\fw_\ell^{-1}(\fw_\ell(\fu)-t)}\psi_{\ell m}(p) = \nn &=
-\int_{\BR^2}d\fu\,dp\, p(1+\lambda a_\ell\chi'(\fu)) e^{-ip\fu}e^{ip\fu} \psi_{\ell m}(p) = \nn &=
\left[ \hat p\psi+\CK_\ell(\lambda)\hat p\psi \right]_{\ell m}(p),
\end{align}
Since the kernel of $A$ is bounded and $\chi\in\Cinfc{\BR}$, the absolute value of the kernel of $\CK$ is bounded by a convolution kernel associated with a Schwartz and, by choosing $\lambda$ small enough, we can apply Proposition \ref{a:prop1} given also that $m=0$ and $d=4<3$. Therefore $\CK(\lambda)$ satisfies Assumptions \ref{2A1}, \ref{2A2} and \ref{2A3} on $D$.
\end{proof}

By Theorems~\ref{22:th1} and \ref{31:prop1}, the relative entropy with respect to the Unruh state is finite and given by the trace of an operator of the form \eqref{31:eq8}.\\Notice that, in this case, the relative entropy is computed on the boundary von Neumann algebra, which may, in principle, be bigger than the corresponding bulk algebra. Consequently, this computation may lead to an overestimation of the relative entropy. A more detailed analysis of this issue can be found in \cite{DappiaggiMorinelliMorsellaRanallo2025}.

\subsection{Localized perturbation of the mass}

Let us consider a scalar quantum field theory in four-dimensional
Minkowski spacetime $\BM$, with coordinates $(t,\bold{x})$ and metric
$\eta = \diag(-1,1,1,1)$.

We consider a localized perturbation of the mass of the scalar field.
Let $ C^{\infty}_{sc}(\BM)$ be the space of spacelike compact smooth functions, $g$ a smooth function with the following properties
\begin{align}\label{421:eq0}
\chi\in C^{\infty}_{sc}(\BM), && \chi\not\equiv 0 && \del_t \chi \equiv 0
\end{align}
and define the perturbed mass as
\begin{align}
m_\lambda^2(x):=m^2(1+\lambda \chi(x)),
\qquad \abs{\lambda}<1.
\end{align}
The corresponding Klein--Gordon equation is
\begin{align}
(\square+m^2)\phi(x)+\lambda m^2\chi(x)\phi(x)=0.
\end{align}
Thus, the perturbation acts as an external potential $V_\lambda(x)=\lambda m^2\chi(x)$. The interacting dynamics $L$ is defined on $\CH_\beta$ as
\begin{align}
L: \BR \rightarrow Sp(\CH_\beta) && L_t :=e^{itH(\lambda)} && H(\lambda) := \sign(\CP )\sqrt{\hat w_p^2 + \lambda\hat{\FG}} 
\end{align}
Where $\hat{\FG}$ is the convolution operator associated with the Fourier transform of $m^2\chi$. 
The Fourier transform of $m^2\chi$ is a Schwartz function, consequently, the corresponding convolution operator has a rapidly decreasing integral kernel in the momentum variable. \\
We now describe the associated operator theoretic construction. Throughout this application, we assume $m>0$.
For sufficiently small $\lambda$, we define the analytic operator family
\begin{align}\label{421:eq1}
\CK(\lambda):=(\hat  w_p^2+\lambda\CG)^{1/2}\hat  w_p^{-1}-1 && \CG := \begin{pmatrix}
\hat \FG & 0\\
0 & \hat \FG
\end{pmatrix}
\end{align}
The square root is understood through the functional calculus.\\
We shall show that, for sufficiently small $\lambda$, this operator family satisfies Assumptions \ref{2A1}, \ref{2A2} and \ref{2A3}.

\begin{prop}
There exists $r>0$ such that, for $D:=(-r,r)$ the operator-valued function $\CK$ satisfies Assumptions \ref{2A1}, \ref{2A2} and \ref{2A3}.
\end{prop}
\begin{proof}
We prove that $\CK(\lambda)$ satisfies the hypotheses of Proposition \ref{a:prop1}.

We use the integral representation of the square root in terms of the resolvent
\begin{align}
(\hat  w_p^2+\lambda \CG)^{1/2}-\hat  w_p = \frac{1}{\pi}\int_0^\infty ds\,s^{1/2}\left[(\hat  w_p^2+s)^{-1}-(\hat  w_p^2+\lambda \CG+s)^{-1}\right].
\end{align}
By the resolvent identity, this gives
\begin{align}\label{421:eq2}
\CK(\lambda) = \frac{\lambda}{\pi}\int_0^\infty ds\,s^{1/2}(\hat w_p^2+s)^{-1}\CG(\hat w_p^2+\lambda \CG+s)^{-1}\hat w_p^{-1}.
\end{align}

Let $\CR_s:=(\hat w_p^2 +s)^{-1}$. We can expand the resolvent as
\begin{align}
(\hat w_p^2+\lambda \CG+s)^{-1}= \CR_s\sum_{n=0}^\infty (-\lambda \CG \CR_s)^n.
\end{align}
Substituting this expression into \eqref{421:eq2},
\begin{align}\label{421:eq3}
\CK(\lambda) =\frac{\lambda}{\pi}\sum_{n=0}^\infty(-\lambda)^n\int_0^\infty ds\,s^{1/2}\CR_s(\CG \CR_s)^{n+1} \hat w_p^{-1}.
\end{align}
We observe that $\CR_t$ is a multiplicative operator with bounded multiplicative kernel, hence, denoting with $\hat \CG$ the kernel of $\CG$, we get
\begin{align}\label{421:eq3}
\abs{\hat \CK(p,q)} \leq \frac{\lambda}{\pi}\sum_{n=0}^\infty(-\lambda)^n\int_0^\infty ds\,\frac{s^{1/2}}{m^2(m^2 + s)^{n+2}} |\hat \CG|^{*(n+1)}(p,q).
\end{align}
Where $*(n+1)$ stands for the $(n+1)$-th convolution power. Furthermore, the integral in $s$ is finite for every $n\geq 0$ and $|\hat \CG|^{*(n+1)}(p,q)$ is again a convolution kernel associated with a Schwartz function. The same procedure, with the fact that the derivatives of the multiplicative kernel of $R_s$ are bounded functions, yields the same  result also for $\del_{p^\alpha}$ for every $\alpha \in \BN_d$. By choosing $r$ small enough
we can therefore apply Proposition \ref{a:prop1}. Since $m>0$ and $d=4>2$, it implies that $\CK$ satisfies Assumptions \ref{2A1}, \ref{2A2} and \ref{2A3} on $D$.
\end{proof}

\section*{Acknowledgments}
I would like to express my sincere gratitude to my PhD supervisor, Professor Nicola Pinamonti, for his guidance, support, and valuable discussions through the development of this work.  The work of A.P. was supported by a PhD scholarship of the University of Genoa. I am grateful for the support of the National Group of Mathematical Physics (GNFM-INdAM).  The research presented in this paper was supported in part by the MIUR
Excellence Department Project 2023-2027 awarded to the Department of Mathematics of the University of Genova, CUPD33C23001110001.

\appendix

\section{Appendix}\label{app1}

\begin{prop}\label{a:prop1}
Let $\CK(\lambda) \in B(K)$ be, for every $\lambda \in D$, an operator with integral kernel $\hat{\CK}_\lambda$ such that, for every $N \in \BN$, $\alpha \in \BN^d$ there exist $C^{\alpha}_N$ such that
\begin{align}
|\del_q^\alpha\hat{\CK}_\lambda(q,p)|\leq F^\alpha_N(p-q)=\frac{C^\alpha_N}{1+|p-q|^N} \qquad |\del_p^\alpha\hat{\CK}_\lambda(q,p)|\leq F^\alpha_N(p-q)=\frac{C^\alpha_N}{1+|p-q|^N} \qquad \forall p,q \in \BR^d 
\end{align}
and 
\begin{align}
\sup_{p \in \BR^d}\int_{\BR^d} F^0_N(p-q)d\mu(q) < \frac{1-\epsilon}{3} \quad \textnormal{for some } N\gg d-1 && d\mu = \delta(p^2+m^2)\frac{d^dp}{(2\pi)^d}
 \end{align}
Then, if either $m\neq 0$, $d>2$ or $m=0$, $d>3$, $\CK$ satisfies Assumptions \ref{2A1}, \ref{2A2} and \ref{2A3}.
\end{prop}
\begin{proof}
Fix $\lambda \in D$ and, with a slight abuse of notation, define $\CK := \CK(\lambda)$ with kernel $\hat \CK:=\hat\CK_\lambda$.\\

\emph{Assumptions \ref{2A1} and \ref{2A2}}. The kernel of the closure $\tilde\CK$ of $\CK$ in $\CH_\beta$ is $(p,q)\rightarrow \hat\CK(q,p)\tanh\left(\frac{\beta | p_0|}{2}\right)$, hence we can use the Shur test to verify that $\CK_a$ is bounded. 
\begin{align}\label{a:eq1}
\smallnorm{\CK_af}_{\CH_\beta} \leq \sup_{p \in \BR^d}\int_{\BR^d}| \hat \CK(p,q)|d\mu(q) \leq \sup_{p \in \BR^d}\int_{\BR^d} F^0_N(p-q)d\mu(q)
\end{align}
By choosing $N$ large enough, this inequality guarantees that $\CK_a$ is bounded on $\CH_\beta$ with a norm strictly smaller than $\frac{1-\epsilon}{3}$.
Now we investigate the properties of the operator 
\begin{align}
\sqrt{G_\beta}\tilde\CK\CP  \sqrt{\CC G_\beta\CC} := \frac{1}{2}\sqrt{\sign(\CP )+\coth\left(\frac{\beta|\CP |}{2}\right)}\tilde\CK \CP  \sqrt{\coth\left(\frac{\beta|\CP |}{2}\right)-\sign(\CP )}
\end{align}
on $K$. defined on $K$. To prove that this operator belongs to the Hilbert-Schmidt class on the completed space $K$ (endowed with the scalar product given in \eqref{22:eq0}), we need its integral kernel to lie in $L^2\left(\BR^d\times \BR^d, d\mu\times d\mu\right)$ with $d\mu = \frac{d^dp}{(2\pi)^d}\delta(p^2+m^2)$. Bounding the Hilbert-Schmidt norm yields
\begin{align}
\norm{\sqrt{G_\beta}\CK p_0 \sqrt{\CC G_\beta\CC}}_{2,K} \leq &\frac{(C_N^0)^2}{2}\int_{\BR^{2d}}\frac{d^dpd^dq}{(2\pi)^{2d}}\delta(p^2+m^2)\delta(q^2+m^2)\frac{1}{(1+|p_0 -q_0|^N)^2}\frac{\sign(q_0)}{1-e^{-\beta  q_0}}\frac{p_0^2\sign(p_0)}{e^{\beta p_0}-1} \leq \nn \leq &
\frac{(C_N^0)^2}{8}\int_{\BR^{2d-2}}\frac{d^{d-1}pd^{d-1}q}{(2\pi)^{2d} w_pw_q}\frac{w_q^2+ w_p^2}{(1+| w_p - w_q|^N)^2}\frac{1}{1-e^{-\beta  w_q}}\frac{1}{e^{\beta  w_p}-1} + \nn + &
\frac{(C_N^0)^2}{8}\int_{\BR^{2d-2}}\frac{d^{d-1}pd^{d-1}q}{(2\pi)^{2d} w_pw_q}\frac{1}{(1+| w_p + w_q|^N)^2}\frac{1}{e^{\beta  w_q}-1}\frac{ w_p^2}{e^{\beta  w_p}-1} + \nn + &
\frac{(C_N^0)^2}{8}\int_{\BR^{2d-2}}\frac{d^{d-1}pd^{d-1}q}{(2\pi)^{2d} w_pw_q}\frac{1}{(1+| w_p + w_q|^N)^2}\frac{1}{1-e^{-\beta  w_q}}\frac{ w_p^2}{1-e^{-\beta  w_p}}
\end{align}
Each of the three integrals appearing in the estimate are finite since, also for $m=0$, for $d>2$, there is no singularity in $q=0$, $p=0$ and for $N$ large enough, the product of the Bose factors with $F^{0}_N$ decreases rapidly enough in every direction.\\
\emph{Assumption \ref{2A3}}. Fix $u \in (0,\beta)$. Consider the following unitary maps
\begin{align}
U :\;& \kh_\beta \longrightarrow L^2(\BR^{d-1}, d^{d-1}p)  && \tilde U := U \oplus \overline U : \;\CH_\beta \longrightarrow L^2(\BR^{d-1}, d^{d-1}p)\oplus L^2(\BR^{d-1}, d^{d-1}p)  \nn
& f \rightarrow (2\pi)^{\frac{d-1}{2}}\left(\frac{\coth\left(\beta \hat w_p/2\right)}{\hat w_p}\right)^{1/2}f 
\end{align}
The operators $\CO_1 := \tilde U\tilde \CK P \hat T^{-1}\CP  B(u) \tilde U^\dagger$, $\CO_2 := \tilde U \hat T^{-1}\CP \tilde \CK PB(u)\tilde U^\dagger$ have kernel
\begin{align}
\hat\CO_1(p,q)&= (2\pi)^{d-1}\left(\frac{\coth\left(\frac{\beta  w_p}{2}\right)}{ w_p}\right)^{1/2}\hat \CK(\pm w_p, w_q , \bold p,\bold q) \frac{w_q e^{-uw_q}}{1-e^{-\beta w_q}}\left(w_q\tanh\left(\frac{\beta w_q}{2}\right)\right)^{1/2} \nn 
\hat\CO_2(p,q)&= (2\pi)^{d-1}\coth\left(\frac{\beta  w_p}{2}\right)\left(\frac{ w_p}{\tanh\left(\frac{\beta  w_p}{2}\right)}\right)^{1/2}\hat \CK(\pm w_p, w_q , \bold p,\bold q) \frac{w_q e^{-uw_q}}{1-e^{-\beta w_q}}\left(\frac{\tanh\left(\frac{\beta w_q}{2}\right)}{w_q}\right)^{1/2}
\end{align}
The operator $\CO_i$ ($i = 1,2$) decomposes into the direct sum of operators on $L^2(\BR^{d-1}, d^{d-1}p)$ (i.e. $P\CO_i P$, $Q\CO_i Q$, $P\CO_i Q$, $Q\CO_i P$).\\
When $m \neq 0$, from \eqref{a:eq1} we can conclude that $\hat \CO_1 \in \CS(\BR^{d-1}\times\BR^{d-1})$, hence (see Theorem 20.12 of \cite{Wong2014}, or \cite{BirmanSolomyak1969, BirmanSolomyak1980}) every direct summand of $\CO_i$ is trace class, then $\CO_i$ is trace class.\\
To prove that $\CO_i$ is trace class also in the massless case we define the harmonic oscillator operator
\begin{align}
H_A := -\Delta + |p|^2 
\end{align}
Choose $r \in (\frac{d-1}{2}, \frac{d+1}{2})$. For $i=1,2$, we write the kernels in the form
\begin{align}
\hat\CO_i(p,q) =(2\pi)^{d-1}\frac{1}{|p|}z_i(p,q)b_i(q),
\end{align}
where
\begin{align}
z_1(p,q) :=\left(\coth\left(\frac{\beta  w_p}{2}\right) w_p\right)^{1/2} \hat\CK( \pm  w_p,w_q,\bold p,\bold q) &&
b_1(q) :=\frac{w_q e^{-u w_q}}{1-e^{-\beta w_q}}\left( w_p\tanh\left(\frac{\beta  w_p}{2}\right)\right)^{1/2} ,
\end{align}
and
\begin{align}
z_2(p,q) :=\left(\frac{ w_p}{\tanh(\beta w_p/2)}\right)^{3/2}
\hat\CK(\pm w_p,w_q,\bold p,\bold q) &&
b_2(q) :=\frac{w_q e^{-u w_q}}{1-e^{-\beta w_q}}\left(\frac{\tanh\left(\frac{\beta w_q}{2}\right)}{w_q}\right)^{1/2}.
\end{align}
Let $\rho: \BR \ni s \mapsto (1+s^2)^{-M/2} \in \BR$, with $M$ sufficiently large. We first observe that
\begin{align}
\norm{H_A^{-r/2}\rho(\CP )}_2^2 &=\Tr(\rho(\CP ) H_A^{-r}\rho(\CP )) =\int_{\mathbb R^{d-1}}d^{d-1}q\,\rho(q)^2 H_A^{-r}(q,q) <\infty,
\end{align}
The integral formula for the trace can be used since $\rho(\CP)^2 H_A^{-r}$ is an Hilbert -Schmidt operator with regular kernel on the diagonal. The estimates for the diagonal of the integral kernel of negative powers of the harmonic oscillator follow directly
from the sharp estimates established in \cite[Theorem 2.4]{NowakStempak2013} for $r>(d-1)/2$.
On the other hand, 
\begin{align}\label{a:eq2}
\sum_{j=1}^{d-1}\int_{\mathbb R^{d-1}}d^{d-1}pd^{d-1}q\,\abs{H_{A,q}^{r/2}\rho(q)^{-1}\partial_{p_j}\big(z_i(p,q)b_i(q)\big)}^2 <\infty,\qquad i=1,2.
\end{align}
For $q\rightarrow 0$ the integrand goes like $|q|$ and $H_A^{r/2}|q|$ is square integrable near 0, while the derivative bounds on $\hat\CK$, together with the exponential factor in $b_2$ or $b_1$, give integrability at infinity.

We now apply Hardy's inequality, valid for $d-1\geq 3$, in the $p$-variable:
\begin{align}
\int_{\mathbb R^{d-1}}\frac{|f(p)|^2}{|p|^2}\,d^{d-1}p \leq \frac{4}{(d-3)^2} \int_{\mathbb R^{d-1}}|\nabla_p f(p)|^2\,d^{d-1}p, \qquad f\in \FH^1(\mathbb R^{d-1})
\end{align}
where $\FH^1$ is the first-order Sobolev space.\\
Since $H_A$ acts in the $q$-variable, it commutes with $\nabla_p$. Consequently, for $i=1,2$,
\begin{align}
&\norm{\CO_i H_A^{r/2}\rho^{-1}(\CP )}_2^2  =(2\pi)^{{2d-2}}\int_{\mathbb R^{{2d-2}}}\frac{1}{|p|^2} \left|H_{A,q}^{r/2}\rho(q)^{-1}z_i(p,q)b_i(q)\right|^2 \,d^{d-1}p\,d^{d-1}q \nn &\quad\leq
\frac{4(2\pi)^{{2d-2}}}{(d-3)^2} \sum_{j=1}^{d-1}\int_{\mathbb R^{{2d-2}}}  \left|H_{A,q}^{r/2}\rho(q)^{-1} \partial_{p_j}z_i(p,q)b_i(q)\right|^2 \,d^{d-1}p\,d^{d-1}q  <\infty
\end{align}
where the last inequality follows from \eqref{a:eq2}.

Finally, we have the factorization
\begin{align}
\CO_i  = \big(\CO_i \rho^{-1}(\CP )H_A^{r/2}\big) \big( H_A^{-r/2}\rho(\CP )\big).
\end{align}
Both factors are Hilbert--Schmidt, and therefore
\begin{align}
\norm{\CO_i}_1 \leq \norm{\CO_i\rho^{-1}(\CP )H_A^{r/2}}_2
\norm{ H_A^{-r/2}\rho(\CP )}_2 <\infty, 
\qquad i=1,2.
\end{align}
This proves that both $\CO_1$ and $\CO_2$ are trace class. The result about the finiteness of the trace norm of $ B\left(u\right)P\tilde\CK(\lambda)$ follows directly from the estimate for $\CO_1$\\
To see how the trace norm of $\CO_i$ behaves as $u\rightarrow 0$, it is enough to observe that $e^{-uw_q} \leq \frac{i}{(uw_q)^N}$ for every $N \in \BN$.\\

\end{proof}

\printbibliography

@article{Pinamonti_Fredenhagen,
    author = "Brunetti, Romeo and Fredenhagen, Klaus and Pinamonti, Nicola",
    title = "{Thermodynamical aspects of fermions in external electromagnetic fields}",
    eprint = "2505.22413",
    archivePrefix = "arXiv",
    primaryClass = "math-ph",
    month = "6",
    year = "2025"
}

@article{DAngelo2023,
    author = {D'Angelo, Edoardo},
    title = {Relative Entropy from Coherent States in Black Hole Thermodynamics and Cosmology},
    year = {2023},
    eprint = {2309.01548},
    archivePrefix = {arXiv},
    primaryClass = {gr-qc}
}

@article{CiolliLongoRuzzi2019,
    author  = {Ciolli, Fabio and Longo, Roberto and Ruzzi, Giuseppe},
    title   = {The Information in a Wave},
    journal = {Communications in Mathematical Physics},
    volume  = {379},
    number  = {3},
    pages   = {979--1000},
    year    = {2019},
    doi     = {10.1007/s00220-019-03593-3},
    eprint  = {1906.01707},
    archivePrefix = {arXiv},
    primaryClass = {math-ph}
}

@article{Galanda2023,
    author = "Galanda, Stefano and Much, Albert and Verch, Rainer",
    title = "{Relative Entropy of Fermion Excitation States on the CAR Algebra}",
    eprint = "2305.02788",
    archivePrefix = "arXiv",
    primaryClass = "math-ph",
    doi = "10.1007/s11040-023-09464-7",
    journal = "Math. Phys. Anal. Geom.",
    volume = "26",
    number = "3",
    pages = "21",
    year = "2023"
}

@book{Moretti2018,
  author    = {Moretti, Valter},
  title     = {Spectral Theory and Quantum Mechanics},
  subtitle  = {Mathematical Foundations of Quantum Theories, Symmetries and Introduction to the Algebraic Formulation},
  edition   = {2},
  publisher = {Springer},
  address   = {Cham},
  year      = {2018},
  doi       = {10.1007/978-3-319-70706-3}
}

@misc{Galanda_Pinamonti,
  title         = {Equilibrium states for non relativistic Bose gases and the Gross-Pitaevskii limit},
  author        = {Galanda, Stefano and Pinamonti, Nicola},
  year          = {2026},
  eprint        = {2606.25775},
  archivePrefix = {arXiv},
  primaryClass  = {math-ph},
  doi           = {10.48550/arXiv.2606.25775},
  url           = {https://arxiv.org/abs/2606.25775}
}

@article{Araki1970,
  author  = {Araki, Huzihiro},
  title   = {On quasifree states of {CAR} and {Bogoliubov} automorphisms},
  journal = {Publications of the Research Institute for Mathematical Sciences},
  volume  = {6},
  pages   = {385--442},
  year    = {1970/71}
}

@article{AriasBlancoCasiniHuerta2017,
  author  = {Arias, R. E. and Blanco, D. D. and Casini, H. and Huerta, M.},
  title   = {Local temperatures and local terms in modular Hamiltonians},
  journal = {Physical Review D},
  volume  = {95},
  pages   = {065005},
  year    = {2017}
}

@article{AriasCasiniHuertaPontello2018,
  author  = {Arias, R. E. and Casini, H. and Huerta, M. and Pontello, D.},
  title   = {Entropy and modular Hamiltonian for a free chiral scalar in two intervals},
  journal = {Physical Review D},
  volume  = {98},
  pages   = {125008},
  year    = {2018}
}

@misc{Baranov2024,
  author        = {Baranov, M. A.},
  title         = {Reduced density matrix and entanglement Hamiltonian for a free real scalar field on an interval},
  year          = {2024},
  eprint        = {2412.13777v2},
  archivePrefix = {arXiv}
}

@article{BlancoPerezNadal2019,
  author  = {Blanco, D. and P{\'e}rez-Nadal, G.},
  title   = {Modular Hamiltonian of a chiral fermion on the torus},
  journal = {Physical Review D},
  volume  = {100},
  pages   = {025003},
  year    = {2019}
}

@article{BorchersYngvason1999,
  author  = {Borchers, H. J. and Yngvason, J.},
  title   = {Modular groups of quantum fields in thermal states},
  journal = {Journal of Mathematical Physics},
  volume  = {40},
  pages   = {601--624},
  year    = {1999}
}

@article{BorchersBuchholz1999,
  author  = {Borchers, H. J. and Buchholz, D.},
  title   = {Global properties of vacuum states in de {Sitter} space},
  journal = {Annales de l'Institut Henri Poincar{\'e} Physique Th{\'e}orique},
  volume  = {70},
  pages   = {23--40},
  year    = {1999}
}

@article{BostelmannCadamuroMinz2023,
  author  = {Bostelmann, H. and Cadamuro, D. and Minz, C.},
  title   = {On the mass dependence of the modular operator for a double cone},
  journal = {Annales Henri Poincar{\'e}},
  volume  = {24},
  pages   = {3031--3054},
  year    = {2023}
}

@misc{BostelmannCadamuroMinz2026,
  author        = {Bostelmann, H. and Cadamuro, D. and Minz, C.},
  title         = {Numerical approach to the modular operator for fermionic systems},
  year          = {2026},
  eprint        = {2605.20001v1},
  archivePrefix = {arXiv}
}

@incollection{Buchholz1978,
  author    = {Buchholz, D.},
  title     = {On the structure of local quantum fields with non-trivial interaction},
  booktitle = {Proceedings of the International Conference on Operator Algebras, Ideals and Their Applications in Theoretical Physics, {Leipzig} 1977},
  series    = {Teubner-Texte zur Mathematik},
  publisher = {Teubner},
  address   = {Leipzig},
  pages     = {146--153},
  year      = {1978}
}

@article{BuchholzFlorigSummers2000,
  author  = {Buchholz, D. and Florig, M. and Summers, S. J.},
  title   = {The second law of thermodynamics, {TCP}, and {Einstein} causality in anti-de {Sitter} space-time},
  journal = {Classical and Quantum Gravity},
  volume  = {17},
  pages   = {L31--L37},
  year    = {2000}
}

@article{BuchholzMundSummers2001,
  author  = {Buchholz, D. and Mund, J. and Summers, S. J.},
  title   = {Transplantation of local nets and geometric modular action on {Robertson--Walker} space-times},
  journal = {Fields Institute Communications},
  volume  = {30},
  pages   = {65},
  year    = {2001}
}

@article{BuchholzMundSummers2002,
  author  = {Buchholz, D. and Mund, J. and Summers, S. J.},
  title   = {Covariant and quasi-covariant quantum dynamics in {Robertson--Walker} space-times},
  journal = {Classical and Quantum Gravity},
  volume  = {19},
  pages   = {6417},
  year    = {2002}
}

@article{CadamuroFrobMinz2025,
  author  = {Cadamuro, D. and Fr{\"o}b, M. B. and Minz, C.},
  title   = {Modular {Hamiltonian} for fermions of small mass},
  journal = {Annales Henri Poincar{\'e}},
  volume  = {26},
  pages   = {4071--4108},
  year    = {2025}
}

@misc{CadamuroFrobPerezNadal2024,
  author        = {Cadamuro, D. and Fr{\"o}b, M. B. and P{\'e}rez-Nadal, G.},
  title         = {Modular {Hamiltonian} and modular flow of massless fermions on a cylinder},
  year          = {2024},
  eprint        = {2406.19360v1},
  archivePrefix = {arXiv}
}

@article{CasiniHuerta2009Disjoint,
  author  = {Casini, H. and Huerta, M.},
  title   = {Reduced density matrix and internal dynamics for multicomponent regions},
  journal = {Classical and Quantum Gravity},
  volume  = {26},
  pages   = {185005},
  year    = {2009}
}

@article{CasiniHuertaMyers2011,
  author  = {Casini, H. and Huerta, M. and Myers, R. C.},
  title   = {Towards a derivation of holographic entanglement entropy},
  journal = {Journal of High Energy Physics},
  number  = {5},
  pages   = {036},
  year    = {2011}
}

@article{CasiniTesteTorroba2017,
  author  = {Casini, H. and Test{\'e}, E. and Torroba, G.},
  title   = {Modular {Hamiltonians} on the null plane and the {Markov} property of the vacuum state},
  journal = {Journal of Physics A: Mathematical and Theoretical},
  volume  = {50},
  pages   = {364001},
  year    = {2017}
}

@article{CasiniHuerta2008,
  author  = {Casini, H. and Huerta, M.},
  title   = {Analytic results on the geometric entropy for free fields},
  journal = {Journal of Statistical Mechanics: Theory and Experiment},
  pages   = {P01012},
  year    = {2008}
}

@article{ChandrasekaranLongoPeningtonWitten2023,
  author  = {Chandrasekaran, V. and Longo, R. and Penington, G. and Witten, E.},
  title   = {An algebra of observables for de {Sitter} space},
  journal = {Journal of High Energy Physics},
  number  = {2},
  pages   = {082},
  year    = {2023}
}

@article{DappiaggiMorinelliMorsellaRanallo2025,
  author  = {Dappiaggi, C. and Morinelli, V. and Morsella, G. and Ranallo, A.},
  title   = {The modular {Hamiltonian} in asymptotically flat spacetime conformal to {Minkowski}},
  journal = {Communications in Mathematical Physics},
  volume  = {406},
  pages   = {268},
  year    = {2025}
}

@article{EckmannOsterwalder1973,
  author  = {Eckmann, J.-P. and Osterwalder, K.},
  title   = {An application of {Tomita}'s theory of modular {Hilbert} algebras: {Duality} for free {Bose} fields},
  journal = {Journal of Functional Analysis},
  volume  = {13},
  pages   = {1--12},
  year    = {1973}
}

@article{FiglioliniGuido1989,
  author  = {Figliolini, F. and Guido, D.},
  title   = {The {Tomita} operator for the free scalar field},
  journal = {Annales de l'Institut Henri Poincar{\'e} Physique Th{\'e}orique},
  volume  = {51},
  pages   = {419--435},
  year    = {1989}
}

@article{FiglioliniGuido1994,
  author  = {Figliolini, F. and Guido, D.},
  title   = {On the type of second quantization factors},
  journal = {Journal of Operator Theory},
  volume  = {31},
  pages   = {229--252},
  year    = {1994}
}

@article{Foit1983,
  author  = {Foit, J. J.},
  title   = {Abstract twisted duality for quantum free {Fermi} fields},
  journal = {Publications of the Research Institute for Mathematical Sciences},
  volume  = {19},
  pages   = {729--741},
  year    = {1983}
}

@article{Frob2023,
  author  = {Fr{\"o}b, M. B.},
  title   = {Modular {Hamiltonian} for de {Sitter} diamonds},
  journal = {Journal of High Energy Physics},
  number  = {12},
  pages   = {074},
  year    = {2023}
}

@article{HislopLongo1982,
  author  = {Hislop, P. D. and Longo, R.},
  title   = {Modular structure of the local algebras associated with the free massless scalar field theory},
  journal = {Communications in Mathematical Physics},
  volume  = {84},
  pages   = {71--85},
  year    = {1982}
}

@article{Hislop1988,
  author  = {Hislop, P. D.},
  title   = {Conformal covariance, modular structure, and duality for local algebras in free massless quantum field theories},
  journal = {Annals of Physics},
  volume  = {185},
  pages   = {193--230},
  year    = {1988}
}

@article{Hollands2021,
  author  = {Hollands, S.},
  title   = {On the modular operator of multi-component regions in chiral {CFT}},
  journal = {Communications in Mathematical Physics},
  volume  = {384},
  pages   = {785--828},
  year    = {2021}
}

@article{JaverzatTonni2022,
  author  = {Javerzat, N. and Tonni, E.},
  title   = {On the continuum limit of the entanglement {Hamiltonian} of a sphere for the free massless scalar field},
  journal = {Journal of High Energy Physics},
  number  = {2},
  pages   = {086},
  year    = {2022}
}

@article{Kay1985DoubleWedge,
  author  = {Kay, B. S.},
  title   = {The double-wedge algebra for quantum fields on {Schwarzschild} and {Minkowski} spacetimes},
  journal = {Communications in Mathematical Physics},
  volume  = {100},
  pages   = {57--81},
  year    = {1985},
  note    = {Correction: arXiv:2506.15731v1 (2025)}
}

@article{KayWald1991,
  author  = {Kay, B. S. and Wald, R. M.},
  title   = {Theorems on the uniqueness and thermal properties of stationary, non-singular, quasifree states on spacetimes with a bifurcate {Killing} horizon},
  journal = {Physics Reports},
  volume  = {207},
  pages   = {49--136},
  year    = {1991}
}

@article{KlichVamanWong2017,
  author  = {Klich, I. and Vaman, D. and Wong, G.},
  title   = {Entanglement {Hamiltonians} for chiral fermions with zero modes},
  journal = {Physical Review Letters},
  volume  = {119},
  pages   = {120401},
  year    = {2017}
}

@article{LaPianaMorsella2025,
  author  = {La Piana, F. and Morsella, G.},
  title   = {The fermionic massless modular {Hamiltonian}},
  journal = {Communications in Mathematical Physics},
  volume  = {406},
  pages   = {81},
  year    = {2025}
}

@article{LashkariLiuRajagopal2021,
  author  = {Lashkari, N. and Liu, H. and Rajagopal, S.},
  title   = {Modular flow of excited states},
  journal = {Journal of High Energy Physics},
  number  = {9},
  pages   = {166},
  year    = {2021}
}

@article{LashkariLiuRajagopal2023,
  author  = {Lashkari, N. and Liu, H. and Rajagopal, S.},
  title   = {Perturbation theory for the logarithm of a positive operator},
  journal = {Journal of High Energy Physics},
  number  = {11},
  pages   = {097},
  year    = {2023}
}

@article{LongoMartinettiRehren2010,
  author  = {Longo, R. and Martinetti, P. and Rehren, K.-H.},
  title   = {Geometric modular action for disjoint intervals and boundary conformal field theory},
  journal = {Reviews in Mathematical Physics},
  volume  = {22},
  pages   = {331--354},
  year    = {2010}
}

@article{LongoMorsella2023,
  author  = {Longo, R. and Morsella, G.},
  title   = {The massless modular {Hamiltonian}},
  journal = {Communications in Mathematical Physics},
  volume  = {400},
  pages   = {1181--1201},
  year    = {2023}
}

@article{MintchevTonni2021Boundary,
  author  = {Mintchev, M. and Tonni, E.},
  title   = {Modular {Hamiltonians} for the massless {Dirac} field in the presence of a boundary},
  journal = {Journal of High Energy Physics},
  number  = {3},
  pages   = {204},
  year    = {2021}
}

@article{MintchevTonni2021Defect,
  author  = {Mintchev, M. and Tonni, E.},
  title   = {Modular {Hamiltonians} for the massless {Dirac} field in the presence of a defect},
  journal = {Journal of High Energy Physics},
  number  = {3},
  pages   = {205},
  year    = {2021}
}

@article{MinzTonni2026,
  author  = {Minz, C. and Tonni, E.},
  title   = {Modular {Hamiltonian} for the massive scalar field on the half line: a numerical approach},
  journal = {Journal of High Energy Physics},
  number  = {8},
  pages   = {127},
  year    = {2026}
}

@article{MorinelliTanimotoWegener2022,
  author  = {Morinelli, V. and Tanimoto, Y. and Wegener, B.},
  title   = {Modular operator for null plane algebras in free fields},
  journal = {Communications in Mathematical Physics},
  volume  = {395},
  pages   = {331--363},
  year    = {2022}
}

@article{Peschel2003,
  author  = {Peschel, I.},
  title   = {Calculation of reduced density matrices from correlation functions},
  journal = {Journal of Physics A: Mathematical and General},
  volume  = {36},
  pages   = {L205--L208},
  year    = {2003}
}

@article{PeschelEisler2009,
  author  = {Peschel, I. and Eisler, V.},
  title   = {Reduced density matrices and entanglement entropy in free lattice models},
  journal = {Journal of Physics A: Mathematical and Theoretical},
  volume  = {42},
  pages   = {504003},
  year    = {2009}
}

@article{PeschelTruong1991,
  author  = {Peschel, I. and Truong, T. T.},
  title   = {Corner transfer matrices for the {Gaussian} model},
  journal = {Annalen der Physik},
  volume  = {503},
  pages   = {185--194},
  year    = {1991}
}

@article{RehrenTedesco2013,
  author  = {Rehren, K.-H. and Tedesco, G.},
  title   = {Multilocal fermionization},
  journal = {Letters in Mathematical Physics},
  volume  = {103},
  pages   = {19--36},
  year    = {2013}
}

@misc{SatishchandranSorce2026,
  author        = {Satishchandran, G. and Sorce, J.},
  title         = {Uniqueness of null-local modular flow},
  year          = {2026},
  eprint        = {2607.20678},
  archivePrefix = {arXiv}
}

@article{Sewell1982,
  author  = {Sewell, G. L.},
  title   = {Quantum fields on manifolds: {PCT} and gravitationally induced thermal states},
  journal = {Annals of Physics},
  volume  = {141},
  pages   = {201--224},
  year    = {1982}
}

@article{SummersVerch1996,
  author  = {Summers, S. J. and Verch, R.},
  title   = {Modular inclusion, the {Hawking} temperature, and quantum field theory in curved spacetime},
  journal = {Letters in Mathematical Physics},
  volume  = {37},
  pages   = {145--158},
  year    = {1996}
}

@article{Araki1974,
  author  = {Araki, Huzihiro},
  title   = {Some properties of modular conjugation operator of von Neumann algebras and a non-commutative {Radon--Nikod{\'y}m} theorem with a chain rule},
  journal = {Pacific Journal of Mathematics},
  volume  = {50},
  number  = {2},
  pages   = {309--354},
  year    = {1974}
}

@article{ArakiMasuda1982,
  author  = {Araki, Huzihiro and Masuda, Tetsuya},
  title   = {Positive cones and {$L_p$}-spaces for von Neumann algebras},
  journal = {Publications of the Research Institute for Mathematical Sciences},
  volume  = {18},
  number  = {2},
  pages   = {339--411},
  year    = {1982}
}

@article{Lashkari2019,
  author  = {Lashkari, Nima},
  title   = {Constraining quantum fields using modular theory},
  journal = {Journal of High Energy Physics},
  number  = {1},
  pages   = {059},
  year    = {2019}
}

@article{Longo2019,
  author  = {Longo, Roberto},
  title   = {Entropy of coherent excitations},
  journal = {Letters in Mathematical Physics},
  volume  = {109},
  pages   = {2587--2600},
  year    = {2019}
}

@article{Buchholz1987,
  author  = {Buchholz, D. and D'Antoni, C. and Fredenhagen, K.},
  title   = {The universal structure of local algebras},
  journal = {Communications in Mathematical Physics},
  year    = {1987},
  volume  = {111},
  pages   = {123--135},
  doi     = {10.1007/bf01239019}
}

@article{Fredenhagen1985,
  author  = {Fredenhagen, Klaus},
  title   = {On the Modular Structure of Local Algebras of Observables},
  journal = {Quantum Field Theory},
  year    = {1985},
  pages   = {79--89},
  doi     = {10.1007/978-3-642-70307-2_5}
}

@article{Umegaki1962,
  author  = {Umegaki, Hisaharu},
  title   = {Conditional expectation in an operator algebra. IV. Entropy and information},
  journal = {Kodai Mathematical Journal},
  year    = {1962},
  volume  = {14},
  number  = {2},
  pages   = {59--85},
  doi     = {10.2996/kmj/1138844604}
}

@article{Kay1985Purification,
    author  = {Kay, Bernard S.},
    title   = {Purification of KMS states},
    journal = {Helvetica Physica Acta},
    volume  = {58},
    pages   = {1030--1040},
    year    = {1985},
    doi     = {10.5169/seals-115635}
}

@article{FinsterJonssonLottnerMurro2025,
  author  = {Finster, Felix and Jonsson, Robert H. and Lottner, Magdalena and Murro, Simone},
  title   = {The Relative Fermionic Entropy in Two-Dimensional Rindler Spacetime},
  year    = {2025}
}

@article{NowakStempak2013,
    author  = {Nowak, Adam and Stempak, Krzysztof},
    title   = {Sharp estimates of the potential kernel for
               the harmonic oscillator with applications},
    journal = {Nagoya Mathematical Journal},
    volume  = {212},
    pages   = {1--17},
    year    = {2013},
    doi     = {10.1215/00277630-2324129}
}

@book{OhyaPetz2004,
  author    = {Ohya, Masanori and Petz, D{\'e}nes},
  title     = {Quantum Entropy and Its Use},
  edition   = {2nd},
  series    = {Texts and Monographs in Physics},
  publisher = {Springer-Verlag},
  address   = {Berlin, Heidelberg},
  year      = {2004},
  isbn      = {978-3-540-20806-8}
}

@book{Wong2014,
    author    = {Wong, M. W.},
    title     = {An Introduction to Pseudo-Differential Operators},
    edition   = {3},
    publisher = {World Scientific},
    year      = {2014}
}

@article{BirmanSolomyak1969,
    author  = {Birman, M. S. and Solomjak, M. Z.},
    title   = {Estimates of singular numbers of integral operators.
               III. Operators in unbounded domains},
    journal = {Vestnik Leningrad University},
    volume  = {24},
    pages   = {35--48},
    year    = {1969}
}

@book{BirmanSolomyak1980,
    author    = {Birman, M. S. and Solomjak, M. Z.},
    title     = {Quantitative Analysis in Sobolev Imbedding
                 Theorems and Applications to Spectral Theory},
    series    = {American Mathematical Society Translations},
    volume    = {114},
    publisher = {American Mathematical Society},
    address   = {Providence, RI},
    year      = {1980}
}

@article{Fredenhagen_Lindner,
    author = "Fredenhagen, Klaus and Lindner, Falk",
    title = "{Construction of KMS States in Perturbative QFT and Renormalized Hamiltonian Dynamics}",
    eprint = "1306.6519",
    archivePrefix = "arXiv",
    primaryClass = "math-ph",
    doi = "10.1007/s00220-014-2141-7",
    journal = "Commun. Math. Phys.",
    volume = "332",
    number = "3",
    pages = "895--932",
    year = "2014",
    note = "[Erratum: Commun.Math.Phys. 347, 655--656 (2016)]"
}

@article{BratteliKishimotoRobinson1978,
  author  = {Bratteli, Ola and Kishimoto, Akitaka and Robinson, Derek W.},
  title   = {Stability properties and the {KMS} condition},
  journal = {Communications in Mathematical Physics},
  volume  = {61},
  number  = {3},
  pages   = {209--238},
  year    = {1978},
  doi     = {10.1007/BF01940765}
}

@article{Kay1978,
  author  = {Kay, Bernard S.},
  title   = {Linear Spin-Zero Quantum Fields in External
             Gravitational and Scalar Fields I:
             A One Particle Structure for the Stationary Case},
  journal = {Communications in Mathematical Physics},
  volume  = {62},
  number  = {1},
  pages   = {55--70},
  year    = {1978},
  doi     = {10.1007/BF01940330}
}

@article{HoneggerRieckers,
  author  = {Honegger, Reinhard and Rieckers, Alfred},
  title   = {Squeezing of Optical States on the CCR-Algebra},
  journal = {Publications of the Research Institute for
             Mathematical Sciences},
  volume  = {33},
  number  = {6},
  pages   = {869--892},
  year    = {1997},
  doi     = {10.2977/prims/1195144880}
}

@article{PowersStormer,
  author  = {Powers, Robert T. and St{\o}rmer, Erling},
  title   = {Free states of the canonical anticommutation relations},
  journal = {Communications in Mathematical Physics},
  volume  = {16},
  number  = {1},
  pages   = {1--33},
  year    = {1970},
  doi     = {10.1007/BF01645492}
}

@article{VanDaele,
  author  = {Van Daele, Alfons},
  title   = {Quasi-equivalence of quasi-free states on the {W}eyl algebra},
  journal = {Communications in Mathematical Physics},
  volume  = {21},
  number  = {2},
  pages   = {171--191},
  year    = {1971},
  doi     = {10.1007/BF01646490}
}

@article{ArakiHuzihiro1976,
  author  = {Araki, Huzihiro},
  title   = {Relative Entropy of States of von {N}eumann Algebras},
  journal = {Publications of the Research Institute for Mathematical Sciences},
  volume  = {11},
  number  = {3},
  pages   = {809--833},
  year    = {1976},
  doi     = {10.2977/prims/1195191148}
}

@article{ArakiHuzihiro1977,
  author  = {Araki, Huzihiro},
  title   = {Relative Entropy of States of von {N}eumann Algebras {II}},
  journal = {Publications of the Research Institute for Mathematical Sciences},
  volume  = {13},
  number  = {1},
  pages   = {173--192},
  year    = {1977},
  doi     = {10.2977/prims/1195190105}
}

@article{ArakiShiraishi1971,
  author  = {Araki, Huzihiro and Shiraishi, Masafumi},
  title   = {On Quasifree States of the Canonical Commutation Relations ({I})},
  journal = {Publications of the Research Institute for Mathematical Sciences},
  volume  = {7},
  number  = {1},
  pages   = {105--120},
  year    = {1971},
  doi     = {10.2977/prims/1195193785}
}

@article{Araki1971,
  author  = {Araki, Huzihiro},
  title   = {On Quasifree States of the Canonical Commutation Relations ({II})},
  journal = {Publications of the Research Institute for Mathematical Sciences},
  volume  = {7},
  number  = {1},
  pages   = {121--152},
  year    = {1971},
  doi     = {10.2977/prims/1195193786}
}

@article{ArakiYamagami1982,
  author  = {Araki, Huzihiro and Yamagami, Shigeru},
  title   = {On Quasi-Equivalence of Quasi-Free States of Canonical Commutation Relations},
  journal = {Publications of the Research Institute for Mathematical Sciences},
  volume  = {18},
  number  = {1},
  pages   = {283--338},
  year    = {1982},
  doi     = {10.2977/prims/1195183879}
}

@article{Casini2019,
  author  = {Casini, Horacio and Grillo, Sergio and Pontello, Diego},
  title   = {Relative entropy for coherent states from {Araki} formula},
  journal = {Physical Review D},
  volume  = {99},
  number  = {12},
  pages   = {125020},
  year    = {2019},
  month   = {jun},
  doi     = {10.1103/PhysRevD.99.125020}
}

@book{DG,
  author    = {Derezi{\'n}ski, Jan and G{\'e}rard, Christian},
  title     = {Mathematics of Quantization and Quantum Fields},
  series    = {Cambridge Monographs on Mathematical Physics},
  publisher = {Cambridge University Press},
  year      = {2013},
  address   = {Cambridge},
  doi       = {10.1017/9781009290876},
  isbn      = {978-1-107-01111-3}
}

@article{Drago_Pinamonti_Faldino,
   title={Relative Entropy and Entropy Production for Equilibrium States in pAQFT},
   volume={19},
   ISSN={1424-0661},
   url={http://dx.doi.org/10.1007/s00023-018-0730-2},
   DOI={10.1007/s00023-018-0730-2},
   number={11},
   journal={Annales Henri Poincaré},
   publisher={Springer Science and Business Media LLC},
   author={Drago, Nicolò and Faldino, Federico and Pinamonti, Nicola},
   year={2018},
   month=Oct, pages={3289–3319} }

@book{Bratteli_RobinsonII,
  author    = {Ola Bratteli and Derek W. Robinson},
  title     = {Operator Algebras and Quantum Statistical Mechanics 2: 
               Equilibrium States. Models in Quantum Statistical Mechanics},
  publisher = {Springer},
  edition   = {2nd},
  year      = {1997},
  series    = {Texts and Monographs in Physics},
  address   = {Berlin},
  doi       = {10.1007/978-3-662-03444-6}
}

@article{Fredenhagen_2014,
   title={Construction of KMS States in Perturbative QFT and Renormalized Hamiltonian Dynamics},
   volume={332},
   ISSN={1432-0916},
   url={http://dx.doi.org/10.1007/s00220-014-2141-7},
   DOI={10.1007/s00220-014-2141-7},
   number={3},
   journal={Communications in Mathematical Physics},
   publisher={Springer Science and Business Media LLC},
   author={Fredenhagen, Klaus and Lindner, Falk},
   year={2014},
   month=aug, pages={895–932} }

@book{Brattelli_Robinson,
  author    = {Bratteli, Ola and Robinson, Derek W.},
  title     = {Operator Algebras and Quantum Statistical Mechanics 1},
  edition   = {2},
  publisher = {Springer-Verlag},
  address   = {New York},
  year      = {1987},
  series    = {Texts and Monographs in Physics}
}

@article{Araki2,
    author = "Araki, Huzihiro",
    title = "{Relative hamiltonian for faithful normal states of a von neumann algebra}",
    reportNumber = "RIMS-126",
    doi = "10.2977/prims/1195192744",
    journal = "Publ. Res. Inst. Math. Sci. Kyoto",
    volume = "9",
    pages = "165--209",
    year = "1973"
}

@article{Schroer,
   title={Bondi-Metzner-Sachs Symmetry, Holography on Null-surfaces and Area Proportionality of “Light-slice” Entropy},
   volume={41},
   ISSN={1572-9516},
   url={http://dx.doi.org/10.1007/s10701-010-9494-3},
   DOI={10.1007/s10701-010-9494-3},
   number={2},
   journal={Foundations of Physics},
   publisher={Springer Science and Business Media LLC},
   author={Schroer, Bert},
   year={2010},
   month=aug, pages={204–241} }

@article{Kay_Dimock,
title = {Classical and quantum scattering theory for linear scalar fields on the Schwarzschild metric I},
journal = {Annals of Physics},
volume = {175},
number = {2},
pages = {366-426},
year = {1987},
issn = {0003-4916},
doi = {https://doi.org/10.1016/0003-4916(87)90214-4},
url = {https://www.sciencedirect.com/science/article/pii/0003491687902144},
author = {J Dimock and Bernard S Kay}}

@misc{Unruh,
      title={Rigorous construction and Hadamard property of the Unruh state in Schwarzschild spacetime}, 
      author={Claudio Dappiaggi and Valter Moretti and Nicola Pinamonti},
      year={2012},
      eprint={0907.1034},
      archivePrefix={arXiv},
      primaryClass={gr-qc},
      url={https://arxiv.org/abs/0907.1034}, 
}

@article{Dapp_Pina,
   title={Distinguished quantum states in a class of cosmological spacetimes and their Hadamard property},
   volume={50},
   ISSN={1089-7658},
   url={http://dx.doi.org/10.1063/1.3122770},
   DOI={10.1063/1.3122770},
   number={6},
   journal={Journal of Mathematical Physics},
   publisher={AIP Publishing},
   author={Dappiaggi, Claudio and Moretti, Valter and Pinamonti, Nicola},
   year={2009},
   month=jun }

@article{Fredenhagen_Haag,
    author = "Fredenhagen, Klaus and Haag, Rudolf",
    title = "{On the Derivation of Hawking Radiation Associated With the Formation of a Black Hole}",
    reportNumber = "DESY-89-045",
    doi = "10.1007/BF02096757",
    journal = "Commun. Math. Phys.",
    volume = "127",
    pages = "273",
    year = "1990"
}

@inproceedings{GNS1,
  title={On the imbedding of normed rings into the ring of operators in Hilbert space},
  author={Gelfand, I.M. and Naimark, M.A.},
  year={1943},
  url={https://api.semanticscholar.org/CorpusID:125389522}
}

@article{GNS2,
author = {I. E. Segal},
title = {{Irreducible representations of operator algebras}},
volume = {53},
journal = {Bulletin of the American Mathematical Society},
number = {2},
publisher = {American Mathematical Society},
pages = {73 -- 88},
year = {1947},
}

@article{Unruh_eff,
  title = {Notes on black-hole evaporation},
  author = {Unruh, W. G.},
  journal = {Phys. Rev. D},
  volume = {14},
  issue = {4},
  pages = {870--892},
  numpages = {0},
  year = {1976},
  month = {Aug},
  publisher = {American Physical Society},
  doi = {10.1103/PhysRevD.14.870},
  url = {https://link.aps.org/doi/10.1103/PhysRevD.14.870}
}

@book{Haag,
    author = "Haag, Rudolf",
    title = "{Local Quantum Physics}",
    doi = "10.1007/978-3-642-61458-3",
    isbn = "978-3-540-61049-6, 978-3-642-61458-3",
    publisher = "Springer",
    address = "Berlin",
    series = "Theoretical and Mathematical Physics",
    year = "1996"
}

@inbook{Moretti,
   title={Algebraic QFT in Curved Spacetime and Quasifree Hadamard States: An Introduction},
   ISBN={9783319213538},
   ISSN={2352-3905},
   url={http://dx.doi.org/10.1007/978-3-319-21353-8_5},
   DOI={10.1007/978-3-319-21353-8_5},
   booktitle={Advances in Algebraic Quantum Field Theory},
   publisher={Springer International Publishing},
   author={Khavkine, Igor and Moretti, Valter},
   year={2015},
   pages={191–251} }

@article{Araki_Woods,
  author  = {Araki, Huzihiro and Woods, E. J.},
  title   = {Representations of the canonical commutation relations describing a non-relativistic infinite free Bose gas},
  journal = {Journal of Mathematical Physics},
  volume  = {4},
  number  = {5},
  pages   = {637--662},
  year    = {1963},
  doi     = {10.1063/1.1703998}
}

@book{Wald,
  author    = {Wald, Robert M.},
  title     = {Quantum Field Theory in Curved Spacetime and Black Hole Thermodynamics},
  publisher = {University of Chicago Press},
  year      = {1994},
  address   = {Chicago},
  isbn      = {9780226870274}
}

@article{Shale,
  title={Linear symmetries of free boson fields},
  author={Shale, David},
  journal={Transactions of the American Mathematical Society},
  volume={103},
  number={1},
  pages={149--167},
  year={1962},
  publisher={JSTOR},
  doi={10.2307/1993791},
  url={https://doi.org/10.2307/1993791}
}

@article{Hochstenbach,
  author  = {Hochstenbach, W. J. M. A.},
  title   = {Field theory with an external potential},
  journal = {Communications in Mathematical Physics},
  year    = {1976},
  volume  = {51},
  number  = {3},
  pages   = {229--240},
  doi     = {10.1007/BF01609144},
  url     = {https://projecteuclid.org/journals/communications-in-mathematical-physics/volume-51/issue-3/Field-theory-with-an-external-potential/cmp/1103900388.pdf}
}

@misc{Nam,
      title={Diagonalization of bosonic quadratic Hamiltonians by Bogoliubov transformations}, 
      author={Phan Thành Nam and Marcin Napiórkowski and Jan Philip Solovej},
      year={2015},
      eprint={1508.07321},
      archivePrefix={arXiv},
      primaryClass={math-ph},
      url={https://arxiv.org/abs/1508.07321}, 
}

@article{Derezinski,
   title={Bosonic quadratic Hamiltonians},
   volume={58},
   ISSN={1089-7658},
   url={http://dx.doi.org/10.1063/1.5017931},
   DOI={10.1063/1.5017931},
   number={12},
   journal={Journal of Mathematical Physics},
   publisher={AIP Publishing},
   author={Dereziński, Jan},
   year={2017},
   month=dec }

@misc{Derezinski2,
      title={Bogoliubov Hamiltonians and one parameter groups of Bogoliubov transformations}, 
      author={L. Bruneau and J. Derezinski},
      year={2005},
      eprint={math-ph/0511069},
      archivePrefix={arXiv},
      primaryClass={math-ph},
      url={https://arxiv.org/abs/math-ph/0511069}, 
}

@article{Bisognano_Wichmann1,
    author = {Bisognano, Joseph J. and Wichmann, Eyvind H.},
    title = {On the duality condition for a Hermitian scalar field},
    journal = {Journal of Mathematical Physics},
    volume = {16},
    number = {4},
    pages = {985-1007},
    year = {1975},
    month = {04},
    issn = {0022-2488},
    doi = {10.1063/1.522605},
    url = {https://doi.org/10.1063/1.522605},
    eprint = {https://pubs.aip.org/aip/jmp/article-pdf/16/4/985/19024093/985_1_online.pdf},
}

@article{araki1976,
  author  = {Araki, Huzihiro},
  title   = {Relative Entropy of States of von Neumann Algebras},
  journal = {Publications of the Research Institute for Mathematical Sciences, Kyoto University},
  volume  = {11},
  number  = {3},
  pages   = {809--833},
  year    = {1976}
}

@article{araki1977,
  author  = {Araki, Huzihiro},
  title   = {Relative Entropy of States of von Neumann Algebras. II},
  journal = {Publications of the Research Institute for Mathematical Sciences, Kyoto University},
  volume  = {13},
  number  = {1},
  pages   = {173--192},
  year    = {1977}
}

@article{casini2009,
  author  = {Casini, Horacio and Huerta, Marina},
  title   = {Entanglement entropy in quantum field theory},
  journal = {Journal of Physics A: Mathematical and Theoretical},
  volume  = {42},
  number  = {50},
  pages   = {504001},
  year    = {2009}
}

@article{HWW_KMS,
    author = "Haag, R. and Hugenholtz, N. M. and Winnink, M.",
    title = "{On the Equilibrium states in quantum statistical mechanics}",
    doi = "10.1007/BF01646342",
    journal = "Commun. Math. Phys.",
    volume = "5",
    pages = "215--236",
    year = "1967"
}

\end{document}